\documentclass[%
reprint,
 amsmath,amssymb,
 aps,
]{revtex4-2}

\usepackage{xcolor}
\usepackage{import}
\usepackage{graphicx}% Include figure files
\usepackage{dcolumn}% Align table columns on decimal point
\usepackage{dsfont}
\usepackage{bm}% bold math
\usepackage{bbm}
\usepackage{float}    
\usepackage[section]{placeins}
\usepackage{xr-hyper}
\begingroup
\def\bibcite#1#2{}
\endgroup

\makeatletter
\newenvironment{suppbibliography}{%
  \section*{Supplementary References}%
  \begingroup
  \providecommand\@ifxundefined[1]{\@ifx{##1\undefined}}%
  \providecommand\@ifnum[1]{\ifnum ##1\expandafter\@firstoftwo\else\expandafter\@secondoftwo\fi}%
  \providecommand\@ifx[1]{\ifx ##1\expandafter\@firstoftwo\else\expandafter\@secondoftwo\fi}%
  \providecommand\natexlab[1]{##1}%
  \providecommand\bibnamefont[1]{##1}%
  \providecommand\bibfnamefont[1]{##1}%
  \providecommand\citenamefont[1]{##1}%
  \providecommand\givenname[1]{##1}%
  \providecommand\surrogate[1]{##1}%
  \providecommand\href@noop[0]{\@secondoftwo}%
  \providecommand\href[0]{\begingroup\@sanitize@url\@href}%
  \providecommand\@href[1]{\@@startlink{##1}\@@href}%
  \providecommand\@@href[1]{\endgroup##1\@@endlink}%
  \providecommand\@sanitize@url[0]{\catcode`\\12\catcode`\$12\catcode`\&12\catcode`\#12\catcode`\^12\catcode`\_12\catcode`\%12\relax}%
  \providecommand\@@startlink[1]{}%
  \providecommand\@@endlink[0]{}%
  \providecommand\url[0]{\begingroup\@sanitize@url\@url}%
  \providecommand\@url[1]{\endgroup\@href{##1}{\urlprefix}}%
  \providecommand\urlprefix[0]{URL }%
  \providecommand\Eprint[0]{\href}%
  \providecommand\selectlanguage[0]{\@gobble}%
  \providecommand\bibinfo[0]{\@secondoftwo}%
  \providecommand\bibfield[0]{\@secondoftwo}%
  \providecommand\BibitemOpen[0]{}%
  \providecommand\EOS[0]{\spacefactor3000\relax}%
  \providecommand\BibitemShut[1]{\csname bibitem##1\endcsname}%
  \let\auto@bib@innerbib\@empty
  \begin{enumerate}%
    \small
}{%
  \end{enumerate}%
  \endgroup
}{%
}
\makeatother

\makeatletter
\newcommand{\suppcite}[1]{%
  \begingroup
  \def\@supp@sep{}%
  [%
  \@for\@supp@key:=#1\do{%
    \@supp@sep
    \ref{supp:\@supp@key}%
    \def\@supp@sep{,\ }%
  }%
  ]%
  \endgroup
}
\makeatother

\usepackage{hyperref}

\newcommand{\der}[2]{\frac{\text{d} #1}{\text{d} #2}} %derivada total
\newcommand{\comment}[1]{}

\begin{document}

\title{Developmental Reorganization of Neuronal Activity from One-Mode to Many-Mode Criticality}% Force line breaks with \\

\author{Gustavo Menesse$^{1,2}$}
\author{Joaquín J. Torres$^{1,\dag}$}
\email[]{Corresponding author: jtorres@onsager.ugr.es}
\author{Enrique G. Toribio$^{1}$}
\author{Ana P. Millán$^{1}$}
\author{Serena Di Santo$^{1}$}
\affiliation{$^{1}$ Institute Carlos I for Theoretical and Computational Physics, University of Granada, Granada, Spain, and Department of Electromagnetism and Physics of the Matter, University of Granada, Granada, Spain.}
\affiliation{$^{2}$ Departamento de Física, Facultad de Ciencias Exactas y Naturales, Universidad Nacional de Asunción, San Lorenzo, Paraguay}

\date{\today}% It is always \today, today,
             %  but any date may be explicitly specified

\begin{abstract}
In the developing brain, spontaneous activity guides circuit formation, with highly synchronized bursts progressively giving way to weakly correlated, sparse activity as inhibition matures. How this transition reshapes the collective and informational organization of neural activity beyond the reduction in mean pairwise correlations, and which circuit changes underlie it, remain unclear. Combining longitudinal two-photon calcium imaging of developing mouse somatosensory cortex, adult recordings and a minimal model of a sparse excitatory–inhibitory network, we show that the collective structure of cortical activity reorganizes in a coordinated way, consistent with a transition between two forms of criticality: from one-mode criticality, in which a single collective mode dominates, to many-mode criticality, in which multiple, more localized modes approach instability. This transition emerges from circuit maturation: increasing inhibition progressively weakens the dominant collective mode and brings multiple modes closer to instability, while changes in synaptic density maintain network stability. 
Finally, incorporating early spatially structured inputs that weaken with age allows the model to reproduce key features of the informational organization observed in the data, linking synergistic information across neuronal groups in adulthood to many-mode criticality.
\end{abstract}

\maketitle
\section{Introduction}

In the early stages of development, neural activity is characterized by highly synchronized bursts that recruit large neuronal populations simultaneously.
Over the course of development, network dynamics undergo a marked transition: large-scale synchrony progressively decreases, while activity becomes more sustained and distributed across smaller subsets of neurons \cite{Wu2024,Gjorgjieva2024}. Often summarized as a progressive reduction in the mean pairwise correlation of neural activity, this change is remarkably conserved across brain regions --including somatosensory, visual, motor and prefrontal cortex as well as the hippocampus--and across species, occurring around the second postnatal week in mice and around birth in human infants \cite{Wu2024,Golshani2009,Chini2022,Dard2022,vanhatalo2006development,chini2021prefrontal}.

The \emph{functional} significance of this developmental transition is profound: neuronal activity in immature brain networks is thought to play a central role in the formation, stabilization, and refinement of neural circuits \cite{Mrsic-Flogel2005,Kirchner2021}, ultimately supporting the emergence of mature networks capable of encoding and processing information with greater precision, reliability, and efficiency \cite{Gjorgjieva2024}.
From a theoretical perspective, such computational capabilities in healthy adult brain have been linked to cortical networks operating near criticality, at the boundary between two distinct dynamical regimes.
Near this boundary, coordinated activity can explore a rich repertoire of collective states and persist far longer than the intrinsic timescales of individual neurons, supporting flexible information processing and temporal integration, among other functional advantages \cite{munoz2018,Shew2025,Pachitariu2026}. 
These collective dynamics shape the correlations between neurons, and therefore, under appropriate model assumptions, the network's dynamical regime can be inferred from empirical measures of pairwise correlation.
Theoretical work shows that, as recurrent networks approach the edge of instability, the distribution and spectral organization of neuronal correlations undergo characteristic changes, which provide a means to infer the distance to criticality from population activity alone \cite{Dahmen2019,Hu2022}. Recordings from the adult macaque \cite{Dahmen2019} and adult mouse cortex \cite{lr2,Pachitariu2026} have revealed signatures of critical dynamics across multiple brain regions when analyzed within this framework. Whether these signatures are already present in immature networks, or how they emerge during development, however, remains unclear.

Inferring the dynamical regime from correlations is particularly delicate during development, because changes in correlation structure may arise not only from changes in recurrent network dynamics but also from changes in the input that the cortex receives. On the one hand, depriving the cortex of whisker input does not alter the time course of the developmental desynchronization of cortical activity \cite{Golshani2009} and early-stages synchronized activity persists when the sensory thalamus is silenced \cite{nakazawa2020developmental}. These findings suggest that maturation within the cortex itself partly determines developmental changes in cortical activity. On the other hand, in the rodent somatosensory cortex, the early bursts are partly driven by spatially organized input from the periphery and the thalamus --such as spindle bursts triggered by spontaneous movements and the patchwork activity of the barrel cortex-- which largely disappears during the second postnatal week \cite{khazipov2004early,yang2009three,mizuno2018patchwork}. The fading of this input could therefore account for part of the difference between early and later activity. 

%option 1: input is segway towards PID. + model?
%option 2: synergy as desirable computational feature. Read Tononi1994.

Both intrinsic maturation and changing input thus plausibly shape developmental changes in correlations, and correlations alone cannot tell their contributions apart. Moreover, correlations quantify only how strongly activity co-varies, not how information is distributed across neurons. Partial information decomposition (PID) addresses this, by characterizing the \emph{informational structure} of population activity. This framework reveals that what the activity of some neurons, groups of neurons, or brain regions tells us about the activity of others can be decomposed into redundant, unique, and synergistic parts \cite{Williams2010,Luppi2024}: redundant information is available from any of them, unique information from only one, and synergistic information only from their joint activity. At the macroscale, cortical activity in prematurely born infants shifts from a redundancy- toward a synergy-dominated informational structure around term-equivalent age \cite{varley2025emergence}, and in adults synergy predominates in association cortices, where it has been linked to cognition and behavior \cite{Luppi2022,varley2023information}. The informational structure of neuronal activity depends on the dynamical regime of the network \cite{menesse2024} and, at the cellular scale, it also depends on how neurons interact, with synergy larger where information flows recurrently between neurons \cite{Sherrill2021}.
However it remains unclear whether the developmental trajectory toward mature neural dynamics is accompanied by a systematic reorganization of how information is combined across the neural population, and whether and how such a reorganization relates to criticality.

At the \emph{circuit} level, the progressive decorrelation and sparsification of neural activity are accompanied by a profound refinement of the neural circuitry. A prominent aspect of this process is a progressive shift in the balance between excitation and inhibition (E/I) toward stronger inhibitory control, reflected in an increasing ratio of inhibitory to excitatory conductances received by individual neurons \cite{zhang2011,Chini2022}. This increase in inhibition arises through multiple mechanisms, including changes in intrinsic neuronal properties \cite{mease2013emergence}, synaptic plasticity \cite{lohmann2014developmental}, and connectivity motifs, notably the progressive integration and maturation of parvalbumin-expressing (PV) interneurons \cite{Moissidis2025}. PV interneuron maturation is further shaped by the activity of somatostatin-expressing interneurons, which play a prominent role in inhibitory circuits during early development \cite{modol2024somatostatin,tuncdemir2016early,marques2016transient}.
Excitatory conductances also increase, although less than inhibitory ones \cite{zhang2011}. 
In parallel, synaptic connectivity also undergoes extensive remodeling. Synapse number increases markedly during early postnatal stages, reaches a peak, and subsequently declines as synaptic pruning becomes the predominant process \cite{pruning1, Bourgeois2801, Innocenti1995, macaco, Faust2021,Neniskyte2017}.
Pruning also shapes the topology of neuronal networks \cite{Johnson_2010}, improving memory performance \cite{Chechik1998,Millan2018} and making them more efficient and robust \cite{Navlakha2015}.

Collective dynamics, informational structure and circuitry thus appear to change in parallel during development, raising the possibility that they are facets of a single process of network reorganization.
We examine this possibility through three questions. (i) What lies behind the progressive decorrelation of cortical activity: how do the distribution and spectral organization of correlations change during development? (ii) Can the known changes in the circuit, namely the maturation of the excitation–inhibition balance, synaptic pruning and the fading of early input, account for it? (iii) Does information become increasingly synergistic at the cellular scale, and how is this related to the network's proximity to criticality?

To address these questions, we analyze recently reported two-photon calcium-imaging recordings of spontaneous neuronal activity in the mouse somatosensory cortex. We analyze recordings covering the second postnatal week (P7–P14) from Majnik et al.~\cite{Majnik2025} complemented by recordings from adult animals ($>$P30) from Pachitariu et al. \cite{Pachitariu_data_2026}. 
We track the developmental evolution of spontaneous neuronal activity, identifying key observables that capture its changing dynamical properties.

We then interpret these observations, using a minimal firing-rate model with sparse excitatory and inhibitory connectivity, in which parameters change with age following the key aspects of circuit reorganization described above. The network also receives spatially structured input that fades during development, mimicking the early peripheral and thalamic drive. 
Finally, we use partial information decomposition both at the level of neuron pairs and of larger groups of neurons to map the informational structure across the phase diagram of the model and compare it with the data.

\section{Results}\label{sec:Results}

\subsection{Developmental evolution of neuronal activity}
\label{sec:data}

We first characterize the evolution of spontaneous neuronal activity during
postnatal development using calcium-imaging recordings from the mouse
somatosensory cortex, from P7 to P14 \cite{Majnik2025} and in adulthood \cite{Pachitariu_data_2026}. We retrieve the well established decrease of synchrony and mean correlation \cite{Golshani2009,Chini2022} and in addition shed light on the correlation structure of collective neuronal activity. Following the literature on critical dynamics, we examine the statistics of pairwise correlations \cite{Dahmen2019}, the spectrum of the correlation matrix \cite{Hu2022}, and the localization of its principal components \cite{wardak2022extended}.
 
\begin{figure*}
\includegraphics[width=0.875\textwidth]{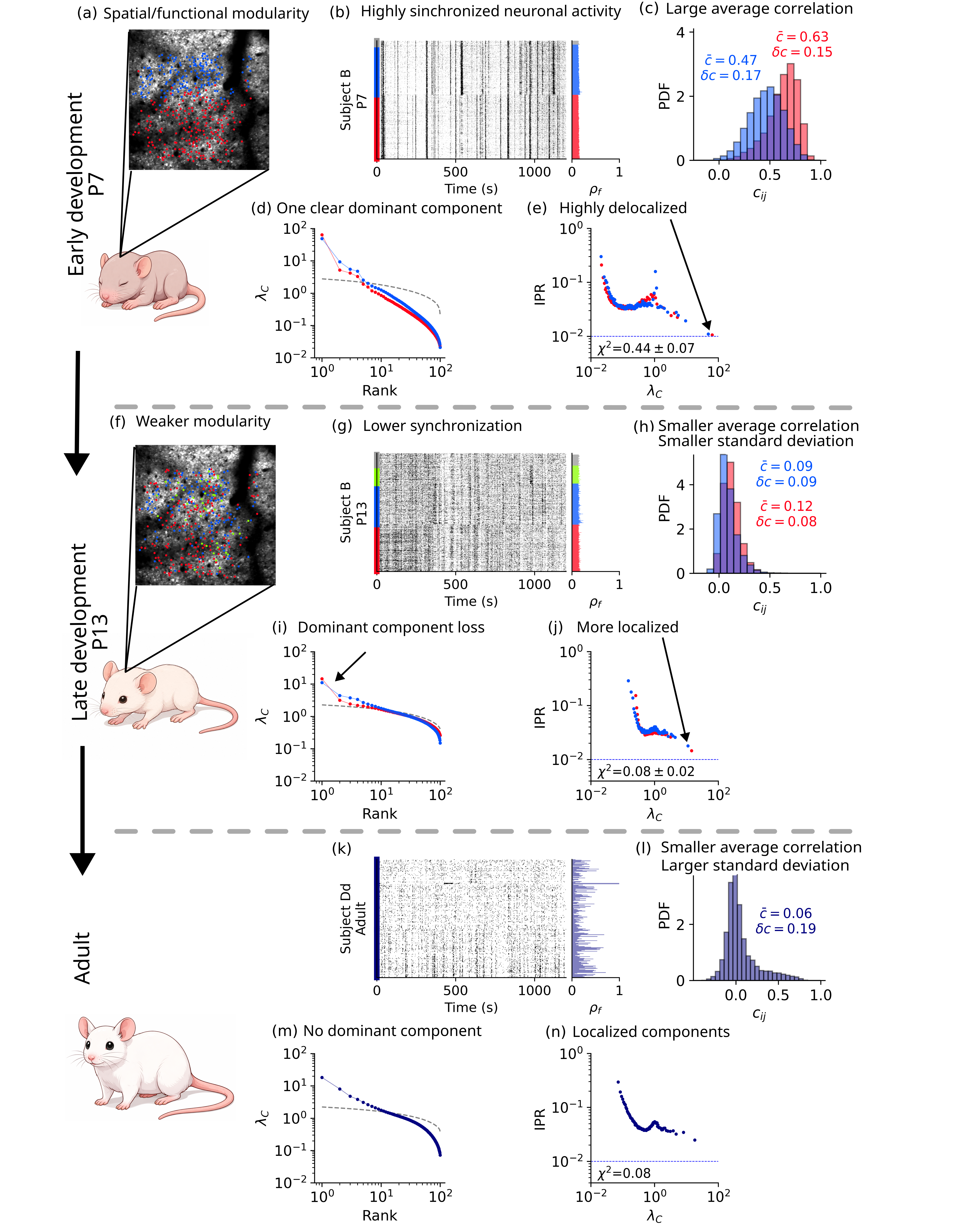}
\caption{\textbf{Neuronal activity in the developing mouse brain revealed by calcium imaging.}
P7 and P13 data are longitudinal recordings of the same subject \cite{Majnik2025}; Adult data come from a different subject and dataset \cite{Pachitariu_data_2026}.
(a--e) Early development (P7), characterized by highly synchronized and spatially modular activity. (a) Imaged tissue, with neurons colored by functional community. (b) Raster plot of deconvolved fluorescence traces ($f_{spk}$) and fraction of active time, $\rho_f$. (c) Probability density functions (PDFs) of pairwise correlations, with their mean $\bar{c}$ and standard deviation $\delta c$. (d) Eigenvalue spectrum of the correlation matrix; dashed line: spectrum expected from finite sampling alone. (e) Inverse participation ratio (IPR) of each principal component as a function of its eigenvalue; dashed line: $1/N$ (fully delocalized mode); in the panel, synchrony $\chi^2$ (mean $\pm$ s.d. over communities). Panels (c--e) use 30 random sets of 100 neurons per community: correlations are pooled over sets, eigenvalues and IPRs averaged at each rank (see Methods).
(f--j) Later development (P13), same panels as (a--e): weaker modularity, lower mean correlation, a less pronounced dominant eigenvalue and more localized principal components.
(k--n) Adult tissue ($>$P30): raster plot, correlation distribution, eigenvalue spectrum and IPR, showing heterogeneous, weakly correlated activity without a dominant component and with localized principal components.}
\label{fig:1}
\end{figure*}

During early development, neuronal activity is strongly synchronized and
organized into functional communities whose neurons are close to each other in the tissue (Figure~\ref{fig:1}a--e; Supplementary Sec.~\ref{sec:supp_communities} and Figs.~\ref{fig:S_modularity_fov} and~\ref{fig:S_modularity_raster} for every recording), consistent with the spatially clustered spontaneous activity reported in the neonatal somatosensory cortex in vivo \cite{Golshani2009} and in slices \cite{frye2016spontaneous}. Neurons within the communities (red and blue)
exhibit pronounced synchronous fluctuations (Figure~\ref{fig:1}b), resulting in a distribution of pairwise correlations centered around a relatively large positive value (Figure~\ref{fig:1}c). This strong correlation is accompanied by a pronounced low-dimensional organization of population activity: the correlation
matrix is dominated by a single principal component, whose eigenvalue is
clearly separated from the remaining spectrum (Figure~\ref{fig:1}d); this dominance is clearest within the communities, whose separation isolates their collective modes (Supplementary Fig.~\ref{fig:S_dominance}). 
To determine how broadly this mode is expressed across the neuronal population, we examined the corresponding eigenvector.
Importantly, we found that this eigenvector has an Inverse Participation Ratio (IPR; see Methods) close to its minimum, $1/N$, indicating that its weight is spread over nearly the entire neuronal population (Figure~\ref{fig:1}e). This result is in line with the strong synchronization previously reported in early development \cite{Wu2024,Gjorgjieva2024}.
The spectrum is not reduced to one dominant component, however. Already at P7--P9, three to four subleading eigenvalues lie above the sampling-noise level (see Supplementary Fig.~\ref{fig:S_modes}), decreasing gradually with rank (dashed line in Figure~\ref{fig:1}d).
Early activity is therefore dominated by one collective, delocalized mode,
accompanied by few weaker but non-negligible additional modes.
 
This organization progressively weakens during the second postnatal week. At P13, pairwise correlations decrease, the leading principal component becomes less dominant and more localized, and more components rise above the noise level, from four to five at P7--P9 to seven to eight at P13--P14 (Figure~\ref{fig:1}f--j; Supplementary Fig.~\ref{fig:S_modes}). The communities become less segregated in space (Supplementary Sec.~\ref{sec:supp_communities}; adults in Figs.~\ref{fig:S_modularity_fov_adult} and~\ref{fig:S_modularity_raster_adult}), as reported for functional subnetworks of somatosensory neurons, which become spatially intermingled during the third postnatal week \cite{huang2025initial}. 

In adulthood (Figure~\ref{fig:1}k--n), neuronal activity is weakly correlated on average. However, this reduction in mean correlation is accompanied by a broadening of the correlation distribution and a redistribution of variance across principal components: the leading components become increasingly localized, no single mode dominates the spectrum. Instead, the ranked eigenvalues decay approximately as a power law, consistent with previous observations across the adult mouse brain \cite{Pachitariu2026,lr2}. Together, the broad distribution of pairwise correlations and the scale-free organization of collective modes are signatures of a \emph{many-mode} critical dynamical regime.

\begin{figure*}
\includegraphics[width=0.9\textwidth]{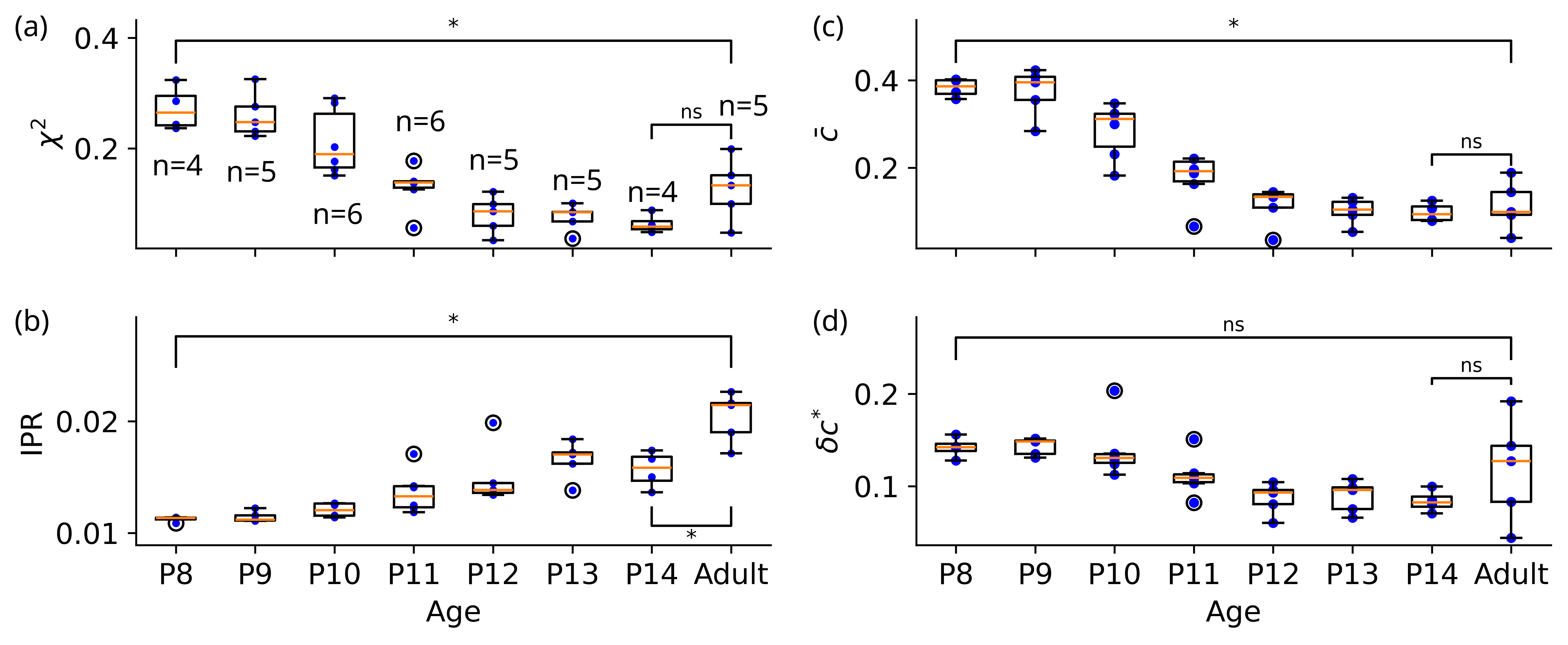}
\caption{\textbf{Evolution of neuronal activity features across development.}
Each blue point corresponds to one subject and day, averaged over its functional communities and over 30 random sets of 100 neurons per community (see Sec.~\ref{sec:Methods}). Boxes: median and quartiles over subjects; whiskers: 1.5 times the interquartile range. Stars: Mann--Whitney $U$ tests (Supplementary Table~\ref{tab:fig2_tests}).
(a) Synchrony $\chi^{2}$ (see Sec.~\ref{sec:Methods}), which decreases progressively during development.
(b) Inverse participation ratio (IPR) of the leading principal component, which increases with age, indicating increasing localization of the dominant mode.
(c) Mean pairwise correlation $\bar{c}$, which decreases during development.
(d) Standard deviation of the pairwise correlations corrected for sampling noise, $\delta c^{*}$ (see Sec.~\ref{sec:Methods}), which decreases during early development and increases on average again between P14 and adulthood; this increase is not statistically significant, although given the small samples ($n=4$ at P14 and $n=5$ adults) and the different experimental setups, the absence of statistical significance is not very informative.}
\label{fig:2}
\end{figure*}

To quantify this transition across subjects, we track four measures (Figure~\ref{fig:2}): the synchrony $\chi^2$, i.e. the fraction of the total variance along the fully synchronized direction \cite{GolombRinzel1994}; the IPR of the leading principal component, which measures its localization, that is, whether the component is spread over many neurons or concentrated on a few; and the mean $\bar{c}$ and the standard deviation $\delta c^{*}$ of the pairwise correlations, the latter corrected for sampling noise (see Sec.~\ref{sec:Methods}). Synchrony and mean correlation decrease progressively from early development to adulthood (Figure~\ref{fig:2}a,c), while the IPR of the leading component increases (Figure~\ref{fig:2}b): activity becomes less synchronized and its dominant mode more localized. The same trends hold in random sets of neurons drawn without community detection (Supplementary Fig.~\ref{fig:S_allcells}) and the trends of the mean correlation and of the dominance of the leading mode do not depend on the coarse-graining window (Supplementary Sec.~\ref{sec:supp_windows}). The spread of the correlations decreases during the second postnatal week and appears to increase again between P14 and adulthood (Figure~\ref{fig:2}d), suggesting more heterogeneous correlations in the adult state. In the analyzed dataset, this increase is not statistically significant (one-sided Mann--Whitney $U$ test, $p=0.21$; Supplementary Table~\ref{tab:fig2_tests}) and varies considerably between adult subjects, in line with results for the adult macaque motor cortex \cite{Dahmen2019}. This variability partly reflects two different recording configurations within the dataset (Supplementary Sec.~\ref{sec:supp_adult_hist}).
While our result should be interpreted with caution given the small sample size and differences in recording configurations, it is relevant to note that a large heterogeneity of pairwise correlations in adulthood has been reported previously in similar studies across regions of the mouse brain \cite{lr2,Pachitariu2026}.

The robust changes in synchrony, mean correlation and mode localization, the growing number of collective modes and the intermixing of the communities thus describe a reorganization of collective activity, from a highly coordinated state dominated by a delocalized mode toward a weakly correlated state with many localized modes.

\subsection{A minimal model for the developmental reorganization of neuronal activity}
\label{sec:model}

We consider the linear firing-rate model introduced in Sec.~\ref{sec:Methods}: a random sparse excitatory--inhibitory network of $N$ neurons that obeys Dale's law, with a fraction $f=0.8$ of excitatory neurons. Each connection is present with probability $q$, which sets the synaptic density, and existing excitatory and inhibitory couplings are distributed according to Gaussians with means $\mu_E$ and $-g\mu_E$, respectively, and standard deviation $\sigma$. We keep $N$, $f$ and $\sigma$ fixed (Sec.~\ref{sec:methods_model}) and vary the three parameters that correspond to the developmental changes reviewed in the Introduction: the connection probability $q$, the ratio $g$ of inhibitory to excitatory mean coupling, and the mean excitatory coupling $\mu_E$.

The network dynamics is stable as long as every eigenvalue of the
synaptic coupling matrix $J$ has a real part smaller than $1$ (equivalently, every eigenvalue of the effective coupling matrix $A=J-I$ has a negative real part). This boundary defines the critical point: as the network approaches it, the relaxation time of perturbations grows without bound, and fluctuations along the corresponding patterns become increasingly large. The spectrum of $J$ has two components that can be calculated analytically (Supplementary Sec.~\ref{sec:supp_spectrum}): an outlier eigenvalue $\lambda_{\mathrm{out}}$ and a bulk, which fills a disk in the complex plane of radius $r_s$ \cite{Rajan2006,tao2013outliers,benaych-georges2011}. The network can therefore approach the stability boundary in two distinct ways: through the outlier, or through the bulk.

\begin{figure*}
\includegraphics[width=\textwidth]{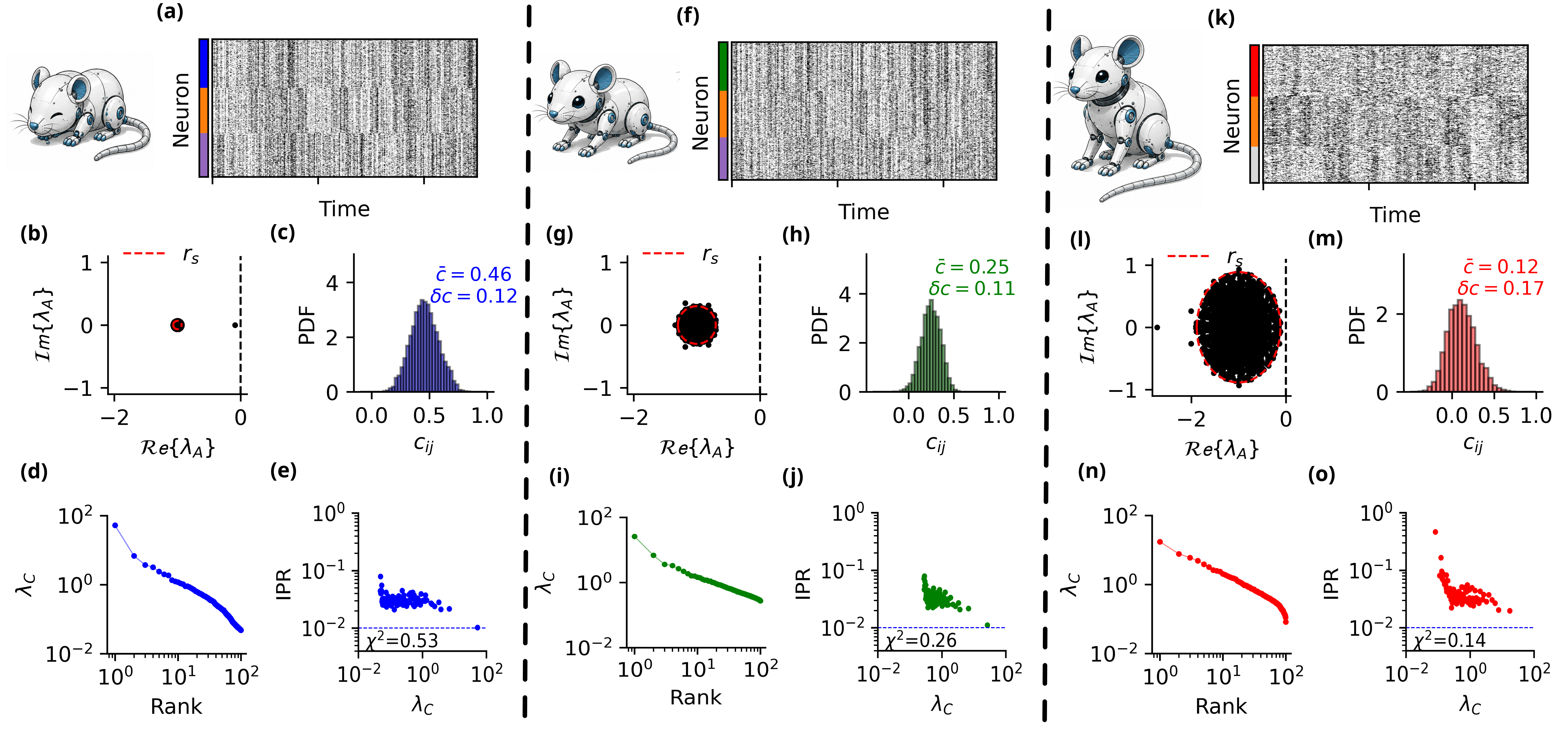}
\caption{\textbf{Activity features of the model at three stages of development.} Simulations of an Erd\H{o}s--R\'enyi network of $N=2000$ neurons with excitatory fraction $f=0.8$ and $\sigma\sqrt{N}=0.05$. Each neuron receives private noise and the structured background of its stage (see Sec.~\ref{sec:Methods}). 
(a--e) Early stage, near Type-I criticality ($q=0.44$, $g=1.7$ and $\mu_E\sqrt{N}=0.1$).
(a) Raster plot of the $z$-scored dynamical variables, showing highly synchronized neuronal activity. Variables ordered by detected functional community, marked by the colored bars on the left.
(b) Spectrum of the coupling matrix, showing a single near-critical mode with $\mathcal{R}e(\lambda_{A}) \approx 0^{-}$; dashed red circle: theoretical bulk radius $r_s$; dashed black line: $\mathcal{R}e(\lambda_A)=0$.
(c) Distribution of pairwise correlations, with a large average correlation.
(d) Principal component analysis (PCA), showing a dominant first component above a few weaker ones.
(e) Inverse participation ratio (IPR) of the principal components, indicating that the dominant component is highly delocalized (small IPR); dashed line: $1/N$ (fully delocalized mode); in the panel, synchrony $\chi^2$.
(f--j) Late developmental stage, between Type-I and Type-II criticality ($q=0.55$, $g=4$ and $\mu_E\sqrt{N}=0.3$; $\mathcal{R}e(\lambda_A)\approx-1$).
(k--o) Adult stage, near Type-II criticality ($q=0.25$, $g=5$ and $\mu_E\sqrt{N}=0.85$;$r_s\approx0.89$,$\mathcal{R}e(\lambda_A)\approx-2.9$).
Panels (c--e), (h--j) and (m--o) are computed from the exact long-time covariance of 100 neurons drawn from the largest functional community of the field of view (Sec.~\ref{sec:methods_model_analysis}).}
\label{fig:3}
\end{figure*}

In the first case, illustrated in Figure~\ref{fig:3}a--e ($q=0.44$, $g=1.7$, $\mu_E\sqrt{N}=0.1$), the spectrum of the effective coupling matrix has an isolated eigenvalue close to the stability boundary, well separated from a small bulk (Figure~\ref{fig:3}b; $\lambda_{\mathrm{out}}\approx0.91$, $r_s\approx0.07$). The corresponding eigenvector, in which nearly all neurons are co-active, takes very long to relax after a perturbation, so large, synchronous fluctuations along it dominate the activity (Figure~\ref{fig:3}a). Because fluctuations along slowly relaxing patterns have the largest variance, the covariance matrix of the activity is effectively low-rank, with a single dominant mode (Figure~\ref{fig:3}d). Accordingly, the mean pairwise correlation is large (Figure~\ref{fig:3}c), and the leading principal component is spread over the whole population, with an inverse participation ratio (IPR) close to $1/N$ (Figure~\ref{fig:3}e). This regime is known as \emph{Type-I criticality} \cite{Dahmen2019,types,martorell2024dynamically} (see also \cite{fontenele2026critical}), which we call \emph{one-mode} criticality.

In the second case, net inhibition keeps the global pattern in check, as in the balanced, asynchronous state of the adult cortex \cite{Renart2010}: the outlier eigenvalue is pushed far from the stability boundary ($\lambda_{\mathrm{out}}\approx-1.9$), and the bulk ($r_s\approx0.89$) approaches it instead, so that many eigenvalues come close to it together (Figure~\ref{fig:3}l; $q=0.25$, $g=5$, $\mu_E\sqrt{N}=0.85$). Many distinct patterns then relax slowly and are amplified at the same time. Each of them involves only part of the population, as shown by the highly localized eigenvectors (Figure~\ref{fig:3}o). Since no single pattern dominates, activity is desynchronized (Figure~\ref{fig:3}k): pairwise correlations are weak on average but broadly distributed (Figure~\ref{fig:3}m), and the principal-component spectrum has many sizable components and approaches a power law (Figure~\ref{fig:3}n). This regime is known as \emph{Type-II criticality}, which we call \emph{many-mode} criticality, and has previously been proposed to describe the activity of the adult cortex \cite{Dahmen2019,lr2}.

Figure~\ref{fig:3}f--j illustrates an intermediate state between the two critical regimes ($q=0.55$, $g=4$, $\mu_E\sqrt{N}=0.3$). Here the outlier eigenvalue has merged with the bulk ($\lambda_{\mathrm{out}}\approx0$), which has grown relative to the Type-I case but remains far from the stability boundary ($r_s\approx0.30$; Figure~\ref{fig:3}g). As a result, synchronous activity is largely lost (Figure~\ref{fig:3}f), the mean pairwise correlation decreases (Figure~\ref{fig:3}h), and the leading principal component becomes less dominant (Figure~\ref{fig:3}i) and more localized, as shown by its larger IPR (Figure~\ref{fig:3}j). This combination resembles what is observed in the data during late development.

Thus, as $q$, $g$ and $\mu_E$ follow the developmental changes, the model reproduces the experimentally observed progression from a single, delocalized collective mode toward a multimode regime of localized modes, by moving from near Type-I to near Type-II criticality.

In the first postnatal week, the somatosensory cortex receives spontaneous input from the periphery and the thalamus that is organized in space and largely disappears during the second postnatal week~\cite{khazipov2004early,yang2009three,mizuno2018patchwork}. In addition to the private noise that every neuron receives, we therefore add to the model a structured background that weakens with age and is absent in adults. It is a phenomenological complement to the network: its purpose is to capture secondary features of the early data that the network alone does not reproduce. The background is modelled as shared input from external sources of two kinds (see Sec.~\ref{sec:Methods}). \emph{Input groups} are input sources shared by whole groups of neurons. Their role is to produce the functional communities seen in the early-stage data, a structure that the random network alone cannot produce (Supplementary Secs.~\ref{sec:supp_bg_groups} and~\ref{sec:supp_bulk_outlier}). \emph{Input patterns} reach all neurons with random weights and very different strengths, a few strong and many weak. They supply subleading modes that decrease gradually with rank, as in the data at P7--P8 (compare Figures~\ref{fig:1}d and~\ref{fig:3}d), and the spread of the correlations, neither of which the network produces by itself at the early inhibitory-to-excitatory ratio (Supplementary Secs.~\ref{sec:supp_network_alone} and~\ref{sec:supp_bg_patterns}).

Interestingly, the functional communities are also present in the adult data, although the background is absent. In the many-mode regime they arise from the network itself: the activity is spread over many localized modes, each involving a different subset of neurons, so that neurons sharing a mode form a community.

The input does not change the couplings, so it leaves the spectrum of $J$, and with it the stability of the network, unchanged: it only shapes the activity around the regime set by the network. In the Supplementary we show that (i) heterogeneous private noise is not enough to produce these features (Supplementary Sec.~\ref{sec:supp_heterogeneity}); (ii) the results are robust to the choice of the profile of the input patterns (Supplementary Sec.~\ref{sec:supp_bg_families}); and (iii) for the dominant mode at P7--P8 to come from a common input, and not from proximity to Type-I criticality, the common input would have to be unrealistically large (Supplementary Sec.~\ref{sec:supp_alt_dominant}).

\subsection{Developmental trajectories in parameter space}
\label{sec:trajectories}
 
\begin{figure*}
\includegraphics[width=\textwidth]{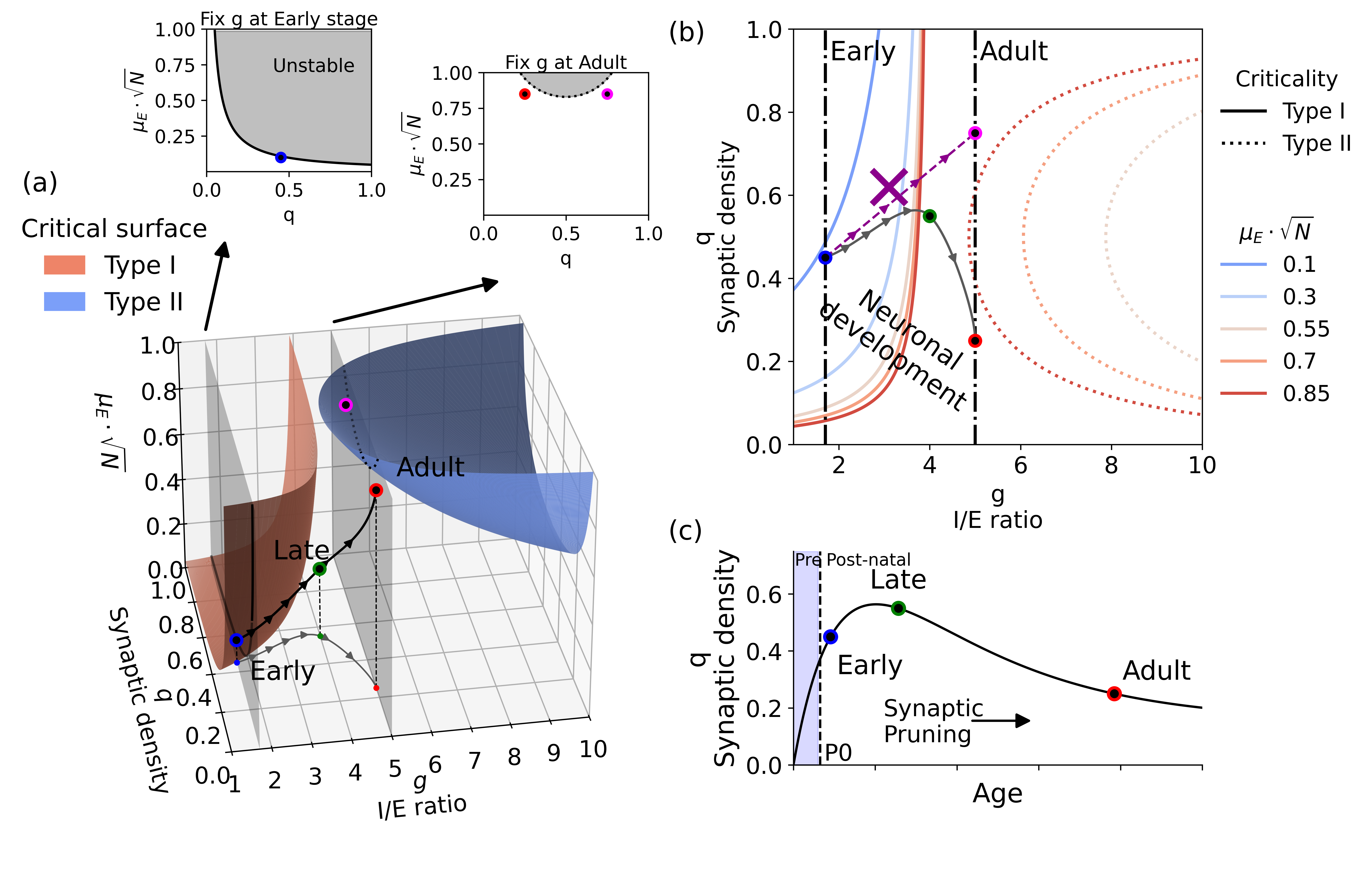}
\caption{\textbf{Developmental trajectories in the parameter space of the model.}
(a) Three-dimensional phase diagram defined by the main control parameters of the model:
synaptic density, described by the connection probability $q$ of the Erd\H{o}s--R\'enyi network,
inhibitory-to-excitatory weight ratio $g$, and scaled mean excitatory weight
$\mu_E\sqrt{N}$.
The Type-I and Type-II critical surfaces are shown in red and blue, respectively.
A hypothetical developmental trajectory (black line with arrows) connects the early stage
($g=1.7$, blue dot) to the adult stage ($g=5$, red dot), using the values reported in
Ref.~\cite{zhang2011} for layer IV pyramidal neurons at P8 and P30; the magenta dot is the end of the trajectory that increases $q$ (see b).
Insets show projections of the critical surfaces onto the
$\mu_E$--$q$ plane at the P8 and P30 values of $g$.
(b) Projection onto the $q$--$g$ plane.
Type-I (solid) and Type-II (dotted) critical curves are shown for different values of
$\mu_E\sqrt{N}$.
At the early stage (blue dot), the system lies close to Type-I criticality.
Along the dark gray line with arrows, $q$ first increases and then decreases, moving the network from near Type-I toward near Type-II
criticality within the stable region. The trajectory that increases $q$ (magenta dashed line with arrows) also reaches a stable near-critical state, but is not compatible with synaptic pruning (magenta cross).
(c) Schematic developmental time course of the connection probability: it first increases after birth and is subsequently
reduced by synaptic pruning.
The early, late and adult stages are those of Fig.~\ref{fig:3}.
Surfaces computed with $N=2000$, $f=0.8$ and $\sigma\sqrt{N}=0.05$.}
\label{fig:4}
\end{figure*}

We next ask how changes in the model
parameters can drive the system between the two critical regimes while
maintaining dynamical stability. We examine the parameter space spanned by $q$, $g$ and $\mu_E$, restricted to the stable region. The three-dimensional phase diagram contains two critical surfaces,
corresponding to the two spectral routes to instability (Figure~\ref{fig:4}a): the Type-I surface, where the outlier reaches $1$ (red), and the Type-II surface, where the radius of the bulk reaches $1$ (blue).
 
Experimental measurements indicate that the balance between excitation and
inhibition changes substantially during postnatal development, with an increase in the inhibitory-to-excitatory synaptic strength ratio $g$,
accompanied by a more modest increase in the mean excitatory synaptic
strength $\mu_E$ \cite{zhang2011}. Motivated by these observations, we consider a
developmental trajectory in which both $g$ and $\mu_E$ increase
(black line with arrows in Figure~\ref{fig:4}a), with $g$ rising from $1.7$ to $5$, the values reported for layer IV pyramidal neurons at P8 and P30 \cite{zhang2011}. The trajectory starts at the early stage of Figure~\ref{fig:3}, close to the Type-I critical surface.
As $g$ and $\mu_E$ increase, however, the two critical surfaces approach one
another, and if the connection probability stayed at its early value, the network would
be unstable at the observed adult ratio, $g=5$ \cite{zhang2011} (with $\mu_E\sqrt{N}=0.85$).

Changes in synaptic density can compensate for this. In the
$q$--$g$ projection (Figure~\ref{fig:4}b), increasing or decreasing $q$
moves the system toward regions with a larger stability margin, so that the other parameters can vary substantially while the dynamics remain stable, which means that no fine-tuning is required.
Along the trajectory we consider (dark gray line with arrows in Figure~\ref{fig:4}b), the connection probability first rises from the early to the late stage, as synapses form during the second postnatal week \cite{nakazawa2020developmental}, and then decreases toward the adult stage, as in the loss of synapses that follows the developmental peak of synaptic density \cite{Faust2021,Neniskyte2017}. Along this trajectory, the decrease is needed: at the adult couplings, the connection probabilities of the early and late stages lie in the unstable region ($0.39<q<0.61$ at $g=5$, $\mu_E\sqrt{N}=0.85$). An increase of $q$ (magenta dashed line with arrows) also reaches a stable state, but it is not consistent with synaptic pruning, a well-established developmental process with important computational implications \cite{Johnson_2010,Millan2018,millan2019,MILLAN2021}. 
 
The shape of the developmental trajectory we consider is only inspired by the time course of synaptic density (Figure~\ref{fig:4}c): what the model requires is a lower connection probability in adults, not a particular time course. Supplementary Sec.~\ref{sec:supp_trajectory} follows the measures of Figures~\ref{fig:2} and~\ref{fig:3} at seven points along this trajectory (Supplementary Fig.~\ref{fig:S_trajectory}).
 
These results show that the known developmental changes in synaptic strength and
synaptic density can be coordinated so as to move the network from a
Type-I-like toward a Type-II-like regime without compromising
stability and without requiring fine-tuning. We discuss the scope of this model-based hypothesis, and predictions that follow from it, in Sec.~\ref{sec:Discussion}.

\subsection{Informational structure across the phase diagram}
\label{sec:PIDmodel}
 
Next, we use partial information decomposition (PID) \cite{Williams2010,Barrett2015} to separate the information
that two neuronal populations provide about a target neuron into
redundant, unique and synergistic contributions (see Sec.~\ref{sec:Methods}). This decomposition
distinguishes information that is shared between sources from
information that is source-specific or emerges only from their joint activity.
 
\begin{figure*}
\includegraphics[width=\textwidth]{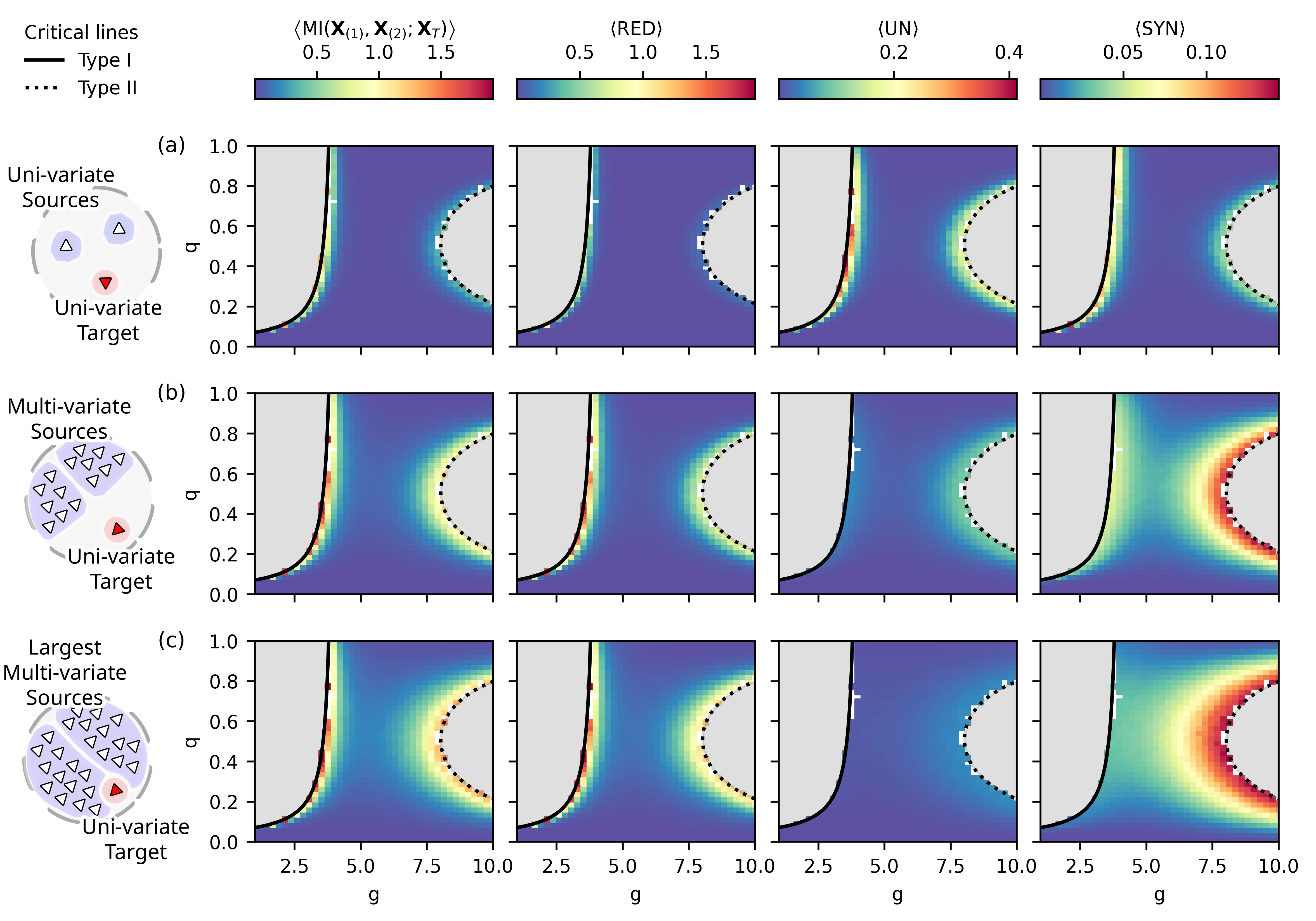}
\caption{\textbf{Informational structure of the network across the phase diagram.}
PID of the correlation structure of a 100-neuron subsystem embedded in a network of $N=2000$ neurons, with private noise only (network-intrinsic dynamics).
The neuron with the largest total absolute correlation with the other neurons is the target (see Methods), and the
source neurons are sampled at random from the subsystem. From left to right, the panels show the average mutual information (MI), redundancy
(RED), unique information (UN) and synergy (SYN) between the two
sources and the target.
(a) Single-neuron sources.
(b) Two groups of 13 neurons.
(c) Two groups of 49 neurons.
For all source sizes, the mutual information and its PID components are enhanced near
the critical lines, with redundancy providing the dominant contribution.
Single-neuron sources carry substantial unique information near both critical lines, whereas groups of neurons carry substantial synergy mainly near Type-II criticality.
Parameters: $\mu_E\sqrt{N}=0.5$, $\sigma\sqrt{N}=0.25$,
$f=0.8$ and $N=2000$.
Averages over 100 realizations of the network, with 100 randomly sampled
subsystems per realization and 100 randomly sampled pairs of sources for each source size.}
\label{fig:5}
\end{figure*}

Figure~\ref{fig:5} shows the informational structure of the network across a slice of the
phase diagram at constant $\mu_E$. To isolate the contribution of the dynamical regime, each neuron here receives only private noise (network-intrinsic dynamics). For single-neuron sources (Figure~\ref{fig:5}a), the total mutual information (MI) increases substantially
as the system approaches either type of criticality, as expected. Redundancy (RED)
is the dominant contribution, while unique information (UN) is also
prominent near both critical surfaces.
 
For groups of neurons (Figure~\ref{fig:5}b,c), the informational structure depends more
strongly on the type of criticality. Near Type-I criticality,
redundancy remains dominant, whereas synergy (SYN)
stays small. In contrast, approaching Type-II criticality
produces a pronounced increase in synergy. The multimode
regime thus supports a non-negligible fraction of information that cannot be
recovered from either group alone, but emerges from their
joint activity. Supplementary Sec.~\ref{sec:supp_phase_muE} shows the same phase diagram at different values of the mean coupling.
 
This dependence on group size reveals a functional distinction between
the two critical regimes. Although information increases near both types of
criticality, near Type-I criticality it is mostly shared across sources, consistent with a single collective
mode that every group samples. Near Type-II criticality, the joint activity of larger groups carries an additional synergistic contribution, consistent
with many localized modes that different groups sample differently. Since the developmental trajectory of Figure~\ref{fig:4} leaves the Type-I surface before approaching the Type-II one, passing far from both at the late developmental stage, the phase diagram implies that information first decreases and then increases during development  (Supplementary Fig.~\ref{fig:S_trajectory_pid}). We compare this prediction with the data in the next section.
 
\subsection{Comparison of informational structure between model and experimental data}
\label{sec:PIDdata}

\begin{figure*}
\includegraphics[width=0.85\textwidth]{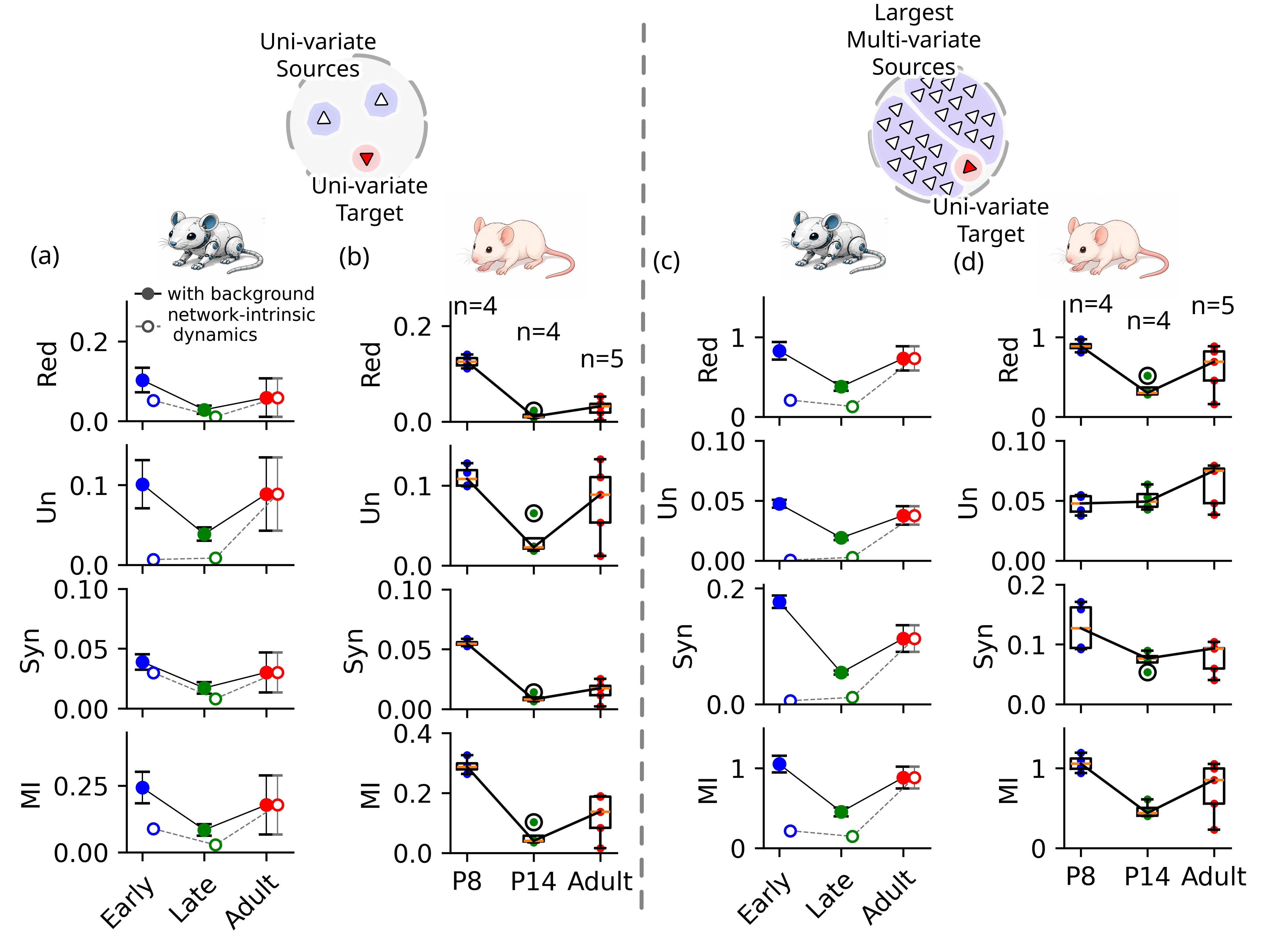}
\caption{\textbf{Comparison of the informational structure between model and experimental data.}
Partial information decomposition (PID) of P8, P14 and adult recordings and of the three stages of the model (Fig.~\ref{fig:3}). In a set of 100 neurons, the target is the neuron with the largest total absolute correlation with the other neurons (see Sec.~\ref{sec:Methods}), and the two sources are random disjoint groups of neurons.
Data: one point per subject ($n=4$, $4$ and $5$ at P8, P14 and adulthood), averaged over its analyzed groups of neurons, 30 random sets of 100 neurons and 1000 random pairs of sources per set, with the sampling bias removed by circularly shifting the target (see Sec.~\ref{sec:Methods}); boxes: median and quartiles over subjects; circles: outliers of the box plot.
Model: mean $\pm$ s.d. over 10 networks per stage, each averaged over 30 sets of 100 recorded neurons and 100 random pairs of sources per set, from the exact long-time covariance. Filled markers: model with the structured background of each stage (Sec.~\ref{sec:Methods}); open markers and dashed lines: the network-intrinsic dynamics of the same networks (private noise only).
(a--b) Single-neuron sources, for the model (a) and the data (b).
(c--d) Groups of 49 neurons, for the model (c) and the data (d). 
Comparisons between P14 and adults (one-sided Mann--Whitney $U$ tests) were not significant for any atom or source size (Supplementary Table~\ref{tab:fig6_data_tests}).}
\label{fig:6}
\end{figure*}

To compare the model with the data, we apply the same Gaussian PID to the experimental covariance matrices, so that model and data are compared at the level of their covariance structure (see Sec.~\ref{sec:Methods}).
We compare P8, P14 and adult recordings with the early, late and adult stages of the model (Figure~\ref{fig:3}), with sources of single neurons and of neuron groups. For the model, we show both the network with the structured background and its network-intrinsic dynamics alone (filled and open markers in Figure~\ref{fig:6}), so that the contribution of each part can be distinguished clearly.

For single-neuron sources (Figure~\ref{fig:6}a,b), the model with the background reproduces the developmental pattern of the data. The total mutual information as well as each of its components decrease from early development to P14 and increase again toward adulthood. Redundancy (RED) is the dominant contribution in early development, with a smaller synergistic contribution, while unique information (UN) grows in relative weight at later stages, as the two sources become more differentiated in what they convey about the target. The network-intrinsic dynamics follows the same course, only at the early stage it carries less unique information than the data. 

For groups of neurons (Figure~\ref{fig:6}c,d), the model with the structured background again follows the tendencies of the data at every stage. Redundancy dominates, redundancy and mutual information dip at the late stage, synergy (SYN) is substantial in early development and lower at P14, and unique information is small throughout. In the data, the median redundancy and synergy are $0.89$ and $0.13$~nats at P8, $0.30$ and $0.08$ at P14, and $0.69$ and $0.09$ in adults (Supplementary Tables~\ref{tab:fig6_data_tests} and~\ref{tab:supp_pid_tests}). The network-intrinsic dynamics reproduce the adult stage, where the many-mode regime of the network sets the informational structure, but at the early stage they have almost no synergy and miss most of the redundancy, mutual information and unique information of large groups. This means that in the model, these come from the input that the network receives in early development, not from its dynamical regime (Supplementary Sec.~\ref{sec:supp_background}).

The origin of the early synergy can be read from the correlation structure.
Because the PID is evaluated on Gaussian distributions, it is fully determined
by the covariance matrix. Under the MMI
definition (see Sec.~\ref{sec:Methods}), synergy is the information provided jointly by the two sources
minus that provided by the more informative one. It therefore depends on two
properties of the correlation structure: the overall strength of correlations,
which sets the total information available, and the mode structure, which sets
how that information is divided. When a single mode dominates, as in the network-intrinsic dynamics near Type-I criticality (no subleading components above the bulk), each source
group already captures it, and observing both adds little. At P7--P8,
correlations are strong and several subleading modes carry appreciable variance (Figure~\ref{fig:1}d), so
the two groups can sample them differently and their combination can become
informative. In the model, the input patterns provide these subleading modes, and with them the early synergy, for any profile of input strengths with a few strong and many weak sources (Supplementary Sec.~\ref{sec:supp_bg_families}). Early activity is thus dominated by one collective mode, but not reduced to it. The same reasoning explains why synergy in adulthood does not exceed its early value
despite the richer spectrum: more modes contribute, but correlations are much
weaker on average. More generally, summary statistics such as the mean and
spread of pairwise correlations or the leading eigenvalue do not determine
the informational structure, which depends on the full spectrum.

In both model and data, the mutual information is lowest at the late developmental stage. In the model, this non-monotonic course is clearly predicted by the phase diagram and has a simple origin: the input that shaped the early activity has faded, and the network has not yet approached many-mode criticality. In the data it is a trend: given the small number of subjects, the comparisons of P14 with the early and adult stages are not significant (Supplementary Fig.~\ref{fig:S_pid_ages}, for every developmental day, and Supplementary Tables~\ref{tab:fig6_data_tests} and~\ref{tab:supp_pid_tests}), a point we return to in the Discussion.
\section{Discussion}
\label{sec:Discussion}

The fall in synchrony and mean correlation of neural activity during the second postnatal week of mouse developing cortex is well established \cite{Golshani2009,Chini2022}. 
In slices of the mouse barrel and auditory cortex, spontaneous activity first forms modular, spatially compact groups of co-active neurons (until P8), then recruits a large fraction of the network in global events (P9--P13), and from P14 breaks into sparse, intermingled groups \cite{frye2016spontaneous}; the dominant mode of our early recordings and the intermixing of our functional communities are consistent with this course. Our model adds that functional communities have different origins early in development and in adults. Early on, they are imposed by the input groups, since a single delocalized mode near Type-I criticality leaves the network alone unable to group neurons. In adults, they can arise from the network itself, as neurons sharing one of the many localized modes near Type-II criticality form a community.
At the millimeter scale, the dimensionality of spontaneous activity increases with age in the ferret cortex \cite{Powell2025}, also in line with the growing number of collective modes we observe. 
By combining cellular resolution with spectral analyses, our work uncovers the structure behind these trends: the leading mode not only loses weight but also becomes localized, the number of modes above the sampling noise grows consistently within animals, and the dispersion of pairwise correlations, which the mean correlation does not constrain, decreases during the second postnatal week. 
These are the quantities that distinguish the two types of criticality \cite{Dahmen2019,Hu2022}, and it is their joint change, rather than any single one, that we read as a transition between them.
This reading does not depend on fine-tuning the model to the data: the signatures follow from where the network lies relative to the two critical surfaces, so any stable trajectory in the parameter space that moves from near one critical surface toward the other produces them.

Previous models have linked the developmental decorrelation to the maturation of synaptic strengths (see \cite{Gjorgjieva2024} for a review). 
In a spiking network with all-to-all connectivity, increasing the ratio of inhibitory to excitatory conductances decorrelates activity \cite{Chini2022}, and in a mean-field model with short-term plasticity, the transition from synchronized to sparse activity requires a parallel refinement of excitatory and inhibitory synaptic efficacies \cite{Rahmati2017}. 
Neither model separates the number of synapses from their strength: connectivity is fixed in the former, and in the latter changes in synapse number can only enter through a single efficacy per connection type, which first increases and then decreases with age. 
Our model separates them. The synaptic strengths can then grow monotonically, as measured conductances do \cite{zhang2011}, while the synaptic density follows its own course, and the two play different roles.
As in Rahmati et al. \cite{Rahmati2017} and in line with evidence that cortical circuits operate as inhibition-stabilized networks \cite{ozeki2009inhibitory,sanzeni2020inhibition} in adults, our network model is inhibition-dominated.

Network and input play different roles in this picture. 
The development of the network sets the dynamical regime: changing the input alone cannot produce the transition (Supplementary Sec.~\ref{sec:supp_input_only}). 
This agrees with experiments showing that desynchronization occurs without whisker input and synchronized activity persists without thalamic input \cite{Golshani2009,nakazawa2020developmental}. 
The fading developmental input instead shapes the activity around the regime set by the network: in the model at the early stage, it supplies the functional communities, the subleading collective modes and the spread of correlations, as well as much of the informational structure of groups of neurons at that stage.

The developmental input in our model is stylized as structured background: recurrent structure absent in a random network, such as cell-type-specific or spatially organized connectivity, could provide part of the same early structure. 
Future models could include short-term plasticity, cell-type-specific and spatially structured connectivity, and more detailed inhibitory circuitry \cite{Guan2017}, and ask whether such structure sustains part of the early subleading modes. 

Beyond what the correlation spectrum reveals, the information-theoretic analysis we perform here, for the first time on developmental data at cellular resolution, characterizes how information is distributed across neurons. In both model and data, redundancy dominates at all stages, and the synergy between groups of neurons is already substantial early in development. In the model, however, early and adult synergy have different origins. Near one-mode criticality, the network itself produces almost purely redundant information, because all groups of neurons follow the same mode, and the early synergy comes from the weaker modes added by the developmental input. Near many-mode criticality, synergy between groups of neurons arises from the many near-critical modes of the network itself. A similar informational structure can thus reflect different mechanisms, and synergy at the cellular scale should not, on its own, be read as a marker of maturity.

In recordings of awake mouse visual cortex, both spontaneous and in the presence of visual stimulation, redundancy between neurons exceeds synergy on average \cite{Rajpal2026}, consistent with the redundancy-dominated structure we find in adults. The absence of a developmental increase in synergy that we observe contrasts with macroscale recordings, in which synergy among brain regions is substantial in adults \cite{Luppi2022,varley2023information} and emerges around birth in human infants \cite{varley2025emergence}. 
Two differences may contribute. The first is scale: in both model and data, synergy is more prominent for larger groups of neurons, so the synergistic organization associated with many-mode criticality may become more pronounced at population sizes beyond those accessible here. 
The second is the region: in humans, redundancy is prominent in sensorimotor regions and synergy in association and frontal cortices \cite{Luppi2022}, and in infants synergy appears first in frontal regions \cite{varley2025emergence}. 
The dominance of redundancy in our somatosensory recordings is in line with this picture.

The model also qualifies the relation between synergy and criticality. Information measures, synergy among them, have been linked to the proximity of phase transitions, in models \cite{Marinazzo2019,menesse2024} and in cortical recordings \cite{Rajpal2026}. In our network, however, the type of criticality matters: near one-mode criticality, information is almost purely redundant, whereas near many-mode criticality the synergy between groups of neurons grows. In the data we analyzed, this relation is masked during development, because early synergy, which our framework attributes to the developmental input, is at least as large as in adults. Testing whether network-generated synergy grows near many-mode criticality requires separating input-driven from network-driven synergy, by silencing the early input, or by comparing adult states that differ in their proximity to criticality.

Our results rest on a limited dataset: the number of subjects is small, and the developmental and adult recordings come from different animals and different datasets, with different indicators, frame rates and recording configurations;
the adult recordings also use loose criteria for cell identification (see Methods of \cite{Pachitariu2026}). 
Between-subject variability is therefore substantial, mainly in adults, and several comparisons, in particular between P14 and adulthood, are not statistically significant, which should not be read as evidence that the corresponding quantities remain unchanged. 
Testing the picture proposed here will require longitudinal recordings of more animals with a single preparation and imaging setup, ideally from earlier ages, including the transient period of relative quiescence reported in the mouse somatosensory cortex \cite{Dominguez2021}, into adulthood.

The one-mode to many-mode criticality framework leads to predictions that can be tested with existing approaches. 
First, silencing the early input should reduce the subleading collective modes, the spread of correlations and the synergy between groups of neurons, while leaving the dominant mode largely intact. 
Recordings in which the sensory thalamus is silenced around P9 \cite{nakazawa2020developmental} could be reanalyzed with the measures used here, and new experiments could combine input silencing with longitudinal population imaging. 
Second, between the two regimes the network lies far from both types of criticality, so the dispersion of correlations and the mutual information measured by PID should reach a minimum between the end of the second postnatal week and adulthood; our data show this only as a trend, at P14. Longitudinal recordings from P14 to P30 would test it: in hippocampal CA1, for instance, the fourth postnatal week marks a transition in functional organization \cite{leprince2026distinct}. 
Third, preventing synaptic loss while inhibition matures is expected to shift network activity toward a many-mode instability, characterized by large, long-lasting fluctuations distributed across multiple modes in a denser network. 
Finally, the model predicts that delaying the maturation of inhibition prolongs the one-mode features of early activity. This agrees with experiments showing that somatostatin-expressing interneurons control the timing of the developmental desynchronization \cite{modol2024somatostatin} and could be tested more directly by experiments designed for this purpose.

Transient alterations of activity during development can durably modify circuit maturation \cite{Bitzenhofer2021}, and early circuit defects can contribute to later disease \cite{Braz2022}. Deviations from a developmental trajectory like the one considered here, through altered inhibitory maturation or changes in the timing and extent of synaptic pruning, could therefore lead to qualitatively different dynamical states, and this framework may offer a useful lens on conditions in which excitation--inhibition balance and synaptic pruning are disrupted, such as autism and schizophrenia \cite{Habela2016,Howes2023,Nishi2025}.

\section{Conclusion}

Our results answer the three questions raised in the introduction. First, the developmental decorrelation of cortical activity is usually summarized by a decrease in synchrony and mean correlation but following the full collective structure of activity reveals a coordinated reorganization of the dynamical regime: a single dominant collective mode gives way to many localized ones, as the cortex moves from the vicinity of Type-I (one-mode) criticality toward Type-II (many-mode) criticality. Second, the known circuit changes, namely the maturation of the excitation-inhibition balance, synaptic pruning and the fading of early input, suffice in a minimal model to reproduce this progression, keeping the network stable without fine-tuning. Third, this transition reorganizes the informational structure of activity. Synergy is high early in development and in the adult cortex but lower in between. Our model suggests that these two high-synergy states have different origins and that the transient decline marks a crossover between them: early synergy is inherited from shared input, whereas adult synergy is generated purely by recurrent interactions. In particular, endogenous synergy grows as the network approaches Type-II criticality, which links the informational structure of neuronal activity to the criticality framework.

\section{Methods}
\label{sec:Methods}

\subsection{Experimental data and preprocessing}

We analyzed publicly available calcium-imaging recordings of spontaneous neuronal activity in the mouse somatosensory cortex at different stages of postnatal development. Data from early and late postnatal development (P7--P14) were obtained from the Zenodo repository associated with \cite{Majnik2025}. This dataset consists of longitudinal two-photon calcium-imaging recordings acquired from the mouse barrel cortex during the second postnatal week, with the same field of view imaged repeatedly across consecutive days. In particular, the dataset provides longitudinal tracking of individual neurons across development, allowing the activity of the same neuronal population to be followed over multiple developmental stages \cite{Majnik2025}. We used six mice, each recorded on six or seven consecutive days between P7 and P14 (GCaMP8m, 30~Hz frame rate).
From the Suite2p regions of interest~\cite{Stringer2026}, we subtracted the neuropil signal (coefficient $0.8$), computed $\Delta F/F$ with a running baseline (8th percentile over 20~s) and deconvolved it with OASIS~\cite{friedrich2017fast} as implemented in Suite2p.

For the adult stage ($>$P30), we analyzed publicly available calcium-imaging recordings from the sensorimotor cortex reported in \cite{Pachitariu_data_2026}. The recordings were obtained from adult mice and consisted of spontaneous neuronal activity recorded by two-photon calcium imaging. We used the somatosensory-cortex recordings of five mice to provide a reference for the mature state of cortical activity: two imaged in a single optical plane and three in four planes (22~Hz per plane), keeping the cells with signal-to-noise ratio above $0.6$ and analysing each imaging plane separately.

For the longitudinal developmental dataset, we first restricted the analysis to neurons that were successfully tracked across all available recording days for a given subject. This procedure ensures that the neuronal population considered at different developmental stages corresponds to the same set of cells, avoiding changes in the analyzed population due to neuronal turnover or tracking dropout. The resulting neuronal activity traces were then used to characterize the temporal correlation structure of the population.
 
\subsection{Temporal coarse-graining and correlation analysis}
 
Let $f_{i}(t)$ denote the deconvolved fluorescence signal of neuron $i$. To characterize the correlation structure of neuronal activity on the timescale relevant to the collective dynamics, we coarse-grained the deconvolved signals over non-overlapping temporal windows of duration $\Delta T=1\,\mathrm{s}$. Specifically, we defined the coarse-grained activity as
 
\begin{equation}
s_i(t) =
\frac{1}{\sqrt{\Delta T}}
\sum_{\tau \in [t,t+\Delta T)}
f_{i}(\tau).
\end{equation}
 
The resulting coarse-grained activity variables $s_i(t)$ were used to construct the neuronal correlation matrix,
\begin{equation}
C_{ij} =
\mathrm{corr}\left[s_i(t),s_j(t)\right],
\end{equation}
computed over the first 1200~s of each developmental recording, and over each consecutive 1200-s segment of the adult recordings, all measures being averaged over segments. We refer to $C$ as the long-time correlation matrix \cite{MoralesMunoz2021,Hu2022,Dahmen2019}, as it characterizes correlations accumulated over the full recording rather than correlations at specific temporal lags.
 
\subsection{Functional community detection}
 
Functional communities were detected in each recording from the correlation matrix $C$ of all its neurons, used as a weighted network with negative correlations set to zero. Since the Louvain algorithm \cite{Blondel2008} is stochastic, we combined 50 runs by consensus clustering \cite{Lancichinetti2012}: neurons were linked by the fraction of runs in which they were assigned to the same community (links below 0.5 removed), and Louvain was applied again to this consensus network until all runs agreed. 
We kept communities whose neurons were grouped together in at least $80\%$ of the runs on average, and whose cohesion $\kappa = (\bar{c}_{\mathrm{in}} - \bar{c}_{\mathrm{out}})/\bar{c}_{\mathrm{in}}$ was at least half the largest cohesion among the stable communities of the same recording, where $\bar{c}_{\mathrm{in}}$ is the mean correlation between neurons of the community and $\bar{c}_{\mathrm{out}}$ the mean correlation between its neurons and the rest of the population.
This criterion follows the local definition of a community as a group of nodes more strongly connected with each other than with the rest of the network \cite{Fortunato2010}.
 
A partition into communities is meaningful only if the activity has more than one collective mode. We therefore counted the eigenvalues of $C$ above a noise level, the largest eigenvalue after circularly shifting each neuron's activity by an independent random lag (maximum over 20 shifts).
Recordings with fewer than two significant modes, or without accepted communities, were analysed as a single population. Otherwise we analysed the communities with at least 100 neurons, a size large enough to estimate the distribution of pairwise correlations and the spectrum and eigenvectors of the correlation matrix. Recordings whose communities were all smaller but covered most of the neurons were excluded. Unless otherwise stated, all analyses were performed independently for each analysed group. Representative results for two subjects are presented in Fig.~\ref{fig:1}: the P7 and P13 developmental stages correspond to the same subject from the developmental dataset, while the adult data correspond to a different subject from the adult dataset \cite{Pachitariu_data_2026}.
 
As a control, every measure was also computed on random sets of 100 neurons drawn from all the neurons of each recording, without community detection (Supplementary Fig.~\ref{fig:S_allcells}).
 
\subsection{Sets of neurons and summary measures}
 
All measures were computed on random sets of $100$ neurons, $30$ sets per analysed group, so that groups of different sizes are compared on equal terms. For each set we computed the correlation matrix and, from its off-diagonal entries pooled over the sets, the mean $\bar{c}$ and the standard deviation $\delta c$ of the pairwise correlations; the eigenvalues, the IPR of the principal components and the synchrony $\chi^2$ (defined below) were averaged over the sets. Each measure was then averaged over the analysed groups of a subject and day (adults: over imaging planes and 1200-s segments), giving one value per subject and day. In Fig.~\ref{fig:1}, correlations are pooled over the sets of each community shown, and eigenvalues and IPRs are averaged at each rank. P7, with a single analysed subject, is shown in Fig.~\ref{fig:1} but left out of the comparisons across ages.
 
\subsection{Sampling noise of the correlations}
 
Pairwise correlations estimated from a finite recording fluctuate around their true values, which broadens the measured distribution of correlations and inflates $\delta c$. We estimated this contribution with circularly shifted surrogates~\cite{Yuan2024}. For each set of 100 neurons, the coarse-grained activity of every neuron, $s_i(t)$, was circularly shifted by an independent random lag (uniform between 1 and $T-1$ windows, 20 repetitions). 
The shifts keep each neuron's activity distribution and, except at the single wrap-around point, its autocorrelation, including the slow calcium dynamics, as well as the recording length, but remove the correlations between neurons. For the adult recordings, correlations of the shifted data were averaged across the 1200-s segments, exactly as for the original data. 
The same surrogates define the noise level of the eigenvalue spectrum (dashed lines in Figure~\ref{fig:1}): the spectrum of the correlation matrices of the shifted data, averaged over shifts, neuron sets and the communities shown.
 
The standard deviation of the correlations of the shifted data, $\delta c_{0}$, is the sampling error of a correlation whose true value is zero, $\delta c_{0}\simeq 1/\sqrt{T_{\mathrm{eff}}}$, where $T_{\mathrm{eff}}$ is the effective number of independent samples, smaller than the number of windows because of the autocorrelation of the activity. For Gaussian variables with true correlation $\rho$, the sampling variance is approximately $(1-\rho^{2})^{2}/T$~\cite{Ferguson1996}. Replacing $T$ by $T_{\mathrm{eff}}$, an approximation for autocorrelated signals, gives the noise level of $\delta c$ at the observed correlations,
\begin{equation}
\delta c_{\mathrm{noise}} = \delta c_{0}\,\sqrt{\left\langle \left(1-c_{ij}^{2}\right)^{2}\right\rangle},
\end{equation}
where $\langle\cdot\rangle$ is the average over pairs, pooled over the 100-neuron sets. Since sampling noise and the true spread of the correlations add in quadrature, the spread corrected for sampling noise is
\begin{equation}
\delta c^{*} = \sqrt{\max\left(\delta c^{2}-\delta c_{\mathrm{noise}}^{2},\,0\right)}.
\end{equation}
 
\subsection{Principal component analysis and mode localization}
 
To characterize the collective modes of neuronal activity, we performed principal component analysis (PCA) on the neuronal correlation matrix $C$. The eigenvalue decomposition
\begin{equation}
C v_k = \lambda_k v_k
\end{equation}
defines the principal components $v_k$ and their corresponding eigenvalues $\lambda_k$. The number of collective modes above the sampling noise (Supplementary Fig.~\ref{fig:S_modes}) is the number of eigenvalues larger than the largest eigenvalue of the circularly shifted data (maximum over 20 shifts).
 
To quantify the localization of each principal component, we calculated its inverse participation ratio (IPR),
\begin{equation}
\mathrm{IPR}_k = \sum_{i=1}^{N} |v_{k,i}|^4,
\end{equation}
where the eigenvectors are normalized such that $\sum_i |v_{k,i}|^2=1$. Low IPR values indicate that a mode is distributed across many neurons, whereas high values indicate that its contribution is concentrated in a smaller subset of neurons. For a completely delocalized mode with equal contributions from all $N$ neurons, $\mathrm{IPR}=1/N$.
 
\subsection{Synchrony measure}
 
To quantify how strongly neurons share a common population-wide fluctuation, we used the synchrony measure $\chi^{2}$ (``neuron coherence'' in~\cite{GolombRinzel1994}; see also~\cite{Golomb2007}), computed on the coarse-grained activity ($\Delta T = 1$~s windows): the variance of the population-average activity $m(t)=\frac{1}{N}\sum_{i} s_i(t)$ relative to the mean single-neuron variance,
\begin{equation}
\chi^{2}=\frac{\mathrm{Var}[m(t)]}{\frac{1}{N}\sum_{i=1}^{N}\mathrm{Var}[s_i(t)]}=\frac{u^{T}\Sigma u}{\mathrm{Tr}\,\Sigma},\qquad u=\frac{\mathbf{1}}{\sqrt{N}},
\label{eq:chi2}
\end{equation}
where $\Sigma$ is the covariance matrix of the coarse-grained activity $\mathbf{s}(t)$; $\chi^{2}$ is thus the fraction of the total variance along the uniform direction $u$. It equals 1 when all neurons have identical activity and $1/N$ when they are independent. 
Because it is computed on windows of $\Delta T = 1$~sec, $\chi^{2}$ measures shared zero-lag fluctuations at this timescale rather than the precise synchrony of individual neurons. For neurons with equal variances, $\chi^{2}=1/N+(1-1/N)\,\bar{c}$, so for large $N$ it approaches the mean pairwise correlation; unlike $\bar{c}$, it weighs each neuron by its variance.

\subsection{Minimal firing-rate model}
\label{sec:methods_model}

To investigate the dynamical mechanisms underlying the developmental changes observed in the experimental data, we consider a minimal linear firing-rate model. The linear dynamics can be interpreted as a linearization of an underlying nonlinear neuronal dynamics around an operating point, providing an effective description of population-level fluctuations. Linear-response approaches of this type have been shown to provide a useful framework for relating the covariance structure and dynamical state of neuronal populations to their effective connectivity \cite{Pachitariu2026,Hu2022,Dahmen2019,lr1}. Following \cite{Dahmen2019}, the dynamics of $N$ interacting neuronal units are described by
\begin{equation}
    \der{\mathbf{x}(t)}{t}
    =
    \frac{1}{\tau}
    \left[
    A\mathbf{x}(t)+\boldsymbol{\xi}(t)
    \right],
    \label{eq:lrm}
\end{equation}
where $\mathbf{x}(t)=[x_1(t),\ldots,x_N(t)]^T$ is the vector of neuronal activity, $A=J-I$ is the effective dynamical coupling matrix, and $J_{ij}$ denotes the synaptic coupling from neuron $j$ to neuron $i$. Here, $\tau$ is the characteristic timescale of the neuronal dynamics, which we set to $\tau=1$, and $\boldsymbol{\xi}(t)$ is the external input, a Gaussian white noise with zero mean and covariance $\langle\boldsymbol{\xi}(t)\boldsymbol{\xi}^T(t')\rangle=Q\,\delta(t-t')$. The matrix $Q$ describes everything that drives the neurons from outside the network and is specified below. We use networks of $N=2000$ neurons.

The stability of the linear system is determined by the spectrum of $A$. The system is stable when all eigenvalues of $A$ have negative real parts, and approaches the stability boundary when the eigenvalue with the largest real part approaches zero.

\subsubsection{Sparse excitatory--inhibitory connectivity}

Sparsity is known to qualitatively reshape network dynamics in excitatory--inhibitory networks, producing phenomena such as low-activity intermediate phases, asynchronous states, and hysteresis that do not arise in fully connected architectures \cite{Menesse2023,jensensforce,CorralLpez2022}, and it alters the stability of random networks obeying Dale's law \cite{harris2023spectra}. Motivated by this, the synaptic coupling matrix $J$ is taken to describe a random sparse excitatory--inhibitory (EI) network. A fraction $f$ of the neurons is excitatory, while the remaining fraction $1-f$ is inhibitory; we use $f=0.8$ throughout, since the fraction of cortical GABAergic neurons remains approximately constant across development \cite{sahara2012fraction}. Each potential connection is present independently with probability $q$, such that
\begin{equation}
J_{ij}
=
X_{ij}
\left(
M_{ij}+J^{(0)}_{ij}
\right),
\label{eq:sparse_J}
\end{equation}
where $X_{ij}$ is a Bernoulli random variable with
\begin{equation}
X_{ij} =
\begin{cases}
1, & \text{with probability }q,\\
0, & \text{with probability }1-q.
\end{cases}
\end{equation}
The mean coupling depends on the presynaptic neuron according to
\begin{equation}
M_{ij} =
\begin{cases}
\mu_E, & j\ \text{excitatory},\\
-g\mu_E, & j\ \text{inhibitory},
\end{cases}
\end{equation}
where $\mu_E>0$ is the mean excitatory coupling and $g>0$ is the ratio between the magnitudes of inhibitory and excitatory mean couplings. The heterogeneous component $J^{(0)}$ is drawn from a zero-mean Gaussian distribution with standard deviation $\sigma$,
\begin{equation}
J^{(0)}_{ij}\sim\mathcal{N}(0,\sigma^2),
\end{equation}
with $\sigma\sqrt{N}=0.05$ for the model stages and critical surfaces of Figs.~\ref{fig:3}, \ref{fig:4} and~\ref{fig:6}, and $\sigma\sqrt{N}=0.25$ for the phase diagram of Fig.~\ref{fig:5}. For simplicity, we use the same variance $\sigma^{2}$ for both neuronal populations.
 
\subsubsection{Private noise and structured background}
\label{sec:methods_background}
 
Every neuron receives private noise, independent across neurons, of variance $p$. When this is the only input, $Q=p\,I$: no input is shared between neurons, and every correlation is generated by the coupling. We call this regime the network-intrinsic dynamics. The phase diagram of Fig.~\ref{fig:5} is computed in this regime (with $p=1$).

For the model stages of Figs.~\ref{fig:3} and~\ref{fig:6}, motivated by the spatially organized spontaneous input of the early cortex (Sec.~\ref{sec:model}), we add a structured background input,
\begin{equation}
Q = p\,I + s\,BB^{T},
\label{eq:background}
\end{equation}
with $p=0.5$. Each column of $B$  is one input source, white noise of unit variance, and its entries are the weights with which the source reaches the neurons. The columns of $B$ are the developmental input and are organized as follows:
\begin{itemize}
\item three \emph{input groups}. Each neuron belongs to one of them, chosen at random, and receives the input of its group. Each group input is taken relative to its mean over the network, so that the groups together add no input common to all neurons, and the weights are scaled so that every neuron receives a variance of one from the groups;
\item $100$ \emph{input patterns}, which model the many sources of different strength that reach a cortical neuron~\cite{bruno2006cortex,lefort2009excitatory}. The weights of each pattern are Gaussian with zero mean over the neurons, and the strength of pattern $k$ is proportional to $1/k$, so that a few patterns are strong and many are weak; this decay matches that of the collective modes above the sampling noise in the early data, and several other profiles give the same results provided that they have strong and weak sources  (Supplementary Secs.~\ref{sec:supp_bg_patterns} and~\ref{sec:supp_bg_families}). The weights are normalized so that every neuron receives the same total variance from the patterns; only the share of each pattern differs between neurons.
\end{itemize}
The background thus adds no input common to all neurons. This is an assumption, supported by the local organization of the early spontaneous input~\cite{khazipov2004early,yang2009three,mizuno2018patchwork} and by the cortical origin of the activity synchronized across barrels around P9~\cite{nakazawa2020developmental}. A common input to all neurons is considered in Supplementary Sec.~\ref{sec:supp_alt_dominant}.
 
The structure of $B$ is the same at every stage, and only its strength changes with age: $s=1$ at the early stage, $s=0.15$ at the late stage and $s=0$ in adults, linear in age between the stages along the trajectory of Fig.~\ref{fig:4}b.
 
\subsubsection{Long-time covariance and analysis of the model}
\label{sec:methods_model_analysis}
 
The stationary activity of Eq.~\eqref{eq:lrm} is Gaussian. Its long-time covariance, the covariance of activity integrated over windows much longer than $\tau$, is \cite{Dahmen2019}
\begin{equation}
\Sigma_{\mathrm{LTW}}
=
A^{-1}QA^{-T},
\label{eq:Sigma_LTW}
\end{equation}
which for the network-intrinsic dynamics reduces to $p\,(J-I)^{-1}(J-I)^{-T}$. All statistics of the model (correlations, spectra and IPR of the correlation matrix, and PID) are computed from $\Sigma_{\mathrm{LTW}}$; simulated activity (Euler--Maruyama integration of Eq.~\eqref{eq:lrm} with time step $0.1\tau$) is used only for the raster plots of Fig.~\ref{fig:3}. The model has no intrinsic time unit, and the long-time covariance is the limit of long windows. The data are compared across ages with the same 1-s windows, and the window does not change these comparisons (Supplementary Sec.~\ref{sec:supp_windows}).

As for the data, the model is analysed on sets of 100 neurons drawn from a functional community. In each network we draw a field of view of 400 neurons from the whole network, detect its functional communities on the exact long-time correlations with the same procedure and criteria as for the data, and draw the sets from the largest accepted community (from the whole network if there is none).
The model values of Fig.~\ref{fig:6} are the mean and standard deviation over $10$ independent networks per stage, each with its own input structure; open markers show the network-intrinsic dynamics of the same networks.

\subsection{Partial information decomposition analysis}

To characterize how information about the activity of a target neuron is distributed across pairs of source neurons, we use partial information decomposition (PID) \cite{Williams2010}. For two sources $\mathbf{X}_1$ and $\mathbf{X}_2$ and a target $\mathbf{Y}$, PID decomposes the mutual information provided jointly by the sources into four non-negative components,
\begin{equation}
I(\mathbf{X}_1,\mathbf{X}_2;\mathbf{Y})
=
\mathrm{RED}
+
\mathrm{UN}_1
+
\mathrm{UN}_2
+
\mathrm{SYN},
\label{eq:PID}
\end{equation}
where $\mathrm{RED}$ denotes redundant information about the target that is available from both sources, $\mathrm{UN}_1$ and $\mathrm{UN}_2$ denote information uniquely available from the first and second source, respectively, and $\mathrm{SYN}$ denotes information that emerges only from considering the two sources jointly and is not available from either source alone. Thus, PID separates the total information shared by the sources and target according to whether it is shared, source-specific, or genuinely joint.

We use the minimum mutual information (MMI) redundancy function for the PID analysis. The choice of redundancy function is in general not unique, and different definitions have been proposed in the literature. However, for Gaussian systems with a univariate target, Barrett \cite{Barrett2015} showed that a broad class of previously proposed PID measures reduces to the same form, in which the redundant information is given by the minimum of the mutual information between each individual source and the target. We therefore restrict the PID analysis to univariate targets and use the MMI-PID, avoiding ambiguity associated with the choice among different redundancy functions while retaining the distinction between redundant, unique, and synergistic information.

For the MMI redundancy definition,
\begin{equation}
\mathrm{RED}
=
\min\{I(\mathbf{X}_1;Y),I(\mathbf{X}_2;Y)\},
\end{equation}
and consequently the unique information of the source with the smaller source--target mutual information is identically zero. Thus, at least one of the two unique-information components vanishes for every source pair. We therefore report only the non-zero unique information contribution, denoted by $\mathrm{UN}$ in Figures~\ref{fig:5} and~\ref{fig:6}.

In the model analysis, all PID quantities are evaluated on the multivariate Gaussian distribution of the stationary activity, whose covariance is the long-time covariance of Eq.~\eqref{eq:Sigma_LTW}. For each realization, we calculate the corresponding correlation matrix and draw sets of $100$ neurons from the analysed community (Sec.~\ref{sec:methods_model_analysis}). Within this set, the neuron with the largest total absolute correlation,
\begin{equation}
i^* = \underset{i}{\operatorname{arg\,max}} \sum_j |C_{ij}|,
\end{equation}
is selected as the target neuron. The remaining $99$ neurons are used to construct the sources.

For Gaussian variables, every mutual information in the decomposition follows from the covariance matrix, $I(\mathbf{X};Y)=\tfrac{1}{2}\ln\left[\det\Sigma_{\mathbf{X}}\,\sigma_Y^{2}/\det\Sigma_{\mathbf{X}Y}\right]$, where $\Sigma_{\mathbf{X}Y}$ is the covariance of the source and target together; all values are in nats. Each source is either a single neuron or a group of neurons drawn at random from the remaining neurons of the set, considered jointly as a multivariate source: groups of $13$ and $49$ neurons in Fig.~\ref{fig:5}, and of $49$ neurons in Fig.~\ref{fig:6}. The two sources of a pair are disjoint.

For the phase diagram of Fig.~\ref{fig:5}, computed for the network-intrinsic dynamics, each set of $100$ neurons is drawn at random from the whole network. The PID quantities are averaged over $100$ random source pairs per set, $100$ sets per network and $100$ independent networks at each point $(g,q)$, here at $\mu_E\sqrt{N}=0.5$. Supplementary Sec.~\ref{sec:supp_phase_muE} shows the same phase diagram at a smaller ($\mu_E\sqrt{N}=0.398$) and a larger ($\mu_E\sqrt{N}=0.868$) mean coupling. For the model stages of Fig.~\ref{fig:6}, they are averaged over $100$ source pairs per set and $30$ sets per network, and the mean and standard deviation are taken over $10$ networks per stage (Sec.~\ref{sec:methods_model_analysis}). The model covariance is exact, so no correction for sampling bias is needed.
 
For the experimental data, the PID is evaluated on the multivariate Gaussian distribution with the empirical covariance of the coarse-grained activity, on the same $30$ random sets of $100$ neurons per analysed group as the other measures, with $1000$ random source pairs per set and the target chosen as for the model. Because the covariance is estimated from a finite recording, the mutual informations are biased upward~\cite{Lorenz2026}. We estimated this bias by circularly shifting the activity of the target by independent random lags ($20$ shifts), which removes its relation to the sources while keeping its autocorrelation, and subtracted the average PID of the shifted data from each mutual information and from the synergy; redundancy and unique information follow from these corrected quantities. The values are then averaged as the other measures, giving one value per subject and day.
 
Thus, the analysis does not assume that the experimental neuronal activity is itself Gaussian. Rather, it asks what informational structure is implied by the measured second-order statistics when the activity is represented by a multivariate Gaussian distribution. This provides a common framework in which the informational structure of the model and experimental data can be compared directly at the level of their covariance and correlation structure.
 
\subsection{Statistical tests}
 
All comparisons use one value per subject and day. A developmental day and the adults (different animals) are compared with the Mann--Whitney $U$ test, and two developmental days (the same animals) with the Wilcoxon signed-rank test over the subjects recorded on both days; the direction of one-sided tests is given in the Supplementary tables. As a check, every comparison was repeated with a permutation test on the difference of means, shuffling the group labels (independent groups) or flipping the signs of the within-subject differences (paired days), with all relabellings for these group sizes. Given the small numbers of subjects ($4$ to $5$ per group), we report $p$-values without correction for multiple comparisons and interpret them as indicative.

\section*{Acknowledgements}

J.J.T. acknowledges support by Grant No. PID2023-149174NB-I00 financed by the Spanish Ministry and Agencia Estatal de Investigación MICIU/AEI/10.13039/501100011033 and ERDF funds (European Union).
G.M. acknowledges the financial support provided by the 
``Programa Nacional de Becas de Postgrados en el Exterior 
“Don Carlos Antonio López” (BECAL)'' of the Ministry of Economy and Finance of Paraguay, which funded his doctoral studies in the Physics and Mathematics Program at the University of Granada.

\newpage
\bibliography{bibliography.bib}

\clearpage

\setcounter{section}{0}
\renewcommand{\thesection}{S\arabic{section}}
\renewcommand{\theHsection}{S\arabic{section}} % Evita avisos de enlaces duplicados si cargas hyperref

\setcounter{equation}{0}
\renewcommand{\theequation}{S\arabic{equation}}
\renewcommand{\theHequation}{S\arabic{equation}}

\renewcommand{\eqref}[1]{(\ref{#1})}

\setcounter{figure}{0}
\renewcommand{\thefigure}{S\arabic{figure}}
\renewcommand{\theHfigure}{S\arabic{figure}} % Evita avisos de enlaces duplicados si cargas hyperref

\setcounter{table}{0}
\renewcommand{\thetable}{S\arabic{table}}
\renewcommand{\theHtable}{S\arabic{table}} % Si usas hyperref, evita enlaces duplicados

\onecolumngrid    % REVTeX: one column from here on

\begin{center}
  {\large\bfseries Supplementary Material for \\[4pt]
  Developmental Reorganization of Neuronal Activity from One-Mode to Many-Mode Criticality}\\[10pt]
  {\small Gustavo Menesse$^{1,2}$, Joaquín J. Torres$^{1,\dagger,*}$, Enrique G. Toribio$^{1}$, Ana P. Millán$^{1}$, and Serena Di Santo$^{1}$}\\[4pt]
  {\footnotesize\itshape
  $^{1}$Institute Carlos I for Theoretical and Computational Physics, University of Granada, Granada, Spain, and Department of Electromagnetism and Physics of the Matter, University of Granada, Granada, Spain.\\
  $^{2}$Departamento de Física, Facultad de Ciencias Exactas y Naturales, Universidad Nacional de Asunción, San Lorenzo, Paraguay}
\end{center}
\vspace{12pt}
\vfill
\noindent\rule{0.25\linewidth}{0.4pt}\\[-2pt]
{\footnotesize $^{*}$Corresponding author: \texttt{jtorres@onsager.ugr.es}}
\onecolumngrid    % REVTeX: one column from here on
\clearpage
\section{Control analyses of the experimental data}
\label{sec:supp_controls}
 
\subsection{Functional communities}
\label{sec:supp_communities}

\begin{figure}[H]
\centering
\includegraphics{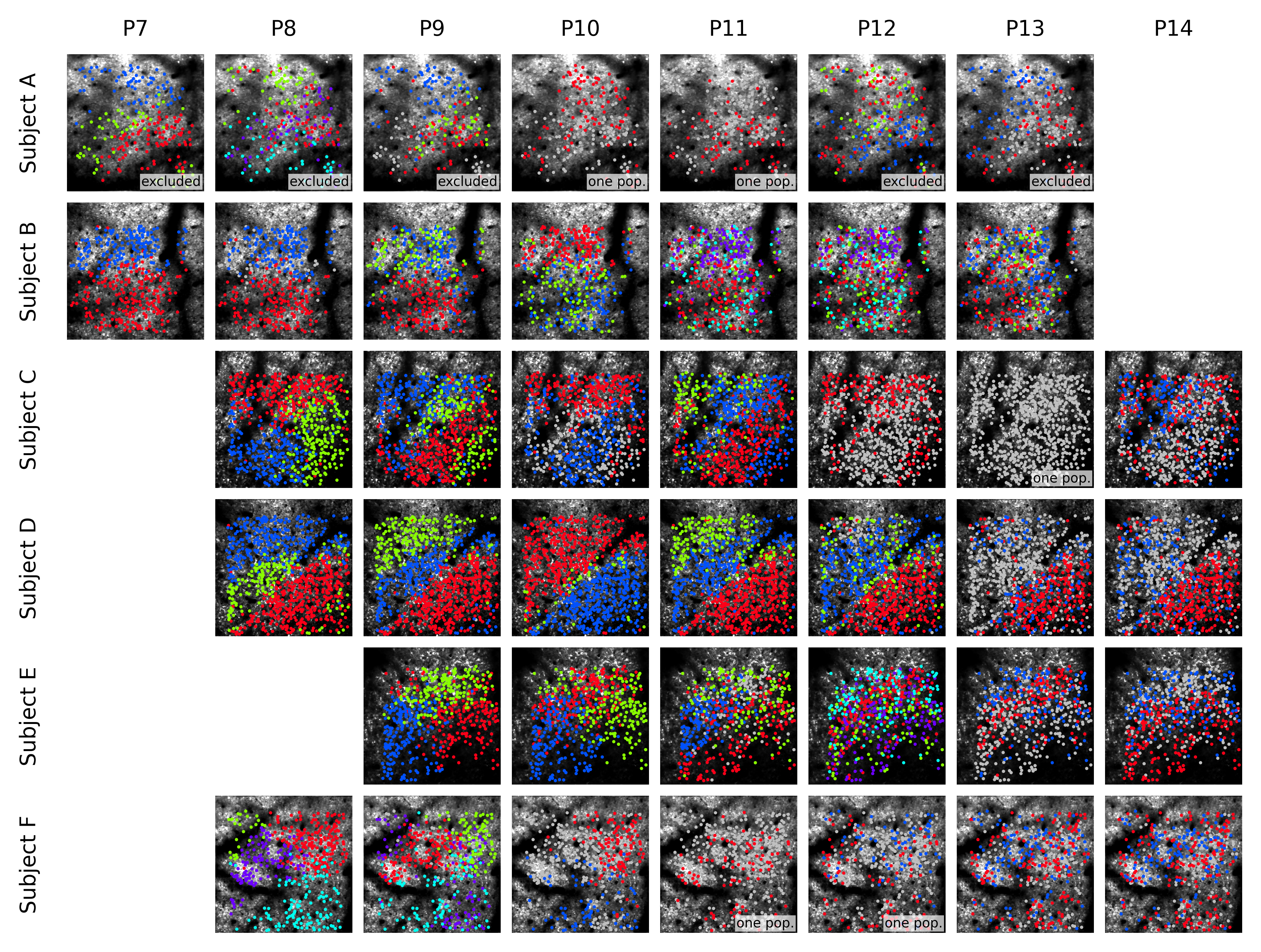}
\caption{\textbf{Spatial organization of the functional communities during development.}
Field of view of every developmental recording (rows: subjects; columns: postnatal days), with the neurons of each detected community in a given color. Grey color  indicates neurons not belonging to any detected community. Every accepted community is shown, whatever its size; ``one pop.'' and ``excluded'' labels indicate recordings analysed as a single population or excluded from the measures (according to the protocol explained in Methods).}
\label{fig:S_modularity_fov}
\end{figure}

\begin{figure}[H]
\centering
\includegraphics{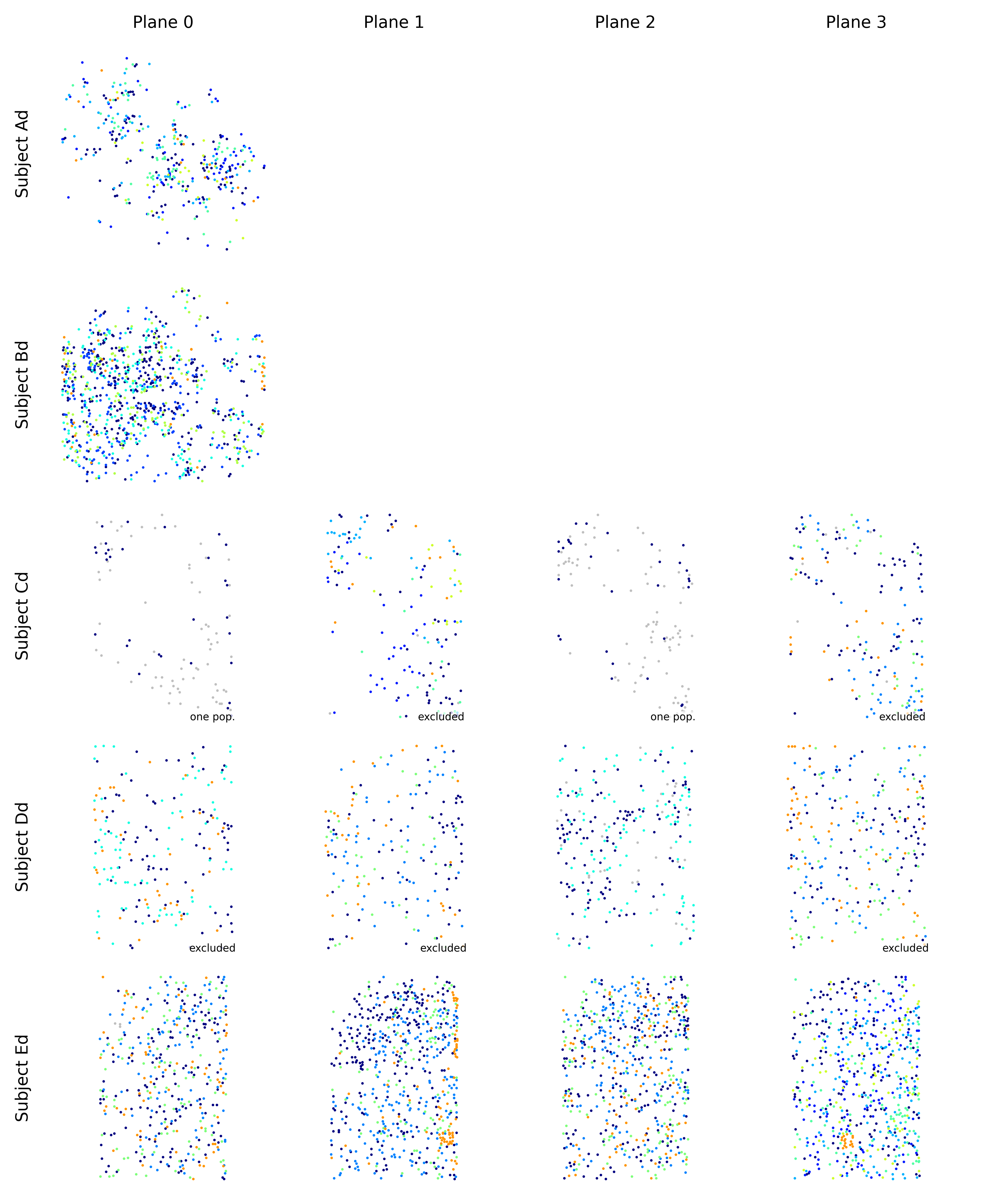}
\caption{\textbf{Spatial organization of the functional communities in adults.}
As Fig.~\ref{fig:S_modularity_fov}, for every adult imaging plane (rows: subjects; columns: imaging planes; selected cells, SNR $>0.6$).}
\label{fig:S_modularity_fov_adult}
\end{figure}

\begin{figure}[H]
\centering
\includegraphics{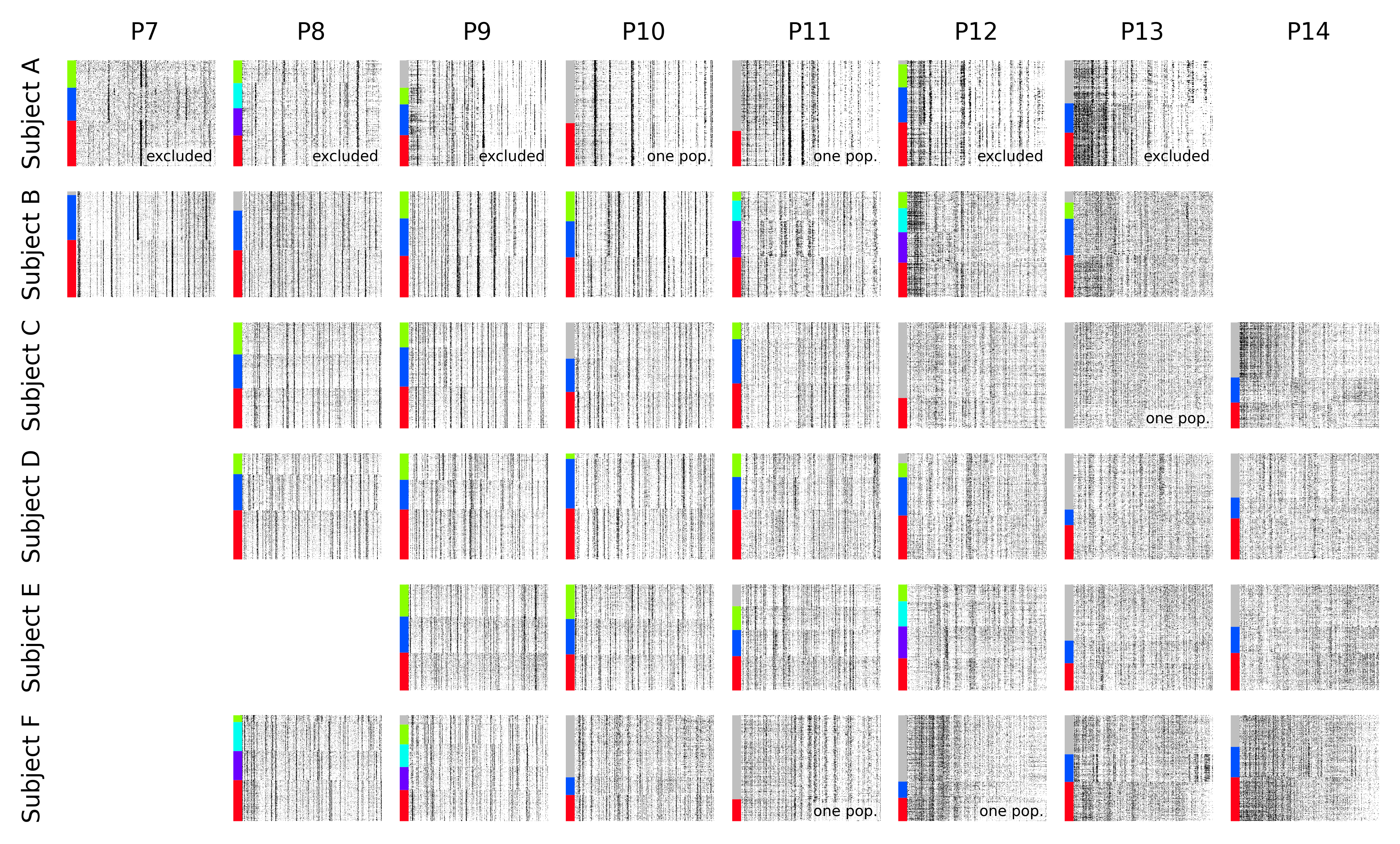}
\caption{\textbf{Activity of the functional communities during development.}
Raster plots of the $z$-scored fluorescence during the first 1200\,s of every developmental recording (rows: subjects; columns: postnatal days), with the neurons ordered by community (color bars on the left, colors as in Fig.~\ref{fig:S_modularity_fov}; grey: neurons in no community).}
\label{fig:S_modularity_raster}
\end{figure}

\begin{figure}[H]
\centering
\includegraphics{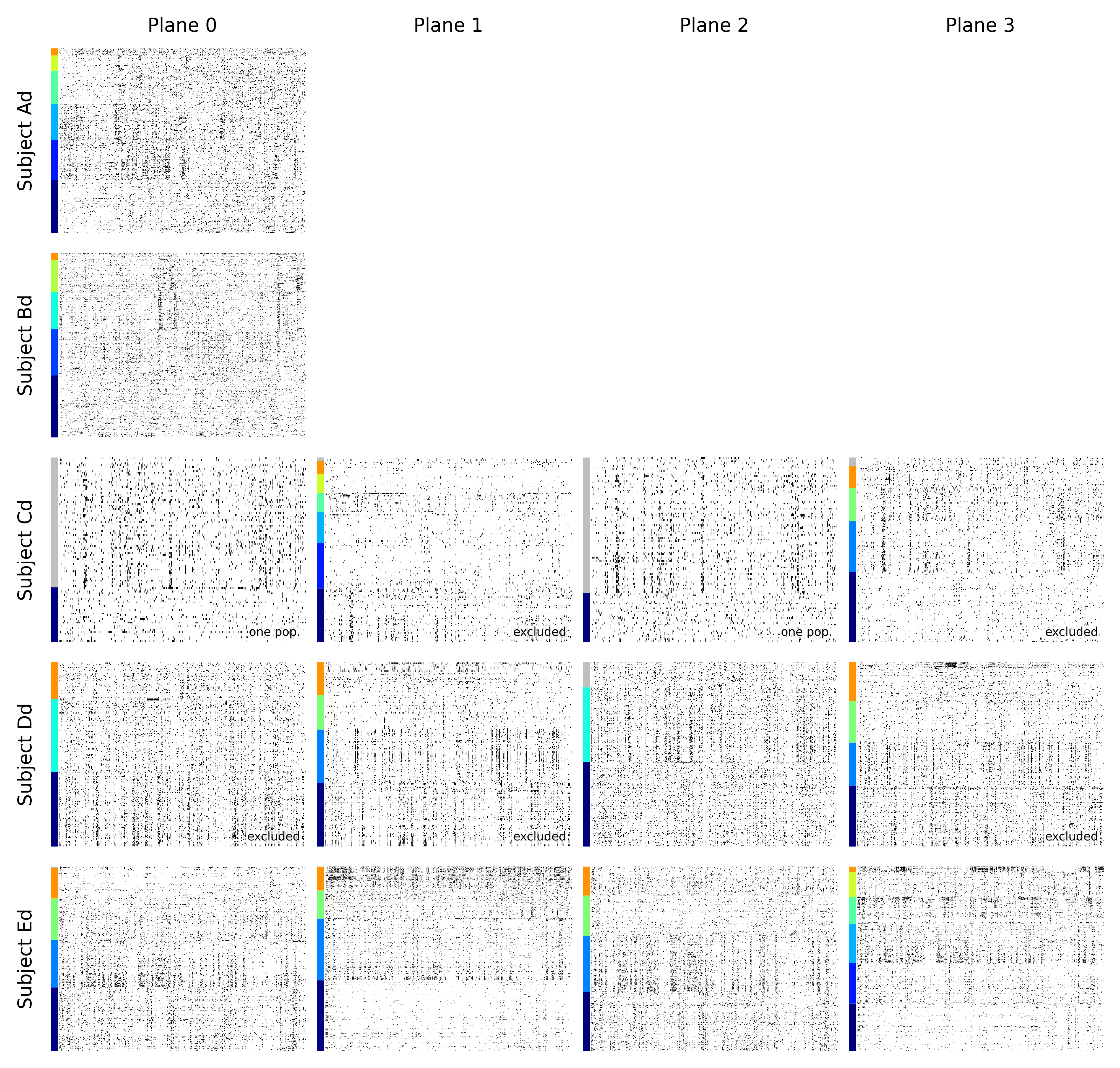}
\caption{\textbf{Activity of the functional communities in adults.}
As Fig.~\ref{fig:S_modularity_raster}, for the deconvolved activity of every adult imaging plane (rows: subjects; columns: imaging planes; colors as in Fig.~\ref{fig:S_modularity_fov_adult}).}
\label{fig:S_modularity_raster_adult}
\end{figure}

\begin{figure}[H]
\centering
\includegraphics[width=0.55\textwidth]{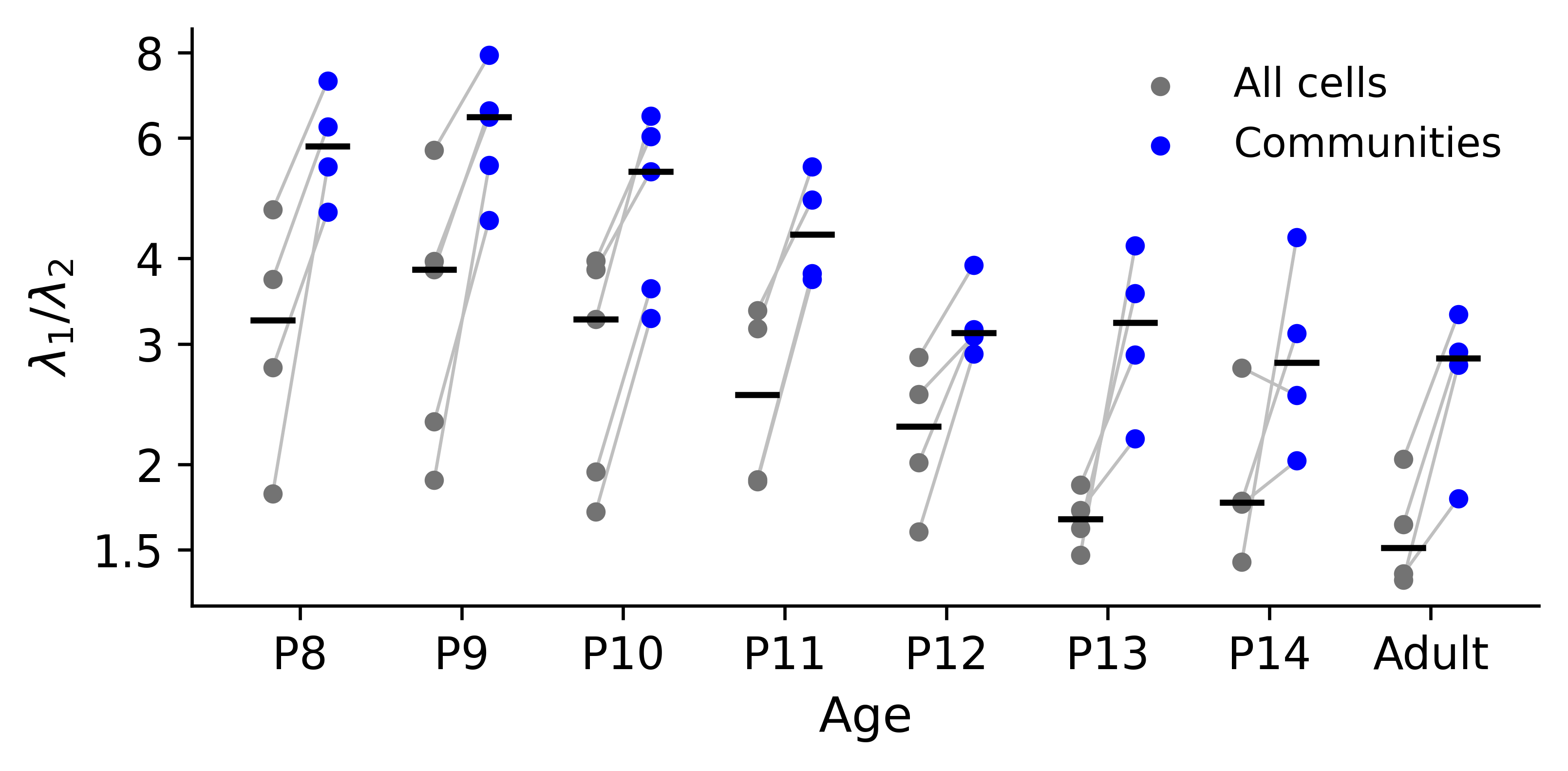}
\caption{\textbf{Separating communities isolates their collective modes.}
Ratio of the first to the second eigenvalue of the correlation matrix ($\lambda_1/\lambda_2$, spectrum obtained as an average over 30 random sets of 100 neurons) in random sets of all cells (grey) and within the detected communities (blue, filled circles indicate the mean over the communities of each recording, for every subject and day with detected communities); lines join the two values of each recording, with horizontal bars marking the medians. Within communities the leading mode was more dominant in 30 of 31 developmental recordings (paired one-sided Wilcoxon test, $p = 9\times10^{-10}$) and in all 10 recordings from P7 to P9 ($p = 0.001$).}
\label{fig:S_dominance}
\end{figure}

In early development, neurons of the same functional community are clustered in space (Fig.~\ref{fig:S_modularity_fov}, Table~\ref{tab:supp_spatial_clustering}), and spatial modularity becomes much weaker in adult tissue (Fig.~\ref{fig:S_modularity_fov_adult}). Second, separating the functional communities reveals the joint activity structure of each community (Figs.~\ref{fig:S_modularity_raster} and~\ref{fig:S_modularity_raster_adult}) and isolates their collective modes (Fig.~\ref{fig:S_dominance}). Both effects are strongest early in development, in agreement with Fig.~\ref{fig:1}. Early in development, the communities form compact spatial patches, each with its own synchronous events. With age, the spatial clustering fades (Table~\ref{tab:supp_spatial_clustering}) and activity becomes less synchronous within and across communities. Thus, in adults, the communities are only weakly clustered in space.
 
\begin{table}
\centering
\small
\caption{Spatial clustering of the functional communities. For each recording with at least two communities, the mean distance between neurons of the same community was divided by the mean distance between all pairs of neurons of the communities, which is its expected value if the community labels were assigned at random (keeping the community sizes). A ratio of 1 means no spatial clustering; a ratio of 0.8 means that neurons of the same community are 20\% closer to each other than expected by chance. Community detection uses only the activity, so the spatial clustering is independent of the detection. Over development the ratio increases with age, towards 1 (Spearman $\rho=0.83$, $p=3.4\times10^{-10}$; within subjects $\rho=0.89$, $p=5.6\times10^{-13}$; 36 recordings of 6 subjects). Adults: one recording per imaging plane.}
\label{tab:supp_spatial_clustering}
\begin{tabular}{llll}
\hline
Age & Recordings & Distance ratio (median) & Range \\
\hline
P7 & 2 & 0.76 & 0.73--0.79 \\
P8 & 5 & 0.74 & 0.60--0.80 \\
P9 & 6 & 0.77 & 0.73--0.86 \\
P10 & 5 & 0.79 & 0.71--0.87 \\
P11 & 4 & 0.88 & 0.76--0.90 \\
P12 & 5 & 0.95 & 0.84--0.96 \\
P13 & 5 & 0.98 & 0.88--1.00 \\
P14 & 4 & 0.97 & 0.87--1.00 \\
Adult & 12 & 0.98 & 0.88--1.00 \\
\hline
\end{tabular}
\end{table}

\clearpage
\subsection{Measures without community detection}
\label{sec:supp_robustness}

\begin{figure}[H]
\centering
\includegraphics[width=0.48\textwidth]{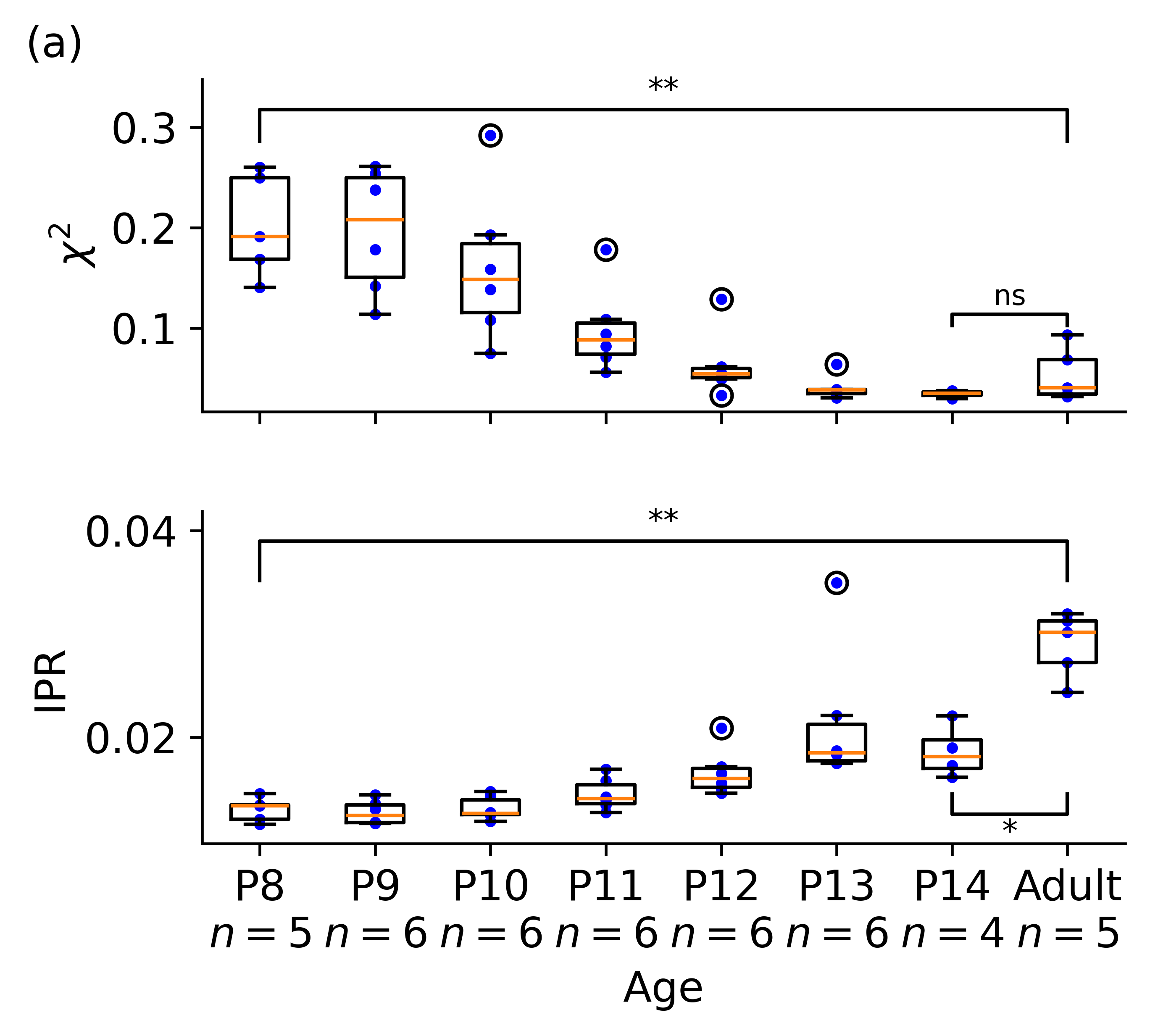}
\includegraphics[width=0.48\textwidth]{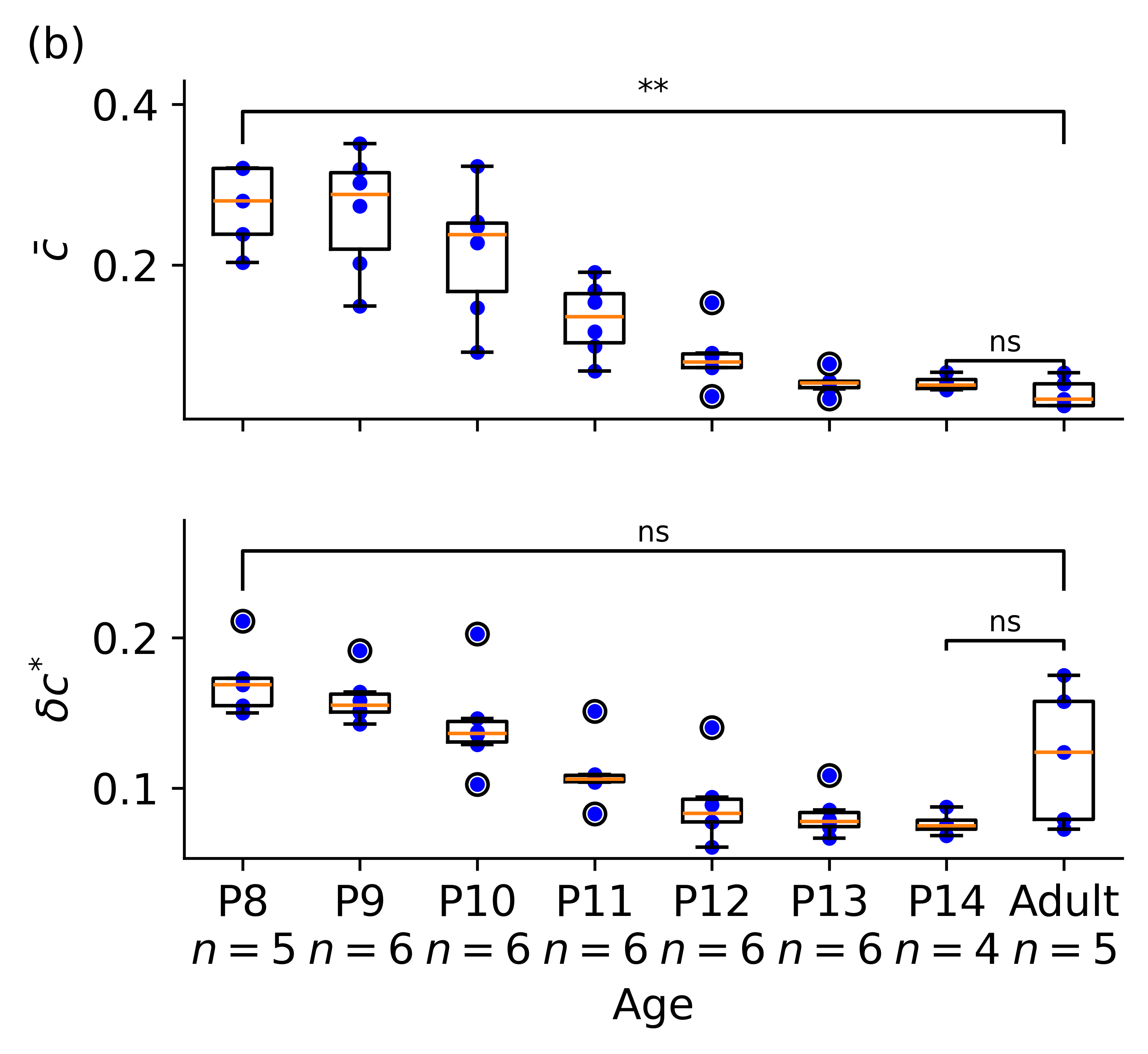}
\caption{\textbf{Measures of Fig.~\ref{fig:2} without community detection.}
As Fig.~\ref{fig:2}, but each value is the average over 30 random sets of 100 neurons drawn from all the neurons of each recording, regardless of community membership.
(a) Synchrony $\chi^2$ and IPR of the leading eigenvector. (b) Mean $\bar{c}$ and noise-corrected standard deviation $\delta c^{*}$ of the pairwise correlations.
One point per subject and day (adults: per subject, averaged over imaging planes and 1200-s segments). The developmental trends of Fig.~\ref{fig:2} are preserved, so they do not result from the selection of communities. Statistical comparisons are given in Table~\ref{tab:fig2_tests_allcells}.}
\label{fig:S_allcells}
\end{figure}

The developmental trends do not depend on community detection. Fig.~\ref{fig:S_allcells} shows the same analysis on random sets of 100 neurons drawn from all the cells of each recording, without separating communities.

\clearpage
\subsection{Additional measures across development}
\label{sec:supp_measures}

\begin{figure}[H]
\centering
\includegraphics[width=0.45\textwidth]{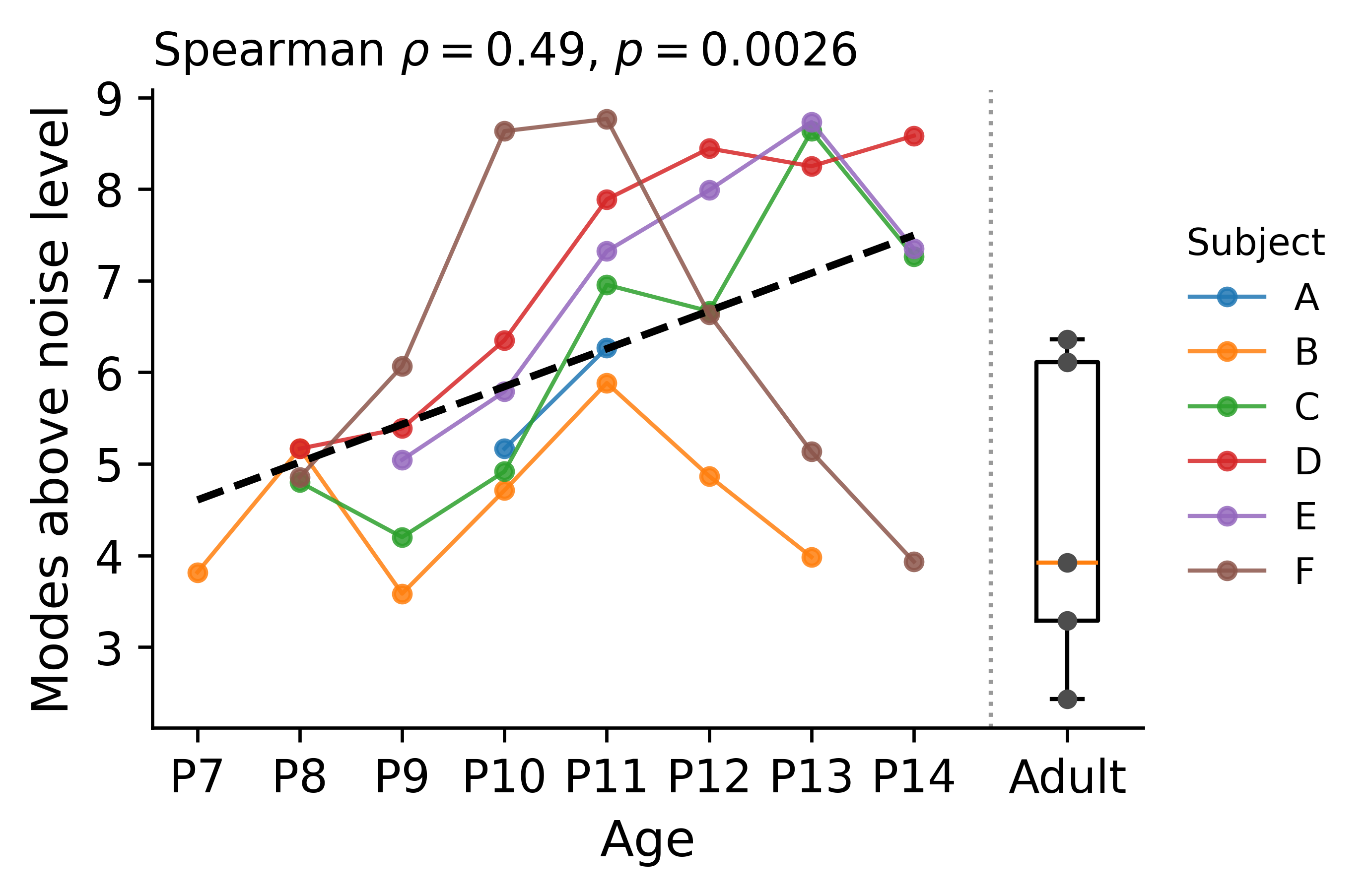}
\caption{\textbf{Collective modes above the sampling-noise level across development.}
Number of eigenvalues of the correlation matrix above the noise level (largest eigenvalue of time-shifted data), averaged over the analysed groups of each subject and day. Continuous lines correspond to  individual subjects as in the legend.  Dashed line corresponds to a least-squares fit over all developmental subject-days (Spearman $\rho = 0.49$, $p = 0.003$; within subjects $\rho = 0.50$, $p = 0.002$). Adults are shown for reference and are not included in the fit, since the number of modes above noise depends on recording-specific factors (such as indicator, frame rate and population size).}
\label{fig:S_modes}
\end{figure}

The number of correlation modes above the noise level increases clearly during development (see Fig.~\ref{fig:S_modes}). A mode is counted when its eigenvalue exceeds the largest eigenvalue of the time-shifted data. Adults are shown only as a reference: their recordings differ in indicator and frame rate and, above all, in the criteria for cell identification. To keep enough neurons in every imaging plane we use a signal-to-noise threshold of 0.6, so part of the adult traces are noisy; this weakens the measured correlations and can reduce the number of modes that separate from the noise, so the number of modes cannot be compared directly between the two datasets.

\begin{figure}[H]
\centering
\includegraphics[width=0.45\textwidth]{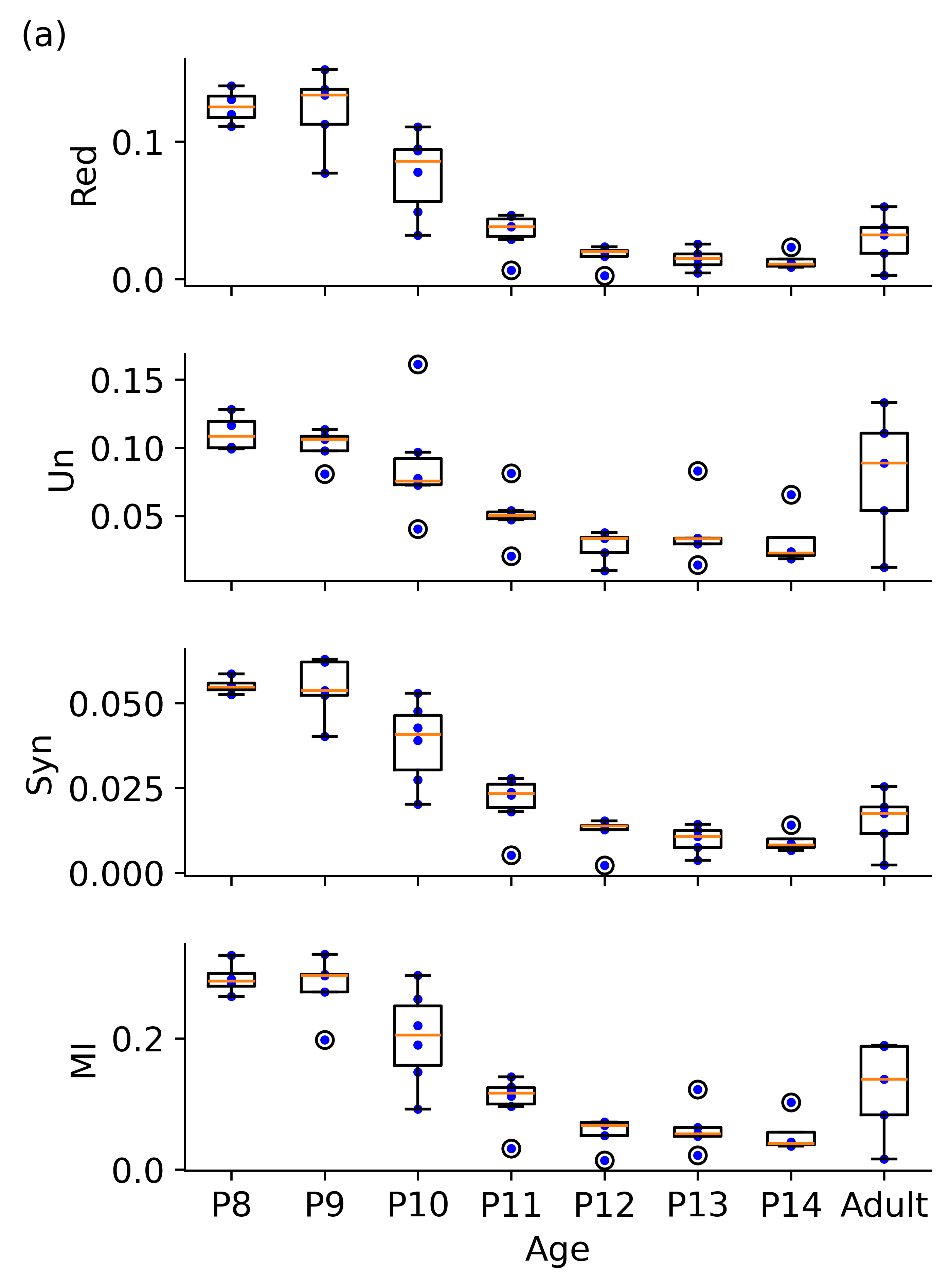}
\includegraphics[width=0.45\textwidth]{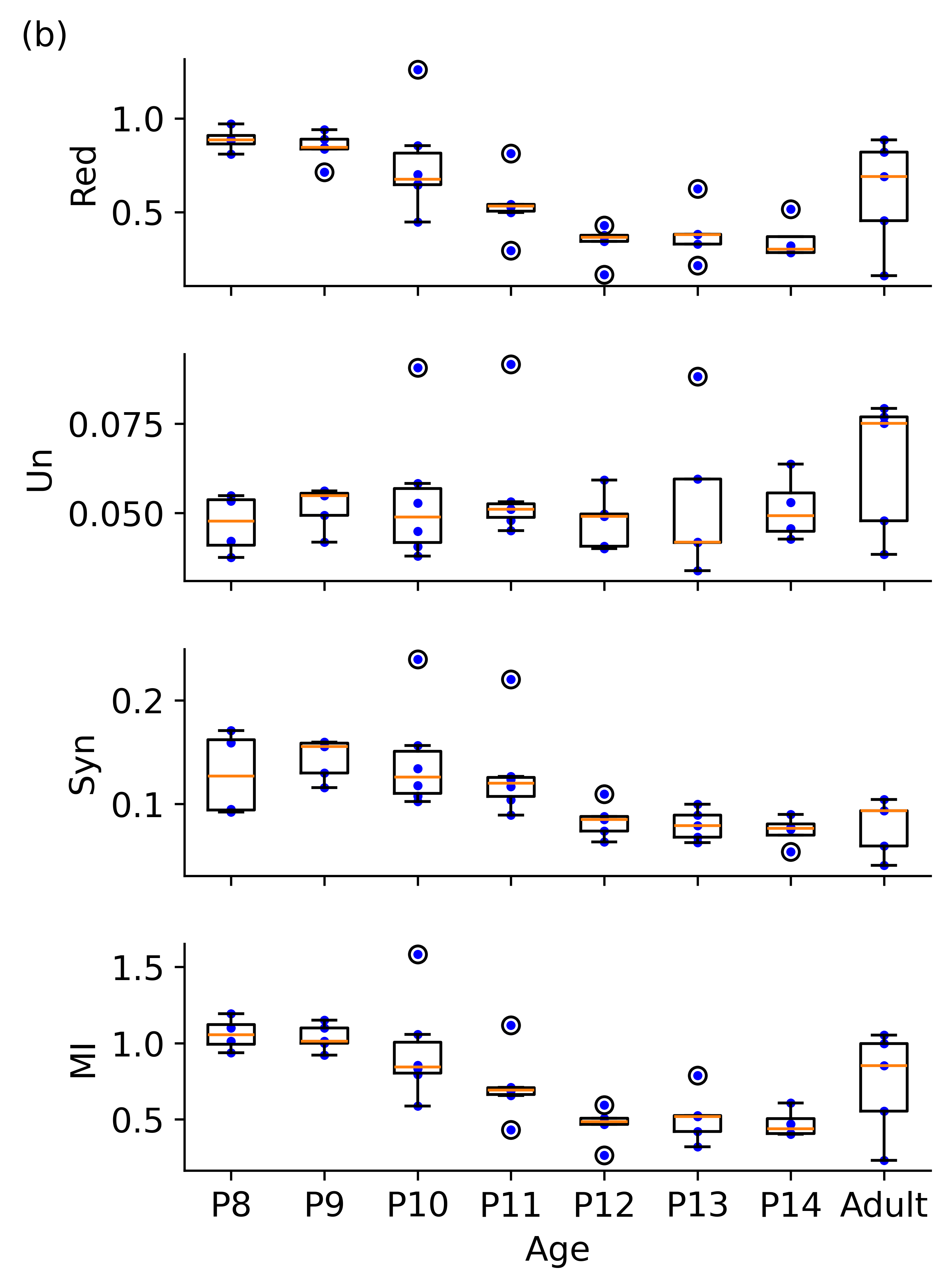}
\caption{\textbf{PID of the experimental data at every age.}
Redundancy (Red), unique information of the more informative source (Un), synergy (Syn) and mutual information (MI), as in Fig.~\ref{fig:6}, for every developmental day and the adults. (a) Single-neuron sources. (b) Groups of 49 neurons. Blue points represent different subjects. Statistical comparisons are given in Table~\ref{tab:supp_pid_tests}.}
\label{fig:S_pid_ages}
\end{figure}

Fig.~\ref{fig:S_pid_ages} shows the PID of the data at every developmental day and in adults, instead of only the three ages of Fig.~\ref{fig:6}.

\clearpage
\subsection{Correlation distributions of the adult recordings}
\label{sec:supp_adult_hist}
 
\begin{figure}[H]
\centering
\includegraphics[width=0.9\textwidth]{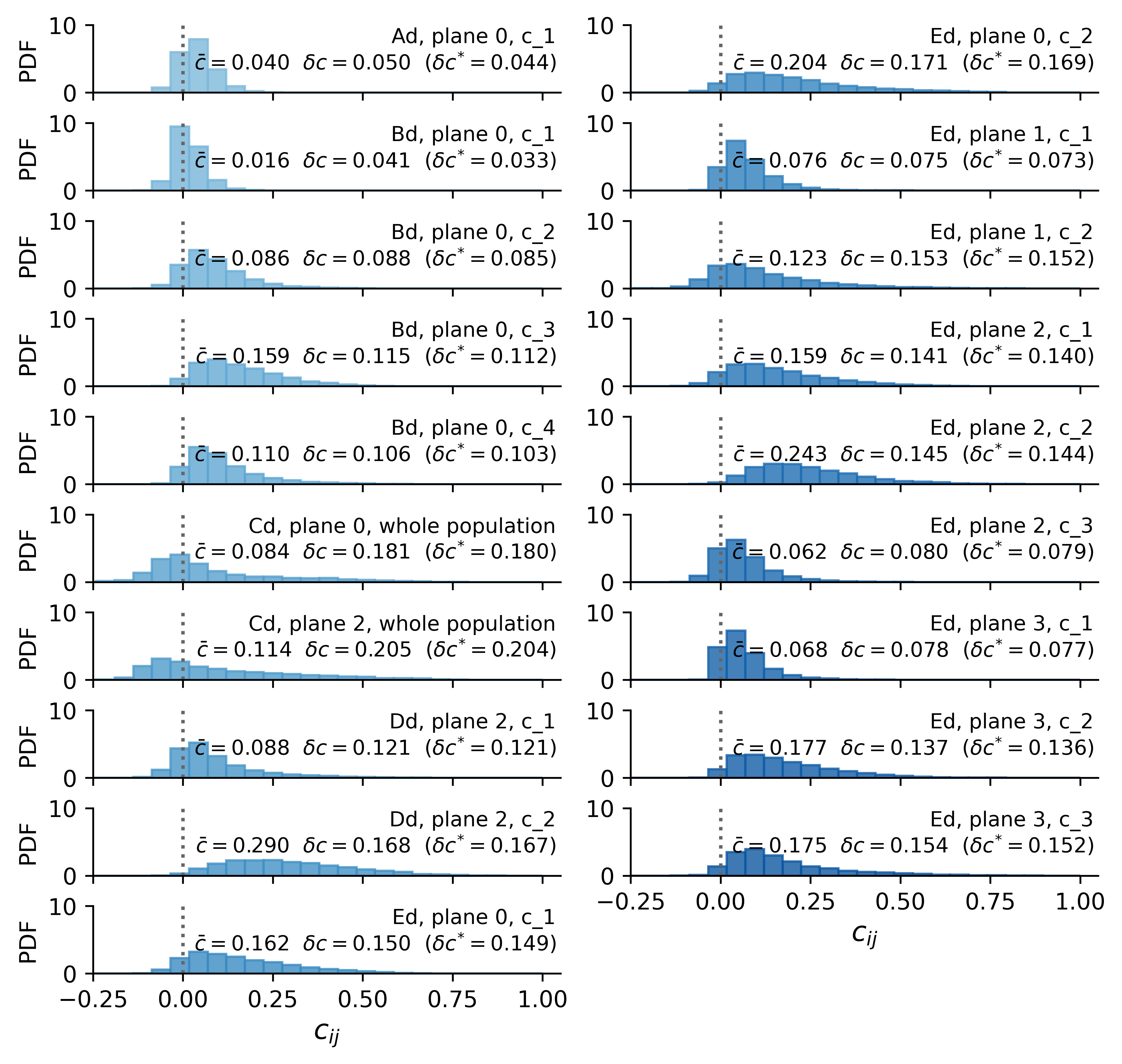}
\caption{\textbf{Correlation distributions of the adult groups of neurons.}
Distribution of pairwise correlations of every analysed adult group (one panel per subject, imaging plane and community; read down the left column, then the right), with its mean $\bar{c}$, standard deviation $\delta c$ and standard deviation corrected for sampling noise $\delta c^{*}$. Subjects recorded in several imaging planes contribute one or more groups per plane; subject Ad, recorded in a single plane, contributes one group with small $\delta c$.}
\label{fig:S_adult_hist}
\end{figure}

Figure~\ref{fig:1} shows the correlation distribution of one adult imaging plane; Fig.~\ref{fig:S_adult_hist} shows those of every adult group of neurons that enters the adult values of Figs.~\ref{fig:2} and~\ref{fig:6}. The adult recordings have two configurations~\suppcite{Pachitariu_data_2026}: the two subjects with label prefix ``$\mathrm{FXa}$" (Ad and Bd) were imaged in a single optical plane and have the lowest values of $\delta c^{*}$, whereas the three subjects with label prefix ``$\mathrm{RL\_CAG}$'' (Cd, Dd and Ed), imaged across four optical planes, have most communities with larger values.
 
\clearpage
\subsection{Coarse-graining window}
\label{sec:supp_windows}
 
The correlations are computed on activity summed in 1-s windows. Our comparisons are relative, across ages in the data and across dynamical regimes in the model, so what matters is that changing the window does not change these comparisons. We don't consider windows smaller than 1\,s since part of the shared fluctuations is slower than 1\,s, and longer windows give larger correlations and a more dominant leading mode at every age: from 1 to 5\,s, $\bar{c}$ increases by about a quarter at P8--P10 and by a third to a half later, and $\lambda_1/\lambda_2$ by at most a sixth (Table~\ref{tab:supp_shared_windows}). The dominant mode of early development is therefore already present with 1-s windows and is not an artifact of the window-size chosen. The measures depend on the window-size but their coordinated change is such that the developmental trends of $\bar{c}$ (within-subject $\rho$ from $-0.89$ to $-0.91$) and of $\lambda_1/\lambda_2$ ($-0.79$ to $-0.82$) are the same for all windows. The window would matter for quantitative properties such as the exponent of a power-law tail~\suppcite{calvo2026robust}, which we do not compare. The model has no intrinsic time unit, and we use its long-time covariance, i.e. the limit of long windows.
 
\begin{table}
\centering
\small
\caption{Measures for different coarse-graining windows: median over subjects (one value per subject and day) of the mean $\bar{c}$ and standard deviation $\delta c$ of the pairwise correlations and the dominance $\lambda_1/\lambda_2$ of the leading mode, on random sets of 100 neurons of the analysed groups (1200 windows of 1~s, 240 of 5~s).}
\label{tab:supp_shared_windows}
\begin{tabular}{lllll}
\hline
Age & Window (s) & $\bar{c}$ & $\delta c$ & $\lambda_1/\lambda_2$ \\
\hline
P8 & 1 & 0.39 & 0.15 & 5.9 \\
 & 2 & 0.44 & 0.15 & 6.2 \\
 & 3 & 0.46 & 0.16 & 6.4 \\
 & 5 & 0.49 & 0.16 & 6.6 \\
P10 & 1 & 0.31 & 0.14 & 4.6 \\
 & 2 & 0.34 & 0.14 & 4.8 \\
 & 3 & 0.36 & 0.15 & 5.1 \\
 & 5 & 0.40 & 0.16 & 5.2 \\
P12 & 1 & 0.13 & 0.10 & 3.1 \\
 & 2 & 0.15 & 0.11 & 3.3 \\
 & 3 & 0.16 & 0.12 & 3.4 \\
 & 5 & 0.17 & 0.13 & 3.4 \\
P14 & 1 & 0.09 & 0.09 & 2.8 \\
 & 2 & 0.12 & 0.10 & 3.0 \\
 & 3 & 0.12 & 0.11 & 3.0 \\
 & 5 & 0.14 & 0.13 & 3.1 \\
Adult & 1 & 0.10 & 0.15 & 2.9 \\
 & 2 & 0.11 & 0.16 & 3.0 \\
 & 3 & 0.12 & 0.17 & 3.1 \\
 & 5 & 0.13 & 0.19 & 3.3 \\
\hline
\end{tabular}
\end{table}

\clearpage
\section{Spectrum of the sparse excitatory--inhibitory connectivity}
\label{sec:supp_spectrum}

We derive the radius of the bulk and the outlier of the spectrum of the coupling matrix of the model, Eq.~\eqref{eq:sparse_J}, which give Eqs.~\eqref{eq:sprad} and~\eqref{eq:outlier} and the Type-I and Type-II critical surfaces of Fig.~\ref{fig:4}a.

\begin{eqnarray}
r_s &=& \sqrt{qN\sigma^2 + q(1-q)N\mu_E^2 \left[ f+g^2(1-f) \right]},
\label{eq:sprad} \\
\lambda_{\mathrm{out}} &=& qN\mu_E\left[f-g(1-f) \right]\: .
\label{eq:outlier}
\end{eqnarray}

\subsection{Couplings and their moments}

A fraction $f$ of the $N$ neurons is excitatory. The coupling from a presynaptic neuron $j$ to a postsynaptic neuron $i$ is
\begin{equation}
J_{ij}=X_{ij}\left(\mu_j+\sigma\,z_{ij}\right),
\label{eq:S_J}
\end{equation}
where $X_{ij}=1$ with probability $q$ and $0$ otherwise, $z_{ij}\sim\mathcal{N}(0,1)$. All $X_{ij}$ and $z_{ij}$ are independent, and the mean depends on the type of the presynaptic neuron: $\mu_j=\mu_E$ if $j$ is excitatory and $\mu_j=-g\mu_E$ if it is inhibitory (in the notation of Eq.~\eqref{eq:sparse_J}, $M_{ij}=\mu_j$ and $J^{(0)}_{ij}=\sigma z_{ij}$). We take $f$ and $q$ fixed and $\mu_E,\sigma=\mathcal{O}(N^{-1/2})$, so that the radius of the bulk below is of order one; self-couplings ($i=j$) are included, and change the results only by $\mathcal{O}(N^{-1/2})$.

Since $X_{ij}^2=X_{ij}$, $\mathrm{E}[X_{ij}]=q$, $\mathrm{E}[z_{ij}]=0$ and $\mathrm{E}[z_{ij}^2]=1$,
\begin{equation}
\mathrm{E}[J_{ij}]=q\,\mu_j,\qquad
\mathrm{Var}[J_{ij}]\equiv v_j=q\,\sigma^2+q(1-q)\,\mu_j^2 ,
\label{eq:S_moments}
\end{equation}
that is, $v_E=q\sigma^2+q(1-q)\mu_E^2$ for excitatory and $v_I=q\sigma^2+q(1-q)g^2\mu_E^2$ for inhibitory presynaptic neurons. Sparsity thus contributes to the variance through the mean: even with $\sigma=0$, the random presence or absence of connections of strength $\mu_j$ gives $v_j=q(1-q)\mu_j^2$~\suppcite{harris2023spectra}.

We separate the mean $\mathrm{E}[J]$ from the fluctuations $\bar{J}$, so that $J=\mathrm{E}[J]+\bar{J}$. The mean matrix,
\begin{equation}
\mathrm{E}[J]_{ij}=q\,\mu_j,\qquad\text{that is,}\qquad \mathrm{E}[J]=\mathbf{1}\,\mathbf{w}^T\quad\text{with}\quad w_j=q\,\mu_j ,
\end{equation}
where $\mathbf{1}$ is the vector of ones, has rank one, because all its rows are equal. The fluctuations matrix $\bar{J}$ has independent entries of zero mean, with variances $v_j$ that depend only on the presynaptic type.

\subsection{Bulk}

For a random matrix with independent, centred entries whose variances depend only on the presynaptic type, the eigenvalues fill, as $N\to\infty$, a disk centred at the origin whose radius squared is $N$ times the variance averaged over presynaptic neurons~\suppcite{Rajan2006,sharpee2015}. For $\bar{J}$,
\begin{equation}
r_s^2=N\left[f\,v_E+(1-f)\,v_I\right]=qN\sigma^2+q(1-q)N\mu_E^2\left[f+g^2(1-f)\right].
\label{eq:S_bulk}
\end{equation}
The rank-one mean matrix $\mathrm{E}[J]$ does not change the bulk; it only adds an outlier.

\subsection{Outlier}

Let $G(\lambda)=(\lambda I-\bar{J})^{-1}$ for $\lambda$ outside the spectrum of $\bar{J}$. Since $\mathrm{E}[J]=\mathbf{1}\mathbf{w}^T$ has rank one, the matrix determinant lemma gives
\begin{equation}
\det\left(\lambda I-J\right)=\det\left(\lambda I-\bar{J}\right)\left[1-\mathbf{w}^TG(\lambda)\,\mathbf{1}\right].
\end{equation}

Outside the bulk, $\lambda$ is not an eigenvalue of $\bar{J}$, so the first factor is nonzero and the second must vanish. For $|\lambda|>r_s$, $G(\lambda)$ can also be expanded as a geometric series, $G(\lambda)=\lambda^{-1}\left(I-\bar{J}/\lambda\right)^{-1}=\sum_{k\geq0}\bar{J}^k/\lambda^{k+1}$, so an eigenvalue of $J$ with $|\lambda|>r_s$ solves
\begin{equation}
1=\mathbf{w}^TG(\lambda)\,\mathbf{1}=\sum_{k\geq0}\frac{\mathbf{w}^T\bar{J}^k\mathbf{1}}{\lambda^{k+1}} .
\label{eq:S_outlier_condition}
\end{equation}

The term $k=0$ is $\mathbf{w}^T\mathbf{1}/\lambda=\lambda_{\mathrm{out}}/\lambda$, with
\begin{equation}
\lambda_{\mathrm{out}}\equiv\mathbf{w}^T\mathbf{1}=\sum_j q\,\mu_j=qN\mu_E\left[f-g(1-f)\right],
\label{eq:S_outlier}
\end{equation}
the sum of a row of $\mathrm{E}[J]$. Since $\mathrm{E}[J]=\mathbf{1}\mathbf{w}^T$, the right eigenvector of this eigenvalue is, to leading order, the uniform vector $\mathbf{1}$, so the outlier corresponds to a collective mode in which all neurons fluctuate together. The terms $k\geq1$ involve the random matrix $\bar{J}$ and have zero mean to leading order in $N$. Neglecting them, Eq.~\eqref{eq:S_outlier_condition} becomes $1=\lambda_{\mathrm{out}}/\lambda$, so the outlier lies at $\lambda=\lambda_{\mathrm{out}}$ whenever $|\lambda_{\mathrm{out}}|>r_s$. When $|\lambda_{\mathrm{out}}|<r_s$, this solution would lie inside the bulk, where the expansion does not hold, and no outlier separates from the bulk (cf.\ Ref.~\suppcite{tao2013outliers} for low-rank perturbations of bounded norm).

The terms $k\geq1$ do, however, displace the outlier randomly from one network to another. Keeping the largest, $k=1$, Eq.~\eqref{eq:S_outlier_condition} becomes $1=\lambda_{\mathrm{out}}/\lambda+X/\lambda^2$, with $X=\mathbf{w}^T\bar{J}\mathbf{1}=\sum_{ij}w_i\bar{J}_{ij}$, and to first order in $X$ its solution is $\lambda\simeq\lambda_{\mathrm{out}}+X/\lambda_{\mathrm{out}}$. Since the entries $\bar{J}_{ij}$ are independent with variances $v_j$, $X$ has variance $\sum_{ij}w_i^2v_j=q^2N\mu_E^2\left[f+g^2(1-f)\right]r_s^2$, so the shift has standard deviation $q\sqrt{N}\mu_E\left[f+g^2(1-f)\right]^{1/2}r_s/|\lambda_{\mathrm{out}}|$, which does not decrease with $N$. This shift is negligible at the early stage of Fig.~\ref{fig:3} ($\approx0.004$), where the bulk is small, and about $0.2$ at the adult stage, where the outlier lies far to the left of the stability boundary and does not affect the dynamics.

Together, Eqs.~\eqref{eq:S_bulk} and~\eqref{eq:S_outlier} give Eqs.~\eqref{eq:sprad} and ~\eqref{eq:outlier}. Inhibition acts on the two parts of the spectrum in opposite directions: increasing $g$ lowers the outlier and enlarges the bulk, the latter through the term proportional to $q(1-q)$, which vanishes in fully connected networks. With $\mu_E\sqrt{N}$ fixed, $\lambda_{\mathrm{out}}=q\sqrt{N}\,(\mu_E\sqrt{N})\left[f-g(1-f)\right]$ grows as $\sqrt{N}$ unless excitation and inhibition are close to balance, $g\simeq f/(1-f)$, whereas $r_s$ does not depend on $N$. When $\lambda_{\mathrm{out}}<0$ (inhibition-dominated), the outlier lies on the negative real axis and cannot destabilize the dynamics.

\clearpage
\section{PID across the phase diagram at other mean couplings}
\label{sec:supp_phase_muE}

\begin{figure}[H]
\centering
\includegraphics[width=\textwidth]{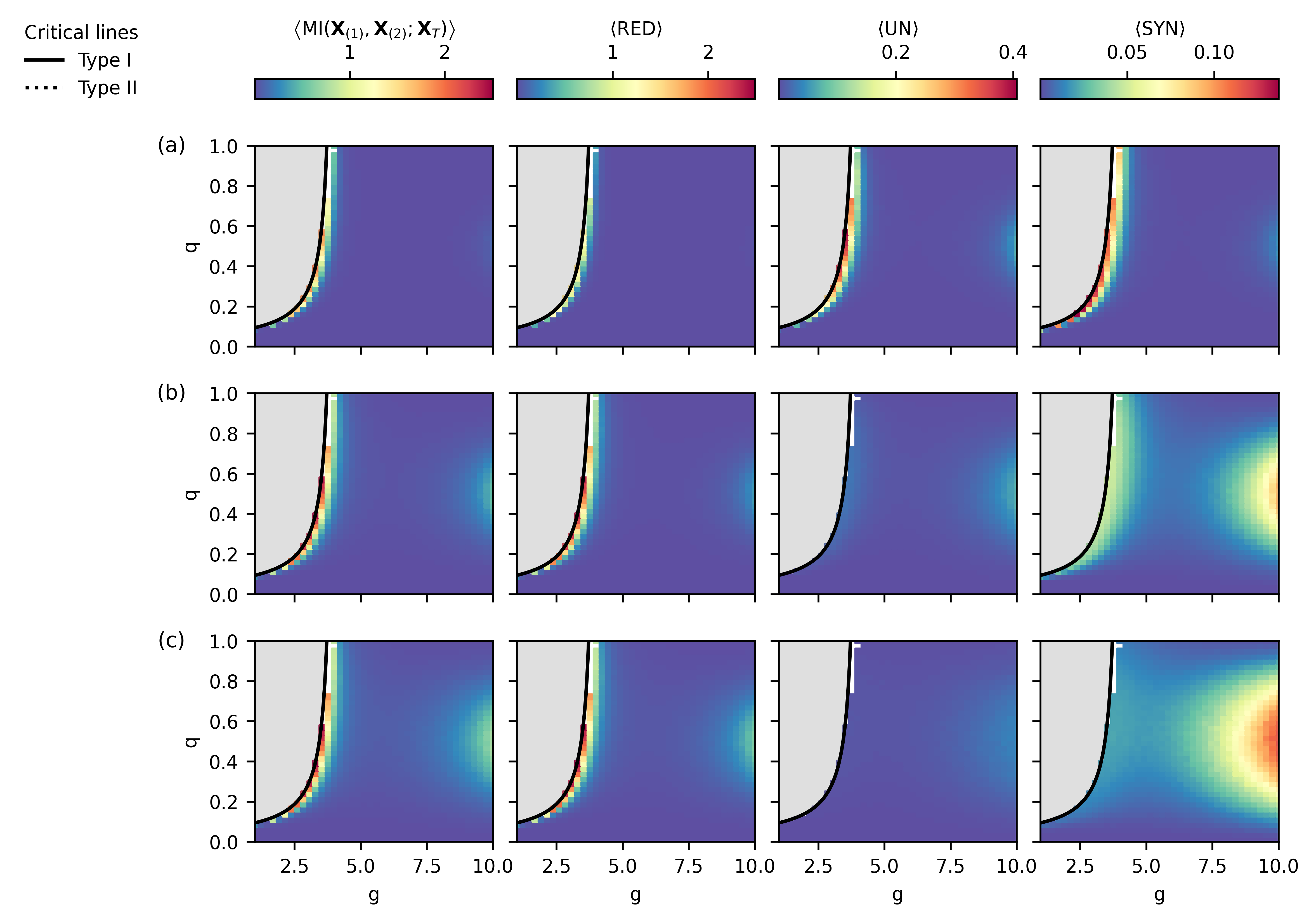}
\caption{\textbf{PID across the phase diagram at a smaller mean coupling.}
As Fig.~\ref{fig:5}, at $\mu_E\sqrt{N}=0.398$ instead of $0.5$. (a) Single-neuron sources. (b) Two groups of 13 neurons. (c) Two groups of 49 neurons. Grey: unstable region. Only the Type-I line lies in the plotted range; the Type-II line starts at $g\simeq10.9$. Parameters otherwise as in Fig.~\ref{fig:5}.}
\label{fig:S_phase_muE_low}
\end{figure}

\begin{figure}[H]
\centering
\includegraphics[width=\textwidth]{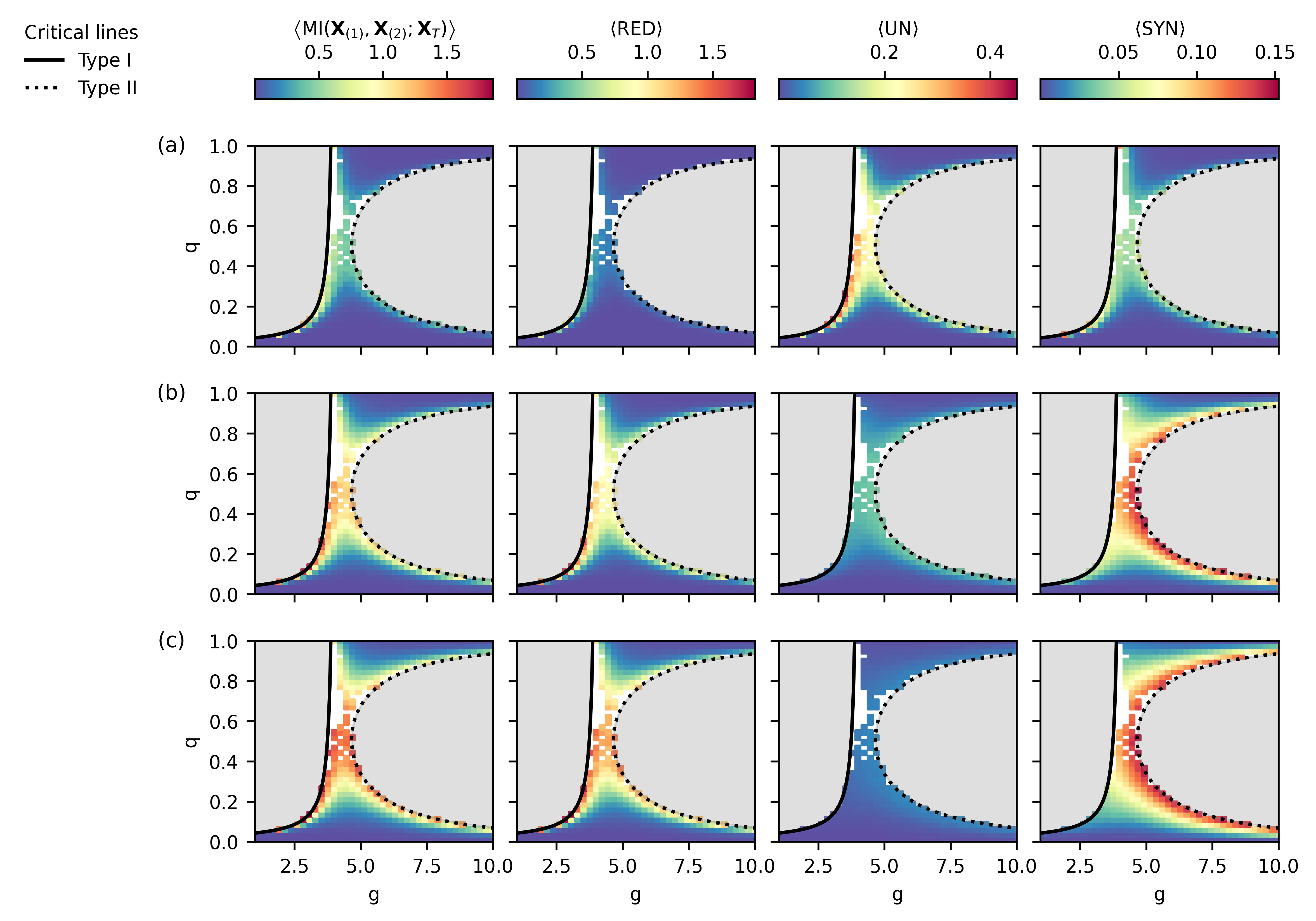}
\caption{\textbf{PID across the phase diagram at a larger mean coupling.}
As Fig.~\ref{fig:5}, at $\mu_E\sqrt{N}=0.868$ instead of $0.5$, close to the mean coupling of the adult stage ($0.85$). (a) Single-neuron sources. (b) Two groups of 13 neurons. (c) Two groups of 49 neurons. Grey: unstable region. Parameters otherwise as in Fig.~\ref{fig:5} ($\sigma=0.25/\sqrt{N}$; the model stages have $\sigma=0.05/\sqrt{N}$, which moves the critical lines by less than 1\%).}
\label{fig:S_phase_muE_adult}
\end{figure}

Figure~\ref{fig:5} shows the PID across the $(g,q)$ plane at $\mu_E\sqrt{N}=0.5$. Along the developmental trajectory of Fig.~\ref{fig:4}b the mean coupling also changes, from $\mu_E\sqrt{N}=0.1$ at the early stage to $0.85$ in adults, and it sets which critical regime the plane contains Eqs.~\eqref{eq:sprad} and ~\eqref{eq:outlier}. Figures~\ref{fig:S_phase_muE_low} and~\ref{fig:S_phase_muE_adult} show the same phase diagram at a smaller mean coupling, $\mu_E\sqrt{N}=0.398$ (the smallest we simulated), and at $\mu_E\sqrt{N}=0.868$, close to that of the adult stage ($0.85$). At $\mu_E\sqrt{N}=0.398$ only one-mode criticality is within the plotted range: the Type-I line runs from $q\simeq0.11$ at $g=1.5$ to $q=1$ at $g\simeq3.7$, and the bulk reaches the stability boundary only for $g\gtrsim10.9$. At the even smaller coupling of the early stage, $\mu_E\sqrt{N}=0.1$, the bulk would need $g\gtrsim44$, so one-mode criticality is the only one available. At $\mu_E\sqrt{N}=0.868$ the Type-I line moves to lower connection probabilities ($q\simeq0.05$--$0.13$ for $g$ between $1.5$ and $3$, rising to $q=1$ at $g\simeq3.9$), and the Type-II line enters the plane from $g\simeq4.7$.
% TO DO: describe the PID once the figures are drawn, e.g. whether redundancy dominates near the Type-I
% line and large-group synergy rises near the Type-II line, as in Fig. 5.
 
\clearpage
\section{What the network-intrinsic dynamics explain}
\label{sec:supp_network_alone}
 
We call network-intrinsic dynamics the activity that the network generates through its couplings when each neuron receives only its own independent private noise, of the same variance for all: no input is shared between neurons, so every correlation is generated by the coupling. The network is the sparse random excitatory--inhibitory network of the main text, which development moves from near Type-I to near Type-II criticality (Sec.~\ref{sec:supp_spectrum}; Fig.~\ref{fig:4}b). Here and in Figs.~\ref{fig:S_trajectory} and~\ref{fig:S_trajectory_pid}  we compare the network-intrinsic dynamics with the data.
 
\subsection{Features reproduced by the network-intrinsic dynamics}
\label{sec:supp_network_explains}
 
The network-intrinsic dynamics reproduces the features of the data that follow from the position of the network relative to the two critical regimes: (a) the strong synchronization of early development and its decrease with age (Figs.~\ref{fig:2} and~\ref{fig:3}); (b) an early correlation structure dominated by a single delocalized mode, generated by the outlier of the coupling spectrum near Type-I criticality; (c) the decay of the mean correlation with age, and the broad correlation distribution of adults, near Type-II criticality; (d) the changes with age of the information atoms of single-neuron sources (Fig.~\ref{fig:6}); (e) for sources of 49 neurons, the decrease of redundancy and mutual information with age, and the increase of unique information in adults (Fig.~\ref{fig:S_trajectory_pid}b); (f) the existence of functional communities in the adult stage.
 
\subsection{Features the network-intrinsic dynamics does not reproduce}
\label{sec:supp_network_misses}
 
Four features of the data are missing from the network-intrinsic dynamics, all of them in early development (Table~\ref{tab:supp_network_alone}): (i) At P8, recordings of about 430 neurons contain up to three functional communities of at least 100 neurons (Sec.~\ref{sec:supp_communities}); a field of view of the model without background contains none; (ii) The early correlation distribution is five times narrower in the network-intrinsic dynamics than in the data; (iii) Near Type-I criticality the network-intrinsic dynamics shows no subleading mode: $\lambda_2$ lies at the level of the bulk, and $\lambda_1/\lambda_2$ is about four times that of the data; (iv) Synergy of sources of 49 neurons is twenty times smaller in the network-intrinsic dynamics than in the data; 

The network-intrinsic dynamics also misses the early level of large-group redundancy and mutual information, although it reproduces their decrease with age. It also has almost no unique information of large groups at the early and late stages, where the data have it.
 
\begin{table}
\centering
\small
\caption{\textbf{Early features of the data and the model.} Data at P8 (median over subjects; unique information also at P14), the network-intrinsic dynamics (private noise only), and the network with the structured background of Sec.~\ref{sec:supp_background} at the corresponding model stage (Table~\ref{tab:supp_background_stages}). Information atoms for sources of 49 neurons. Communities: accepted communities per recording and their sizes, in the data (median recording: 434 neurons) and in model fields of view of 400 neurons (Table~\ref{tab:supp_background_communities}).}
\label{tab:supp_network_alone}
\begin{tabular}{llll}
\hline
 & Data & Network-intrinsic dynamics & With background \\
\hline
(i) Functional communities & 0--3, of 119--345 neurons & none & 3, of 124--144 neurons \\
(ii) Width of the correlations $\delta c$ & 0.15 & 0.03 & 0.13 \\
(iii) $\lambda_1/\lambda_2$ & 5.9 & 25.5 & 5.1 \\
(iv) Synergy & 0.127 & 0.006 & 0.177 \\
Unique information, early & 0.048 & 0.000 & 0.047 \\
Unique information, late (P14) & 0.049 & 0.003 & 0.019 \\
Redundancy, early & 0.89 & 0.21 & 0.83 \\
Mutual information, early & 1.06 & 0.22 & 1.05 \\
\hline
\end{tabular}
\end{table}

\subsection{Heterogeneous private noise}
\label{sec:supp_heterogeneity}
 
Before adding any input, we asked whether differences between neurons are enough. Heterogeneous noise is the simplest way to widen the early correlation distribution, since it makes neurons follow the dominant mode to different degrees. We gave each neuron $i$ a noise variance $d_i$, lognormal with mean one and log-standard deviation $1.2$, so that the noise matrix in $\Sigma=A^{-1}DA^{-T}$ is $D=\mathrm{diag}(d_i)$, at the connection probability of the early stage ($q=0.44$); the coupling matrix, and therefore stability and spectrum, are unchanged. The correlation distribution then becomes as broad as in the data, and large-group redundancy and mutual information reach the level of the data or exceed it, but the subleading collective modes are still missing (Table~\ref{tab:supp_heterogeneity}): $\lambda_2$ stays at the level of the bulk, $\lambda_1/\lambda_2$ remains several times that of the data, and large-group synergy remains low. Matching the mean and the width of the correlations is not enough; what is missing is shared activity spread over many collective modes.
 
\begin{table}
\centering
\small
\caption{Early stage: data at P8 (median over subjects) and the network-intrinsic dynamics of the early network (no structured input), with equal private noise and with heterogeneous private noise (lognormal, log-standard deviation 1.2, at the connection probability of the early stage, $q=0.44$), 10 networks each, analysed as the data (1200 samples of the covariance of random sets of 100 neurons; PID of the exact covariance). Heterogeneous noise reproduces the width of the correlation distribution and redundancy and mutual information of large groups, but not the subleading collective modes ($\lambda_2$ stays at the level of the bulk, $\lambda_1/\lambda_2$ remains large), nor large-group synergy.}
\label{tab:supp_heterogeneity}
\begin{tabular}{llll}
\hline
 & Data P8 & Network-intrinsic, equal noise & Network-intrinsic, heterogeneous noise \\
\hline
$\bar{c}$ & 0.39 & 0.29 & 0.42 \\
$\delta c$ & 0.15 & 0.03 & 0.17 \\
$\lambda_1/\lambda_2$ & 5.9 & 25.5 & 39.9 \\
$\lambda_2$ & 6.97 & 1.17 & 1.16 \\
Red, sources of 49 & 0.89 & 0.21 & 1.23 \\
MI, sources of 49 & 1.06 & 0.22 & 1.29 \\
Syn, sources of 49 & 0.127 & 0.006 & 0.038 \\
\hline
\end{tabular}
\end{table}

\subsection{A strong background next to a near-critical outlier}
\label{sec:supp_bulk_outlier}
 
The theory of Sec.~\ref{sec:supp_spectrum} explains why the random network cannot produce such shared activity at the early E/I ratio. With $K=qN$ inputs per neuron and $\sigma$ small, Eqs.~\eqref{eq:sprad} and \eqref{eq:outlier} gives
\begin{equation}
\frac{r_s}{\lambda_{\mathrm{out}}}\simeq\frac{1}{f-g(1-f)}\sqrt{\frac{(1-q)\left[f+g^2(1-f)\right]}{K}}.
\end{equation}
The outlier grows with $K$ and the bulk only with $\sqrt{K}$. At $g=1.7$, with the outlier close to one, the bulk is $0.07$ for the early stage ($K\simeq900$). A bulk half as large as the outlier would require about $25$ inputs per neuron, or, with $K\simeq900$, a spread of the weights about seven times the mean excitatory weight. Near balance of the mean input, $g\simeq f/(1-f)$, the same ratio is reached with realistic $K$, but this is far from the E/I ratio of early development. A strong background next to a dominant near-critical mode therefore requires structure that a random network does not have, in the connectivity or in the inputs. In early development the cortex is not driven by private noise alone, and shared external inputs are known to shape its activity; the next section adds such inputs to the model.
 
\clearpage
\section{A structured background in early development}
\label{sec:supp_background}

The main results of this work, the two critical regimes and the developmental trajectory between them, come from the network and do not depend on its input. The network-intrinsic dynamics, however, does not reproduce four secondary features of early activity, (i) to (iv) in Sec.~\ref{sec:supp_network_misses}. One likely missing ingredient is that the early somatosensory cortex is known to receive spatially organized input from the periphery and the thalamus. In the first postnatal week muscle twitches trigger spindle bursts in the corresponding parts of the body map~\suppcite{khazipov2004early}, spindle bursts synchronize local networks 200--400\,$\mu$m across~\suppcite{yang2009three}, and layer-4 neurons of the same barrel fire together in a patchwork pattern relayed by thalamocortical axons, which has largely disappeared in the second postnatal week~\suppcite{mizuno2018patchwork}. Around P12 the sensory responses of the cortex change abruptly~\suppcite{dooley2018awakening}. 

We therefore add this input to the model as a structured external drive, that we call the background. We devise it as \emph{a phenomenological complement to the network}: its purpose is to test whether the four features of Sec.~\ref{sec:supp_network_misses} are what one expects from the shared input that the early cortex receives. We did not tune it to match the values of the data: the aim is to see in the model the qualitative tendencies of the data. 
In the model with the structured background, every neuron receives private noise, independent of all other neurons, plus the \emph{background}, i.e. shared input from external sources modelled as white noise. The covariance of the total noise input is
\begin{equation}
Q = \underbrace{p\,I}_{\text{private noise}} + \underbrace{s\,BB^{T}}_{\text{background}},
\label{eq:S_background}
\end{equation}
with $p=0.5$ the variance of the private noise, and the covariance of the activity is $\Sigma=A^{-1}QA^{-T}$. 

The background contains no input common to all neurons: each group input is taken relative to its mean over the network, and the pattern weights have zero mean. This choice is motivated by experimental evidence suggesting that the shared component is small.
A common input is treated separately in Sec.~\ref{sec:supp_alt_dominant}.
 
\subsection{Input groups account for functional communities}
\label{sec:supp_bg_groups}
\label{sec:supp_alt_fov}
 
\begin{figure}[H]
\centering
\includegraphics[width=0.4\textwidth]{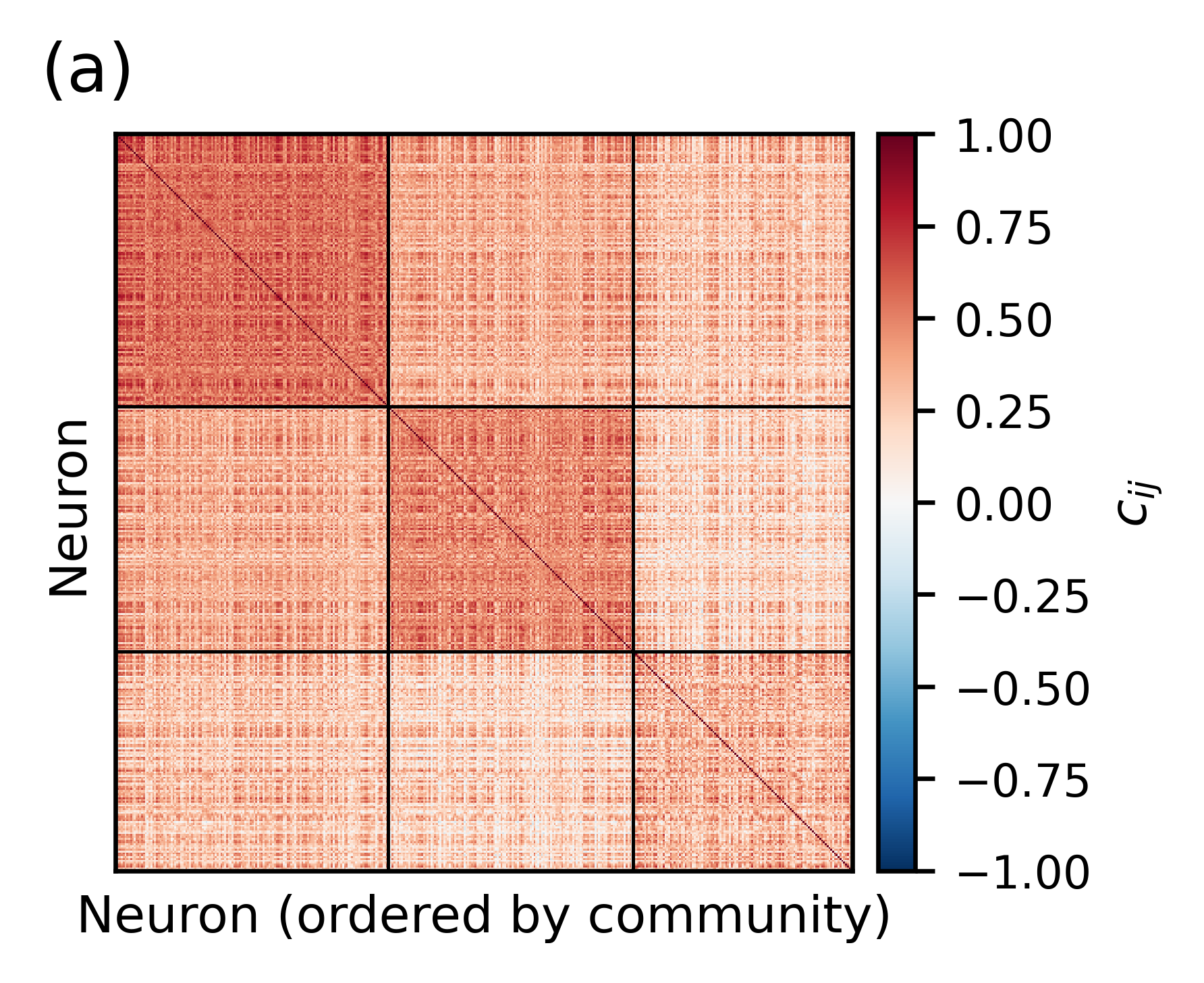}\hspace{0.03\textwidth}
\includegraphics[width=0.425\textwidth]{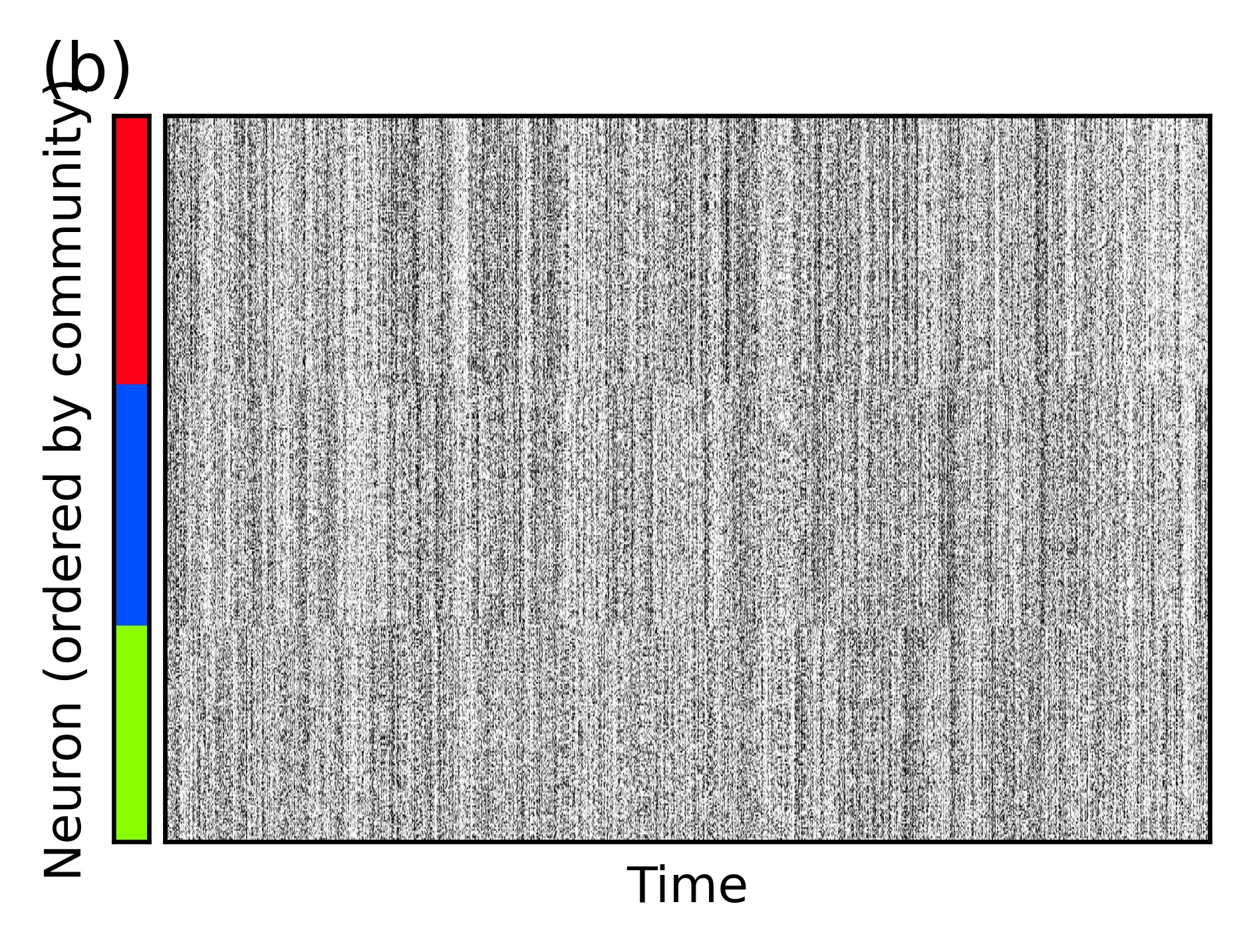}
\caption{\textbf{A field of view of the early model.} 400 neurons of the early stage, from all input groups, with the structured background. (a) Correlation matrix ordered by the communities detected as in the data (solid lines: borders between communities; after the dashed line: neurons in no accepted community). (b) Simulated activity in the same order (z-scored, grey scale from 0 to 1 standard deviation), with the community of each neuron in color (grey: no community).}
\label{fig:S_alt_fov}
\end{figure}

The input groups stand for spatially segregated sources fading in the second postnatal week. They account for functional modularity in early development, i.e. feature (i): in a field of view of 400 neurons of the early network, the community detection used for the data finds three communities of 124 to 144 neurons, each made of the neurons of one input group, and none without background (Table~\ref{tab:supp_background_communities}; Fig.~\ref{fig:S_alt_fov}). Pairs from different communities remain correlated, and the raster shows events shared by the whole field of view, as in the data, because the near-critical mode of the network extends over all neurons.
The cohesion of the communities (Methods) is about $0.5$ in the data at P7--P8 and $0.3$ in the early model, where the near-critical mode also correlates neurons of different groups. Inside a community the input groups only raise the mean correlation; they do not produce the subleading modes or the synergy (Table~\ref{tab:supp_robustness}).
 
\begin{table}
\centering
\small
\caption{Functional communities of the early model stage: 400 neurons drawn from the whole network (all input groups), detected and accepted exactly as in the data (consensus clustering, stability and cohesion criteria, at least 100 neurons). Each accepted community is made of the neurons of one input group.}
\label{tab:supp_background_communities}
\begin{tabular}{llll}
\hline
Network & Model & Accepted & Sizes \\
\hline
1 & with background & 3 & 138, 136, 126 \\
1 & network-intrinsic dynamics & 0 & -- \\
2 & with background & 3 & 138, 135, 127 \\
2 & network-intrinsic dynamics & 0 & -- \\
3 & with background & 3 & 144, 132, 124 \\
3 & network-intrinsic dynamics & 0 & -- \\
\hline
\end{tabular}
\end{table}

\subsection{Input patterns account for spread of the correlations, subleading modes and early synergy}

\subsubsection{Spread of the correlations and subleading modes}
\label{sec:supp_bg_patterns}
Within a community, a neuron receives many inputs of different strength. A source of the model is an independent fluctuation of the external input, not a presynaptic cell: external neurons that fire together act as one source. That such inputs are heterogeneous, with a few strong and many weak, agrees with the heavy-tailed strengths of cortical connections~\suppcite{lefort2009excitatory,song2005highly,buzsaki2014log}. The specific form of the patterns ($1/k$ strengths, 100 sources, weights of both signs) is not taken from experiments. The $1/k$ decay is chosen from the data: at P7--P9 the correlation spectrum of a community has, besides the dominant mode, about four modes above the spectrum of the time-shifted activity (Fig.~\ref{fig:1}d), each 1.3 to 1.4 times weaker than the one before, and $1/k$ strengths give this decay in the model. Other profiles with strong and weak sources work as well Sec.~\ref{sec:supp_bg_families}). 

The patterns account for features (ii) and (iii), i.e. the spread of the correlations and subleading collective modes in early development. With them, the single mode of the early network becomes a dominant mode on top of weaker collective modes, and the correlation distribution broadens: $\delta c$ goes from $0.03$ to $0.13$ (data: $0.15$) and $\lambda_1/\lambda_2$ from $25.5$ to $5.1$ (data: $5.9$; Table~\ref{tab:supp_background_stages}).
 
\subsubsection{Input patterns: early synergy}
\label{sec:supp_alt_synergy}

%\item[(v)] \emph{Unique information of large groups during development.} 
 
\begin{figure}[H]
\centering
\includegraphics[width=0.9\textwidth]{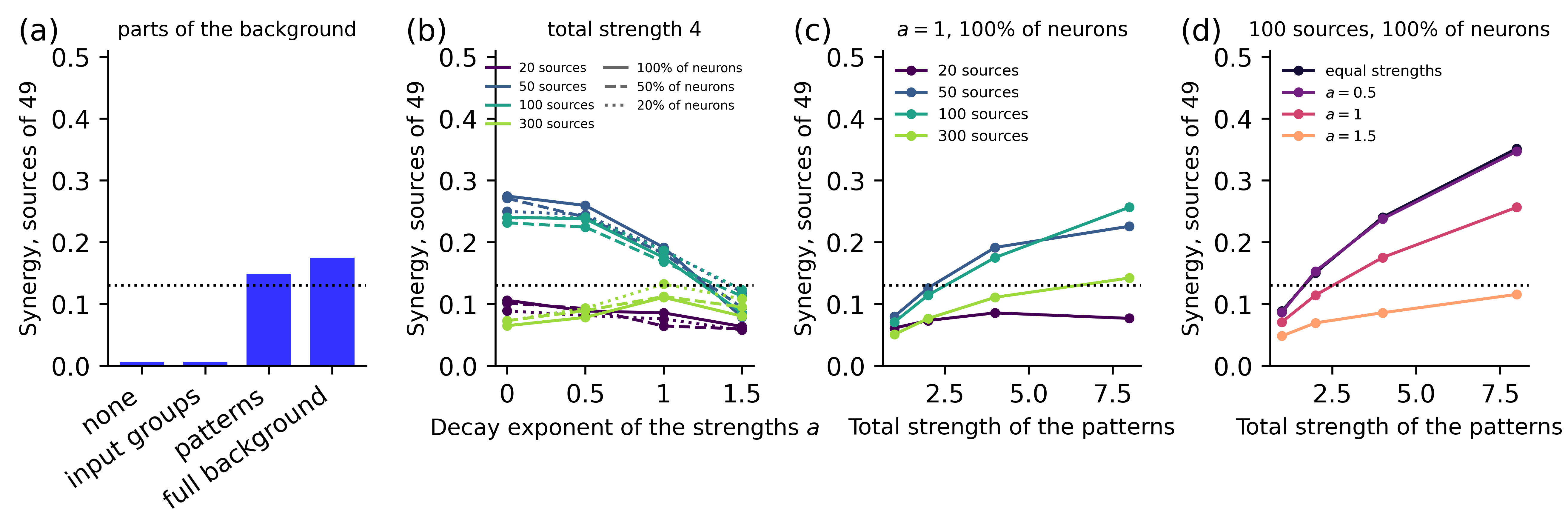}
\caption{\textbf{Early synergy comes from the input patterns.} Synergy of sources of 49 neurons at the early stage, early network near Type-I criticality. (a) For each part of the background alone and together (private noise always present). (b) Against the decay exponent $a$ of the strengths of the patterns, $k^{-a}$ (0: equal strengths), one line per number of sources (colors in the legend) and line style per fraction of neurons each source reaches; total strength 4. (c) Against the total strength of the patterns, one line per number of sources ($a=1$, each source reaching all neurons). (d) Against the total strength, one line per decay exponent (100 sources, each reaching all neurons). Early background: 100 sources, $a=1$, each reaching all neurons, total strength 4. Dotted: the data at P8. Mean over three networks.}
\label{fig:S_alt_synergy}
\end{figure}

The same patterns account for feature (iv). Synergy of large groups stays near zero without input or with the input groups, and appears only with the input patterns (Fig.~\ref{fig:S_alt_synergy}a): many shared modes of different strengths let two groups of neurons carry jointly information about the target that neither carries alone, which a single shared mode cannot do. The early synergy is therefore a property of the input in the model, not of the network. It is present for any number of sources, decay of their strengths and fraction of neurons they reach, and grows with the total strength of the patterns (Fig.~\ref{fig:S_alt_synergy}b--d).
 
\subsubsection{Families of input patterns}
\label{sec:supp_bg_families}
 
The subleading modes and the early synergy should not depend on the particular profile of the input patterns, only on the input having a few strong and many weak sources. To test this, we replaced the $1/k$ profile with three other families, all with 100 sources and the same total strength: strengths decaying exponentially, $e^{-k/8}$; drawn from a log-normal distribution (log-SD $1.34$); and two levels, i.e. ten sources thirty times stronger than the other ninety. Their parameters are set so that the input is as concentrated on its strongest sources as with $1/k$ (the same participation ratio of the strengths, about 16), so that only the shape of the profile differs. As controls we used equal strengths and no patterns. This comparison and those of Secs.~\ref{sec:supp_alt_dominant} and~\ref{sec:supp_background_parameters} use the exact covariance of five networks, so their values differ somewhat from those of Table~\ref{tab:supp_background_stages} (1200 samples, ten networks).
 
\begin{figure}[H]
\centering
\includegraphics[width=0.75\textwidth]{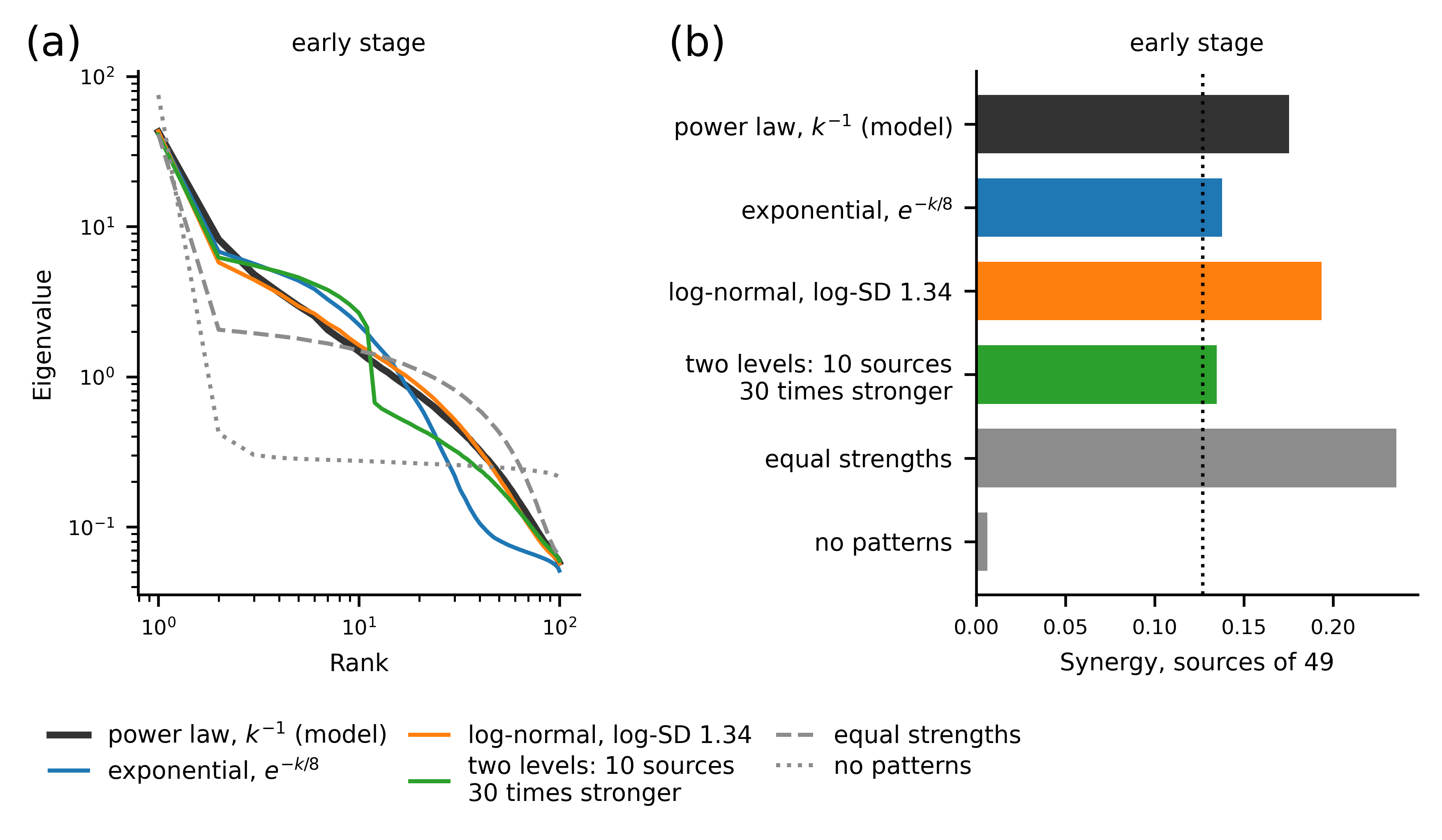}
\caption{\textbf{Families of input patterns.} 100 sources of total strength 4, each reaching all neurons, with strengths following different profiles of about the same effective number of sources; input groups as in the early background. (a) Eigenvalue spectrum of the correlation matrix of sets of 100 neurons at the early stage (exact long-time covariance, mean over 30 sets and five networks); black: the model ($1/k$). (b) Synergy of sources of 49 neurons at the early stage; dotted: the data at P8.}
\label{fig:S_alt_families}
\end{figure}

All four families give a dominant mode on top of subleading modes that decrease with rank (Fig.~\ref{fig:S_alt_families}a) and similar values for the measures we consider (see Table~\ref{tab:supp_families}). With equal strengths the modes below the dominant one have comparable sizes, $\lambda_1/\lambda_2$ is almost four times larger and the correlation distribution half as wide. Without patterns the dominant mode stands alone. Synergy appears with every set of patterns ($0.14$ to $0.19$ for the four families and $0.24$ with equal strengths, against $0.006$ without them; Fig.~\ref{fig:S_alt_families}b). To reproduce the data, the model thus requires shared input with strong and weak components, not a particular family of input patterns.
 
\begin{table}
\centering
\small
\caption{Families and cases of input patterns. Unless stated, 100 sources of total strength 4, each reaching 100\% of the neurons; families: other profiles of the strengths with about the same effective number of sources; input groups, networks and recorded neurons as in the reference. Information atoms of sources of 49 neurons. Exact covariance, mean over 5 networks. Data: median over subjects.}
\label{tab:supp_families}
\begin{tabular}{lllllllll}
\hline
Input patterns & $\delta c$, early & $\lambda_1/\lambda_2$, early & Syn, early & MI, early & $\delta c$, late & $\lambda_1/\lambda_2$, late & Syn, late & MI, late \\
\hline
Data (P8, P14) & 0.15 & 5.9 & 0.127 & 1.06 & 0.09 & 2.8 & 0.077 & 0.44 \\
power law, $k^{-1}$ (model) & 0.13 & 5.5 & 0.175 & 1.12 & 0.11 & 2.8 & 0.054 & 0.43 \\
exponential, $e^{-k/8}$ & 0.14 & 6.5 & 0.138 & 1.32 & 0.12 & 3.5 & 0.056 & 0.50 \\
log-normal, log-SD 1.34 & 0.11 & 8.1 & 0.194 & 1.15 & 0.10 & 4.3 & 0.058 & 0.45 \\
two levels: 10 sources 30 times stronger & 0.14 & 6.8 & 0.135 & 1.16 & 0.12 & 3.8 & 0.048 & 0.48 \\
equal strengths & 0.06 & 20.5 & 0.236 & 0.84 & 0.06 & 9.3 & 0.060 & 0.34 \\
no patterns & 0.01 & 203.5 & 0.006 & 0.79 & 0.05 & 15.4 & 0.013 & 0.31 \\
\hline
\end{tabular}
\end{table}

\subsection{The model with the full background}
\label{sec:supp_background_stages}
 
With the input groups and input patterns, the model follows the tendencies of the data in the measures that the network-intrinsic dynamics misses (Table~\ref{tab:supp_background_stages}). At the early stage the correlation distribution is broad, the dominant mode sits on top of subleading modes, and large groups carry redundancy and mutual information at the level of the data, which the network-intrinsic dynamics underestimates by a factor of four to five, and synergy somewhat above it ($0.18$ against $0.13$), where the network-intrinsic dynamics has almost none. At the late stage these measures decrease with the fading input, as in the data, and in adults, without developmental input, the many-mode regime of the network sets them. The values are of the order of the data, not equal to them, as expected for a background that was not fitted.
 
\begin{table}
\centering
\small
\caption{Data (median over subjects) and model stages of Figs.~3 and~6: the network-intrinsic dynamics (Intrinsic: private noise only) and with the structured background at the strength of each stage (Sec.~\ref{sec:supp_background}). 10 networks per stage, analysed as the data (1200 samples of the covariance of random sets of 100 neurons; PID of the exact covariance).}
\label{tab:supp_background_stages}
\begin{tabular}{llllllllll}
\hline
 & P8 & Intrinsic & + backgr. & P14 & Intrinsic & + backgr. & Adult & Intrinsic & + backgr. \\
\hline
$\bar{c}$ & 0.39 & 0.29 & 0.40 & 0.09 & 0.10 & 0.19 & 0.10 & 0.20 & 0.20 \\
$\delta c$ & 0.15 & 0.03 & 0.13 & 0.09 & 0.05 & 0.11 & 0.15 & 0.16 & 0.16 \\
$\lambda_1/\lambda_2$ & 5.9 & 25.5 & 5.1 & 2.8 & 8.0 & 3.0 & 2.9 & 4.0 & 4.0 \\
$\lambda_2$ & 6.97 & 1.17 & 8.47 & 4.11 & 1.52 & 7.24 & 6.76 & 6.96 & 6.96 \\
Red, single sources & 0.125 & 0.052 & 0.103 & 0.011 & 0.011 & 0.028 & 0.032 & 0.059 & 0.059 \\
Syn, single sources & 0.055 & 0.030 & 0.039 & 0.008 & 0.008 & 0.017 & 0.018 & 0.030 & 0.030 \\
MI, single sources & 0.287 & 0.088 & 0.243 & 0.040 & 0.028 & 0.084 & 0.138 & 0.178 & 0.178 \\
Red, sources of 49 & 0.89 & 0.21 & 0.83 & 0.30 & 0.13 & 0.38 & 0.69 & 0.73 & 0.73 \\
Syn, sources of 49 & 0.127 & 0.006 & 0.177 & 0.077 & 0.012 & 0.055 & 0.093 & 0.114 & 0.114 \\
MI, sources of 49 & 1.06 & 0.22 & 1.05 & 0.44 & 0.15 & 0.45 & 0.85 & 0.88 & 0.88 \\
\hline
\end{tabular}
\end{table}

\subsection{Near Type-I criticality or a common input?}
\label{sec:supp_alt_dominant}
 
A common input to a community can also produce a dominant mode. Could the dominant mode at P7--P8 come from such an input, and not from proximity to Type-I criticality?
 
\begin{figure}[H]
\centering
\includegraphics[width=\textwidth]{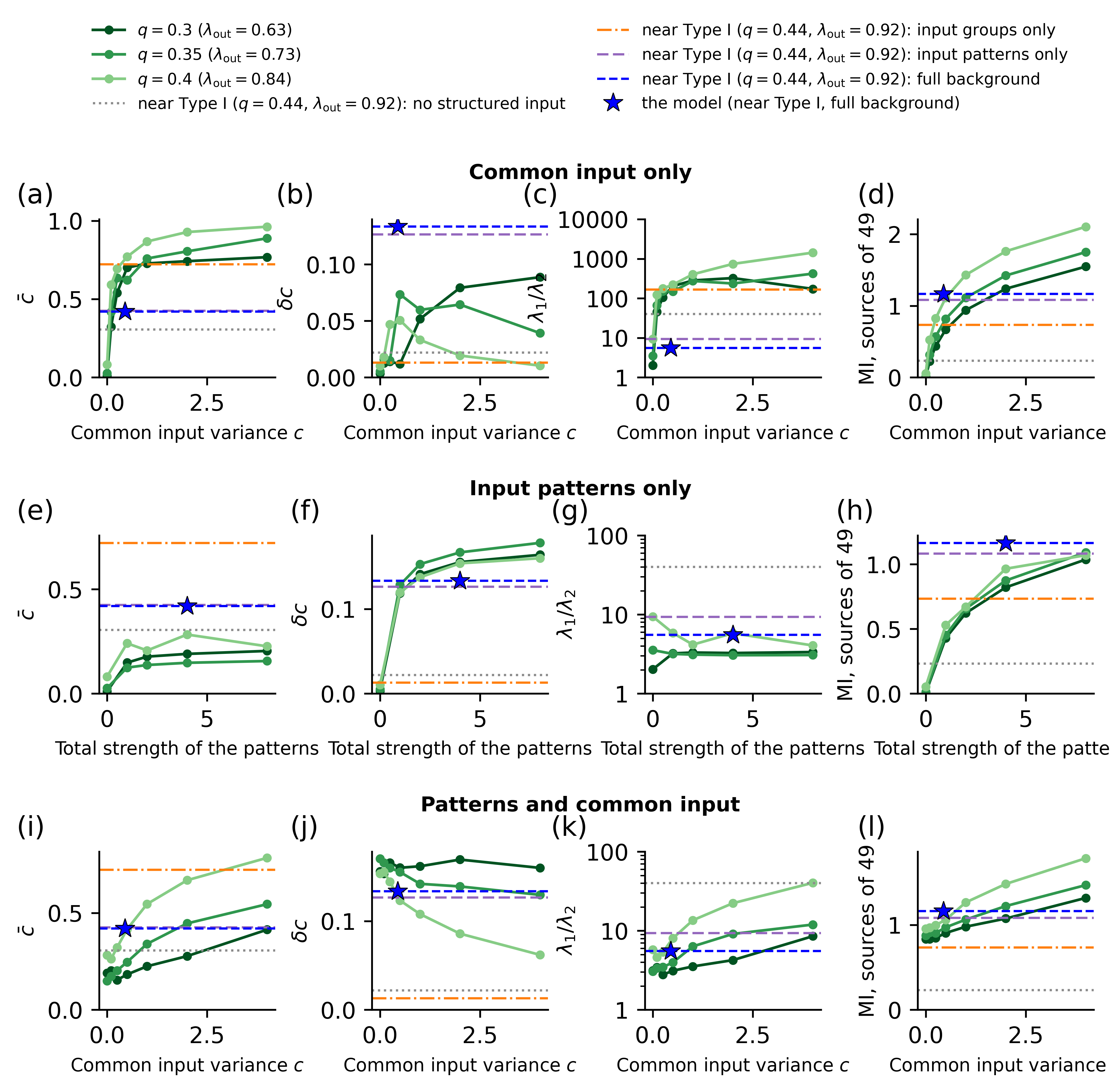}
\caption{\textbf{The early dominant mode: proximity to Type-I criticality or structured input.} Green: networks with the early $g$ and $\mu_E$ and a lower connection probability $q$ (outlier $\lambda_{\mathrm{out}}$ in the legend), further from Type-I criticality, with private noise plus (a--d) an input common to all neurons of the recorded community, of variance $c$; (e--h) the input patterns of the early background, of total strength given on the horizontal axis (early background: 4); (i--l) the input patterns of the early background and the common input. Horizontal lines: the early network near Type-I criticality with no structured input (grey dotted), the input groups only (orange), the input patterns only (purple) and the full background (blue dashed), the same in every panel; private noise in all. Blue stars: the model (near Type-I criticality, full background), placed at its own input on the horizontal axis: the input groups act on the recorded community as a common input of variance $0.44$, and the patterns have total strength 4. Columns: mean and standard deviation of the pairwise correlations, $\lambda_1/\lambda_2$ and mutual information of sources of 49 neurons. Mean over three networks.}
\label{fig:S_alt_dominant}
\end{figure}

To test the alternative, we moved the early network away from criticality by lowering the connection probability, $q=0.30$, $0.35$ and $0.40$ instead of $0.44$ (outlier $\lambda_{\mathrm{out}}=0.63$, $0.73$ and $0.84$ instead of $0.92$; Table~\ref{tab:supp_dominant_mode}). A common input is modelled as one more source shared by all recorded neurons, which adds $c\,uu^{T}$ to $Q$, where $c$ is its variance and $u_i=1$ for the recorded neurons and $0$ otherwise. In addition to private noise, the networks received either this common input, the input patterns of the early background, or both (Fig.~\ref{fig:S_alt_dominant}).

%In the linear model an input is a fluctuation around the operating point, so a negative value is an input below its average, not an inhibitory one. This is an assumption, and it matters: near Type-I criticality the network amplifies any common input into its dominant mode (Sec.~\ref{sec:supp_input_only}).
 
Away from criticality, neither input works alone. The common input alone synchronizes the community but leaves a single mode and a narrow correlation distribution (a--d). The input patterns alone give a broad correlation distribution but a lower mean correlation (e--h). Together they reproduce the early stage about as well as the network near Type-I criticality (i--l), for instance with $q=0.40$ and $c=0.5$ or $q=0.35$ and $c=1$ (Table~\ref{tab:supp_dominant_mode}). The dominant mode is then made by the input: without the common input the mean correlation is $0.15$ to $0.28$. Correlations and information measures cannot tell the two explanations apart, and neither can the time course of the leading mode. With white input it is about three times slower than the next modes both near Type-I criticality and in these alternatives, a slow common input makes it slower still, and our recordings (two to three times slower at P8--P11) do not resolve the difference.
 
What separates the two explanations is the size of the common input they need: none near Type-I criticality, and about a third ($28$--$35\%$) of the variance of every neuron away from it. Experiments do not support such a drive. Plucking the whiskers from P2 does not change the correlations of layer 2/3 neurons from P9 on, nor the timing of the decorrelation~\suppcite{Golshani2009}, and blocking the whisker pad halves the rate of spindle bursts in the newborn barrel cortex without abolishing them~\suppcite{yang2009three}. Silencing the sensory thalamus does not change the activity synchronized across barrels at P9, in which about 70\% of the neurons take part, whereas it abolishes the thalamus-dependent activity of P4--P5~\suppcite{nakazawa2020developmental}. The synchronized activity at the end of the first postnatal week is thus generated within the cortex, as expected near Type-I criticality, which is also consistent with the E/I ratio of the early cortex~\suppcite{zhang2011}.
 
The two explanations make opposite predictions: when the input is reduced, the dominant mode survives if it comes from proximity to Type-I criticality and weakens if it is driven by the input. Measuring the correlation structure under thalamic silencing at P7--P8, and not only the rate of events as in \suppcite{nakazawa2020developmental}, would provide a more direct way to distinguish between the two explanations.

\begin{table}
\centering
\small
\caption{The early dominant mode from proximity to Type-I criticality or from a common input. Near Type I: the early network with its full background (white input). The other rows: the early $g$ and $\mu_E$ with a lower connection probability $q$, further from Type-I criticality, with private noise, the input patterns of the early background and an input common to all neurons of the recorded community, of variance $c$ (private noise: 0.50). $\lambda_{\mathrm{out}}$: outlier of the coupling matrix. MI: sources of 49 neurons. Share: fraction of each neuron's variance driven by the common input. Ratio: integrated autocorrelation time of the leading correlation mode over the mean of modes 2--5, with the common input white or of correlation time $\tau_c$ (units of the neuronal time constant; the other inputs white). Mean over 3 networks.}
\label{tab:supp_dominant_mode}
\begin{tabular}{llllllllllll}
\hline
Case & $\lambda_{\mathrm{out}}$ & $\bar{c}$ & $\delta c$ & $\lambda_1/\lambda_2$ & MI & Share & Ratio, white & $\tau_c=2$ & $\tau_c=10$ & $\tau_c=50$ & $\tau_c=100$ \\
\hline
near Type I, $q=0.44$ & 0.92 & 0.42 & 0.13 & 5.6 & 1.17 & 0.00 & 3.2 &  &  &  &  \\
$q=0.3$, $c=0$ & 0.63 & 0.19 & 0.16 & 3.1 & 0.83 & 0.00 & 1.2 & 1.2 & 1.2 & 1.2 & 1.2 \\
$q=0.3$, $c=0.1$ & 0.63 & 0.20 & 0.15 & 3.4 & 0.83 & 0.02 & 1.2 & 1.3 & 1.3 & 1.3 & 1.3 \\
$q=0.3$, $c=0.25$ & 0.63 & 0.15 & 0.17 & 2.8 & 0.85 & 0.05 & 1.2 & 1.2 & 1.2 & 1.2 & 1.2 \\
$q=0.3$, $c=0.5$ & 0.63 & 0.18 & 0.16 & 3.1 & 0.90 & 0.09 & 1.3 & 1.4 & 1.4 & 1.4 & 1.4 \\
$q=0.3$, $c=1$ & 0.63 & 0.22 & 0.16 & 3.5 & 0.98 & 0.15 & 1.8 & 2.3 & 3.5 & 5.0 & 5.4 \\
$q=0.3$, $c=2$ & 0.63 & 0.28 & 0.17 & 4.2 & 1.08 & 0.24 & 2.0 & 2.7 & 4.7 & 8.5 & 10.1 \\
$q=0.3$, $c=4$ & 0.63 & 0.41 & 0.16 & 8.5 & 1.32 & 0.35 & 2.2 & 2.7 & 3.8 & 4.7 & 4.8 \\
$q=0.35$, $c=0$ & 0.73 & 0.15 & 0.17 & 3.1 & 0.88 & 0.00 & 1.2 & 1.2 & 1.2 & 1.2 & 1.2 \\
$q=0.35$, $c=0.1$ & 0.73 & 0.17 & 0.17 & 3.4 & 0.91 & 0.03 & 1.3 & 1.3 & 1.3 & 1.3 & 1.3 \\
$q=0.35$, $c=0.25$ & 0.73 & 0.20 & 0.16 & 3.5 & 0.90 & 0.08 & 1.6 & 1.6 & 1.7 & 1.7 & 1.7 \\
$q=0.35$, $c=0.5$ & 0.73 & 0.25 & 0.16 & 4.0 & 0.97 & 0.14 & 2.1 & 2.4 & 2.8 & 3.2 & 3.3 \\
$q=0.35$, $c=1$ & 0.73 & 0.34 & 0.14 & 6.3 & 1.06 & 0.23 & 2.1 & 2.4 & 2.8 & 3.1 & 3.2 \\
$q=0.35$, $c=2$ & 0.73 & 0.45 & 0.14 & 9.1 & 1.22 & 0.35 & 2.7 & 3.2 & 4.1 & 5.0 & 5.1 \\
$q=0.35$, $c=4$ & 0.73 & 0.54 & 0.13 & 12.0 & 1.47 & 0.49 & 3.3 & 4.3 & 7.5 & 17.0 & 23.8 \\
$q=0.4$, $c=0$ & 0.84 & 0.28 & 0.15 & 5.7 & 0.95 & 0.00 & 1.9 & 1.9 & 1.9 & 1.9 & 1.9 \\
$q=0.4$, $c=0.1$ & 0.84 & 0.26 & 0.16 & 4.6 & 0.97 & 0.07 & 2.7 & 2.8 & 3.0 & 3.1 & 3.1 \\
$q=0.4$, $c=0.25$ & 0.84 & 0.32 & 0.14 & 5.3 & 1.00 & 0.16 & 3.3 & 3.6 & 4.2 & 4.7 & 4.8 \\
$q=0.4$, $c=0.5$ & 0.84 & 0.42 & 0.12 & 8.0 & 1.06 & 0.28 & 2.9 & 3.1 & 3.5 & 3.9 & 4.0 \\
$q=0.4$, $c=1$ & 0.84 & 0.55 & 0.11 & 13.6 & 1.27 & 0.39 & 4.0 & 4.4 & 5.4 & 6.5 & 6.7 \\
$q=0.4$, $c=2$ & 0.84 & 0.67 & 0.09 & 22.3 & 1.48 & 0.56 & 4.8 & 5.4 & 7.3 & 10.2 & 11.0 \\
$q=0.4$, $c=4$ & 0.84 & 0.78 & 0.06 & 40.4 & 1.79 & 0.75 & 5.4 & 6.3 & 9.7 & 16.4 & 18.9 \\
\hline
\end{tabular}
\end{table}

\subsection{Parameter constraints and choices}
\label{sec:supp_background_parameters}
 
The network parameters ($g$, $\mu_E$, $q$) come from the developmental literature and the phase diagram, independently of the background. The background has parameters set by hand on the early and late data: the strength of the input groups; the number, total strength, decay and coverage of the input patterns; and the late strength. To see which of them matter, we changed one at a time on the same networks (Table~\ref{tab:supp_robustness}).

Neither the number and strength of the input groups nor the fraction of neurons each pattern reaches changes the measures much.
Three properties of the input do matter. First, the patterns must combine strong and weak sources: with equal strengths or a flat decay ($k^{-0.5}$) the dominant mode is too strong ($\lambda_1/\lambda_2=21$ and $13$, against $5.5$), and with few sources or a steep decay ($k^{-1.5}$) the mutual information of large groups is too large. Second, the background must contain no input common to all neurons: with the common part of the group input added, $\lambda_1/\lambda_2=56$. Third, the share of the variance carried by the patterns sets the size of the early synergy ($0.11$--$0.12$ with half their strength or twice the private noise, $0.26$ with twice their strength or half the private noise).
 
\begin{table}
\centering
\small
\caption{Robustness of the model to the details of the structured background: one ingredient changed at a time (5 networks per stage, the same networks in every row). Early stage: dominance $\lambda_1/\lambda_2$ and synergy of sources of 49 neurons; mutual information of sources of 49 neurons at the early, late and adult stage; unique information at the late stage. Data (median over subjects): $\lambda_1/\lambda_2=5.9$, $\mathrm{Syn}=0.13$, $\mathrm{MI}=1.06$ at P8; $\mathrm{MI}=0.44$, $\mathrm{Un}=0.049$ at P14; $\mathrm{MI}=0.85$ in adults.}
\label{tab:supp_robustness}
\begin{tabular}{lllll}
\hline
Variant & $\lambda_1/\lambda_2$ & Syn & MI E / L / A & Un (late) \\
\hline
reference & 5.5 & 0.18 & 1.12 / 0.43 / 0.96 & 0.018 \\
2 input groups & 6.3 & 0.18 & 1.13 / 0.49 / 0.96 & 0.019 \\
5 input groups & 4.6 & 0.19 & 1.10 / 0.46 / 0.96 & 0.024 \\
group strength 0.5 & 6.4 & 0.17 & 1.11 / 0.49 / 0.96 & 0.020 \\
group strength $\times2$ & 7.6 & 0.18 & 1.17 / 0.52 / 0.96 & 0.020 \\
no input groups & 9.2 & 0.15 & 1.12 / 0.45 / 0.96 & 0.015 \\
uncentred groups & 55.5 & 0.16 & 1.67 / 0.46 / 0.96 & 0.017 \\
20 sources & 5.1 & 0.08 & 1.44 / 0.56 / 0.96 & 0.021 \\
300 sources & 5.2 & 0.11 & 0.83 / 0.38 / 0.96 & 0.015 \\
equal strengths & 20.5 & 0.24 & 0.84 / 0.34 / 0.96 & 0.018 \\
strengths $\propto k^{-0.5}$ & 12.7 & 0.23 & 0.92 / 0.36 / 0.96 & 0.019 \\
strengths $\propto k^{-1.5}$ & 6.1 & 0.09 & 1.36 / 0.60 / 0.96 & 0.015 \\
total strength $\times0.5$ & 7.8 & 0.12 & 0.96 / 0.36 / 0.96 & 0.012 \\
total strength $\times2$ & 6.2 & 0.26 & 1.31 / 0.63 / 0.96 & 0.028 \\
sources reach 20\% of neurons & 7.3 & 0.19 & 1.05 / 0.40 / 0.96 & 0.024 \\
unequal input per neuron & 5.4 & 0.16 & 1.02 / 0.43 / 0.96 & 0.017 \\
private noise 0.25 & 5.3 & 0.26 & 1.32 / 0.61 / 0.96 & 0.027 \\
private noise 1 & 5.8 & 0.11 & 0.91 / 0.29 / 0.96 & 0.012 \\
\hline
\end{tabular}
\end{table}

\clearpage
\section{Model along the developmental trajectory}
\label{sec:supp_trajectory}

\begin{figure}[H]
\centering
\includegraphics[width=0.45\textwidth]{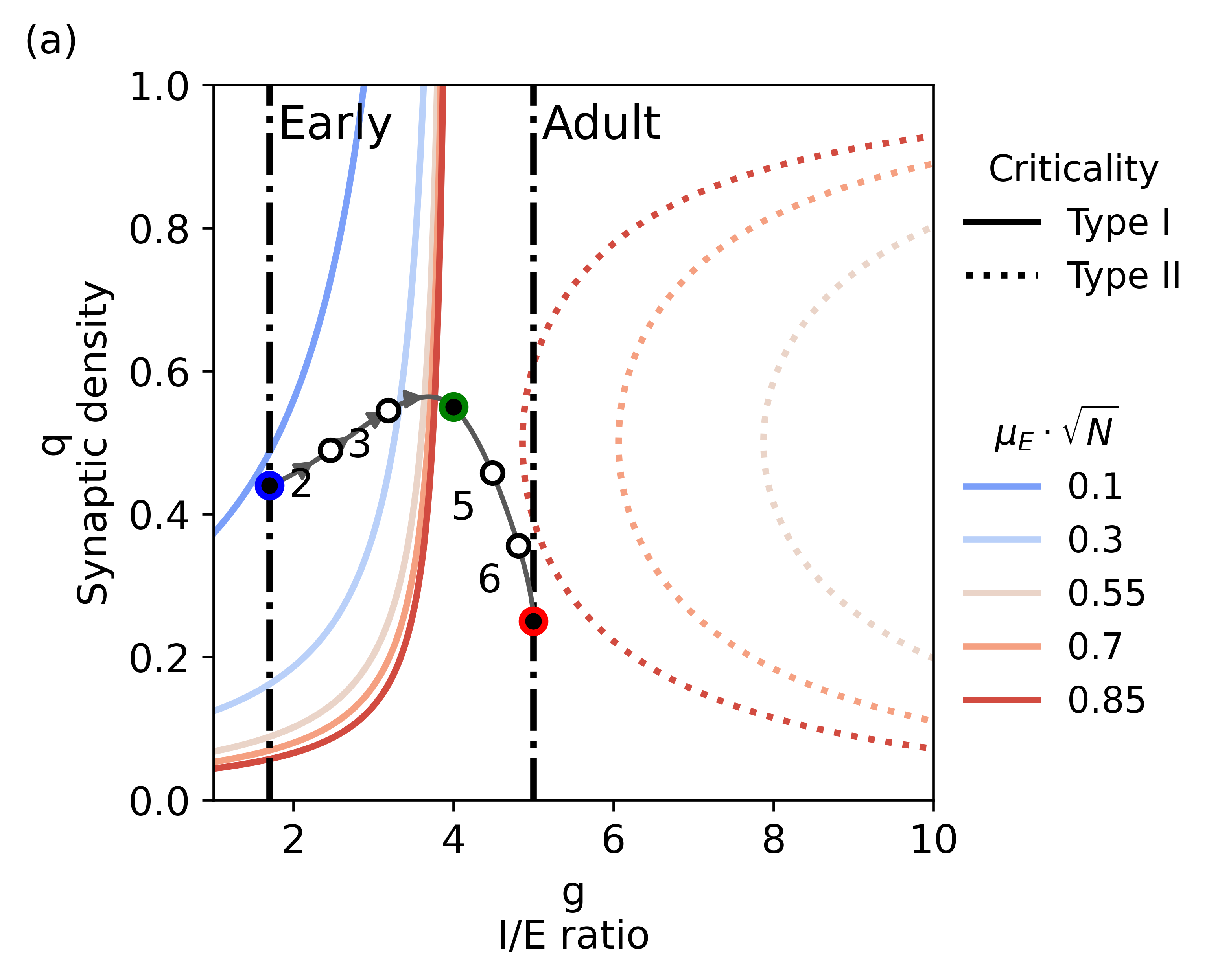}
\includegraphics[width=0.45\textwidth]{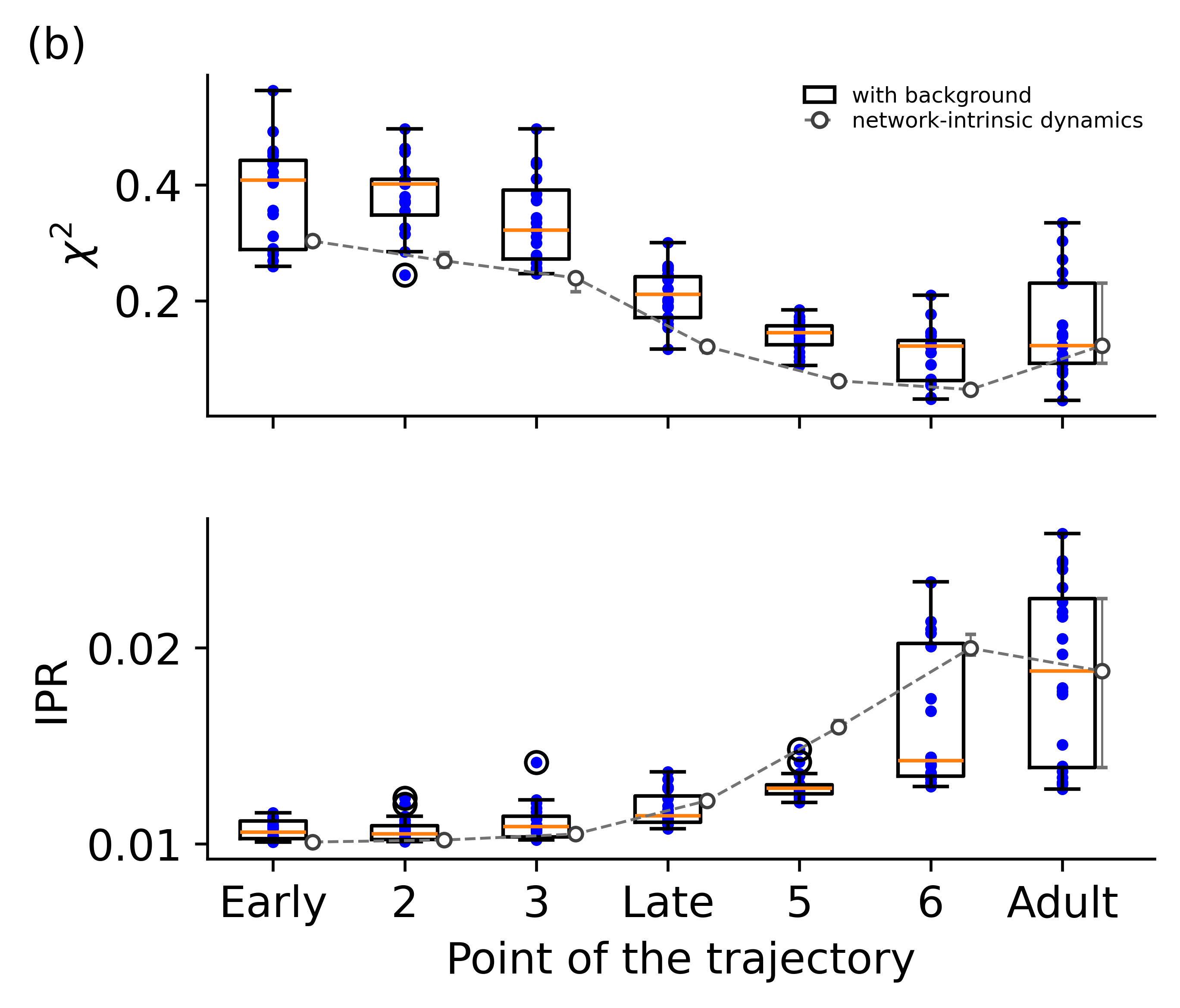}
\includegraphics[width=0.45\textwidth]{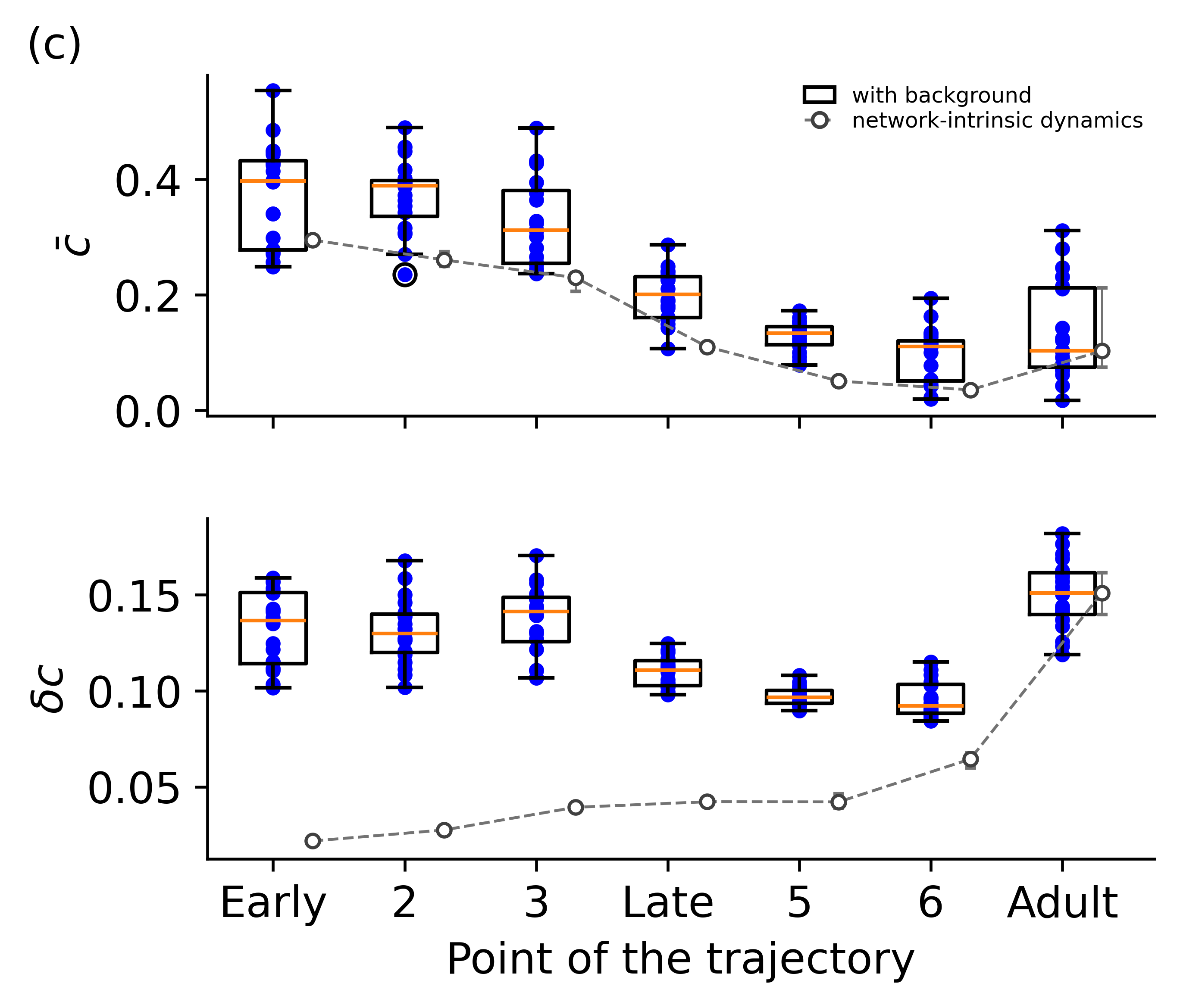}
\caption{\textbf{Model measures along the developmental trajectory.}
(a) Seven points on the trajectory of Fig.~\ref{fig:4}b, including the early, late and adult stages of Figs.~\ref{fig:3} and~\ref{fig:6}.
(b--c) $\chi^2$, IPR of the leading eigenvector, $\bar{c}$ and $\delta c$ at each point, for 20 independent networks of $N=2000$ neurons per point (one value per network: the average over 30 random sets of 100 neurons of the exact long-time covariance). Box plots: with the structured background; open markers and dashed line: the network-intrinsic dynamics of the same networks, with homogeneous private noise and no external input (median and interquartile range over networks).}
\label{fig:S_trajectory}
\end{figure}

\begin{figure}[H]
\centering
\includegraphics[width=0.45\textwidth]{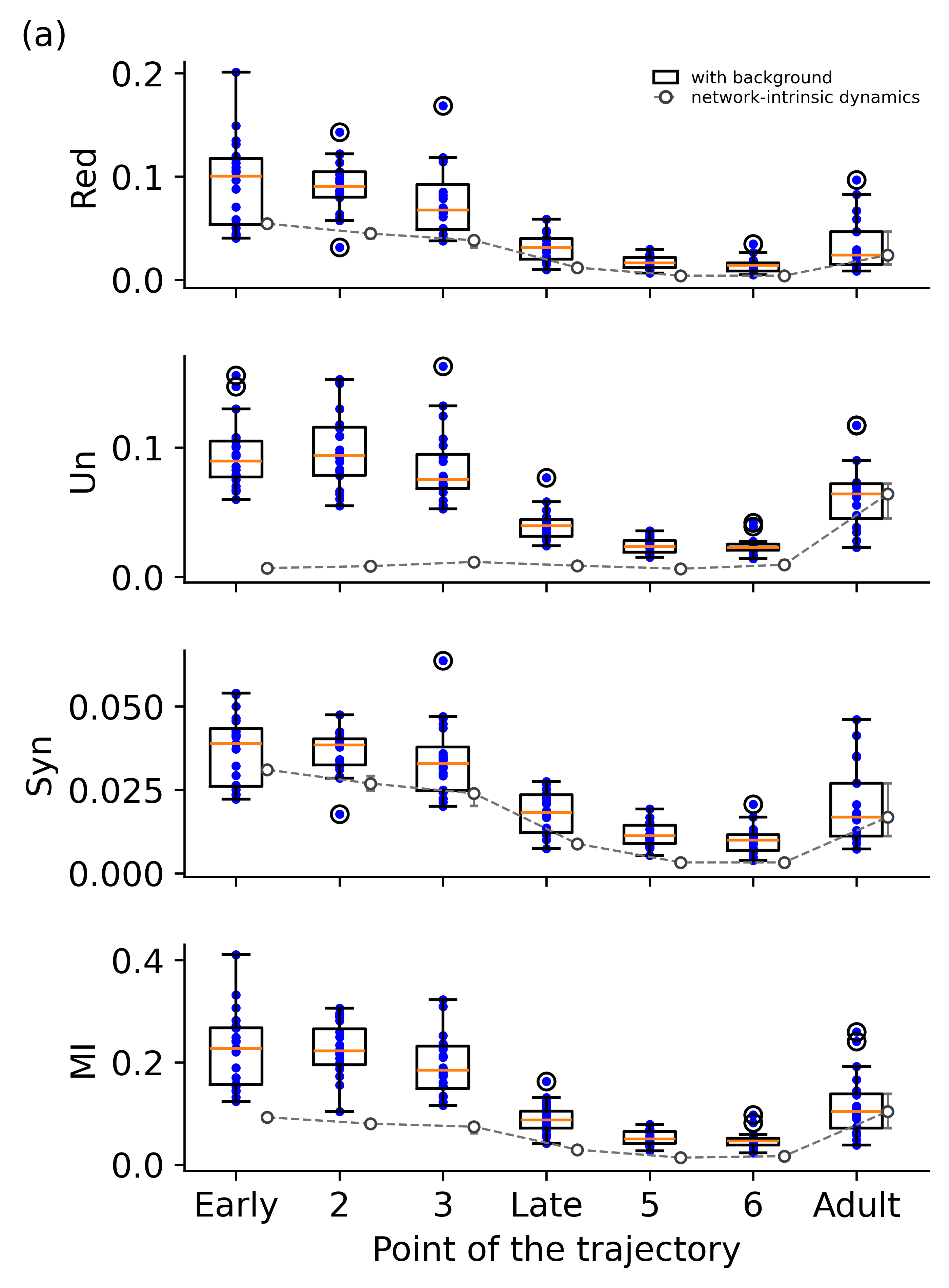}
\includegraphics[width=0.45\textwidth]{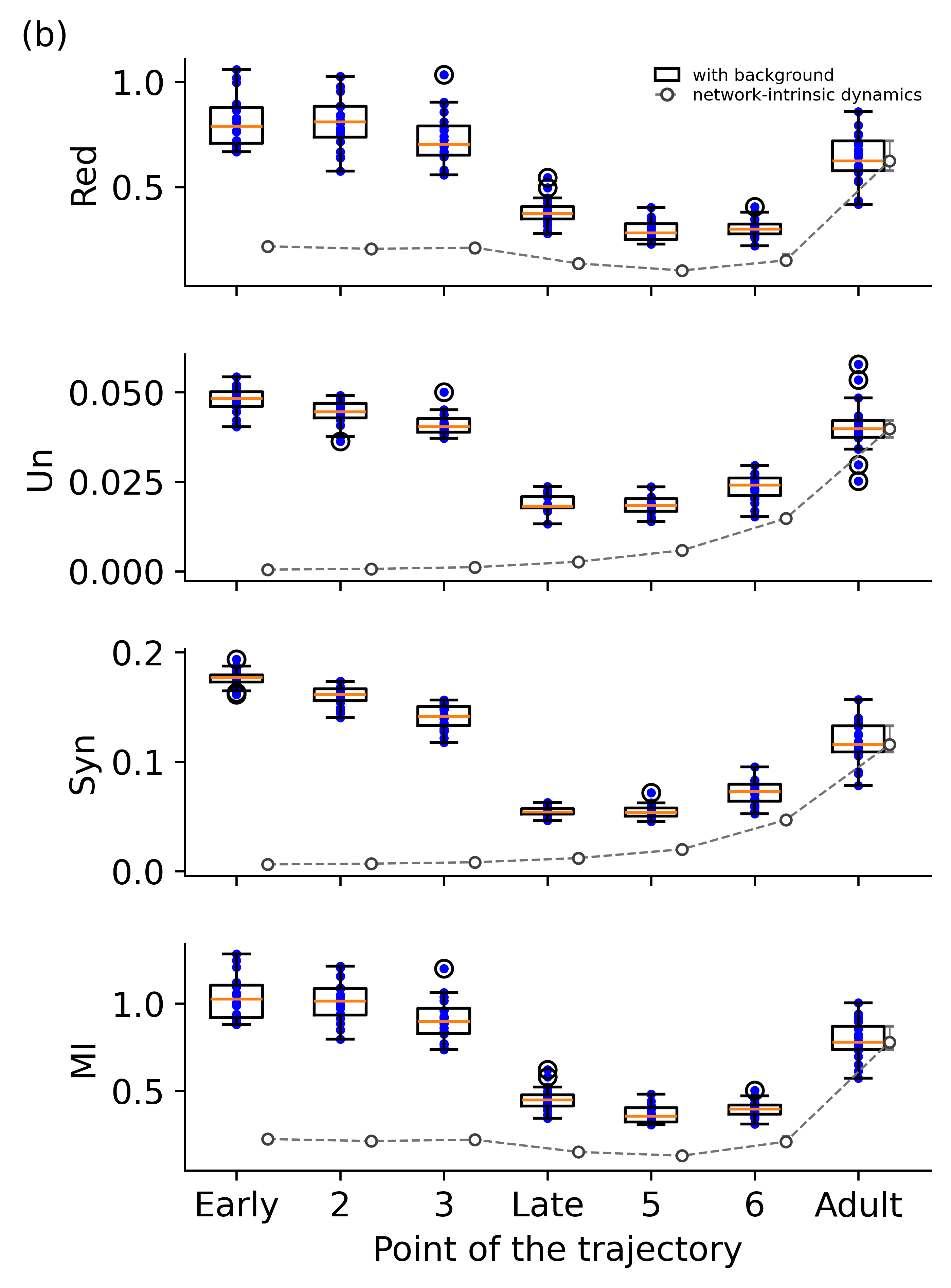}
\caption{\textbf{Model PID along the developmental trajectory.}
Redundancy (Red), unique information of the more informative source (Un), synergy (Syn) and mutual information (MI) at the seven points of Fig.~\ref{fig:S_trajectory}a, computed as in Fig.~\ref{fig:6} (model) from the exact long-time covariance of the same 20 networks per point (one value per network: the average over 30 random sets of 100 neurons and 100 random pairs of source groups per set). Box plots: with the structured background; open markers and dashed line: the network-intrinsic dynamics of the same networks (median and interquartile range over networks). (a) Single-neuron sources. (b) Groups of 49 neurons. Compare with the data at every age, Fig.~\ref{fig:S_pid_ages}.}
\label{fig:S_trajectory_pid}
\end{figure}

In the main text, we evaluate the model at three developmental stages: early, late, and adult (Figs.~\ref{fig:3} and~\ref{fig:6}). Here, we track the same measures across seven evenly spaced points along the trajectory in the $(g, q)$ plane depicted in Fig.~\ref{fig:4}b, including those three stages (Fig.~\ref{fig:S_trajectory}a). For each point, we simulate 20 independent networks as individual subjects. We analyze the same set of neurons in each network under two conditions: with age-matched structured background input, and with intrinsic dynamics alone (homogeneous private noise, no external input). This setup enables a direct comparison with experimental data at every age (Fig.~\ref{fig:S_pid_ages}).
 
\subsection{The input must fade}
\label{sec:supp_background_trajectory}
 
\begin{figure}[H]
\centering
\includegraphics[width=0.9\textwidth]{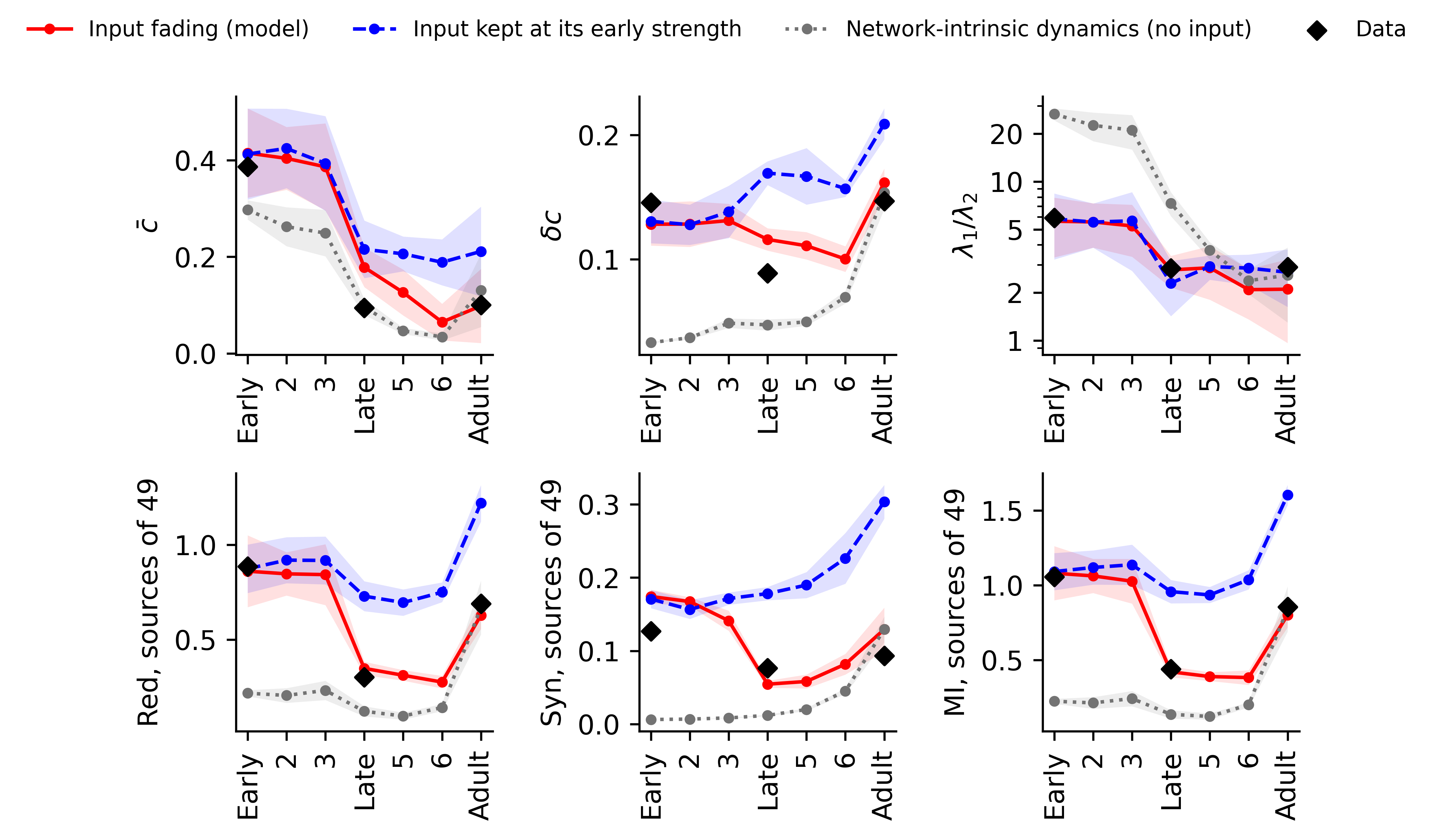}
\caption{\textbf{Model along the developmental trajectory under a structured background.}
Mean pairwise correlation, width of the correlation distribution, $\lambda_1/\lambda_2$, and redundancy, synergy and mutual information of sources of 49 neurons at the seven points of Fig.~\ref{fig:S_trajectory}a, with the developmental input fading with age as in the model (red), kept at its early strength (blue), or without any input (grey: network-intrinsic dynamics). The same five networks and input structures in the three cases; lines: mean, shading: standard deviation over networks (each value averaged over 10 sets of 100 neurons of the analysed community). Black diamonds: data (median over subjects) at P8, P14 and in adults, placed at the early, late and adult stages.}
\label{fig:S_background}
\end{figure}

With the developmental input fading as in the model, the model stays close to the data at all three stages (Fig.~\ref{fig:S_background}). With the network-intrinsic dynamics only, there is no background at any point before the adult stage. With the input kept at its early strength, the late and adult stages have too much of it: in adults, large-group synergy is almost three times that of the data and mutual information about twice.
 
\subsection{Input alone cannot explain the decorrelation}
\label{sec:supp_input_only}
 
Could the input, rather than the network, produce the decorrelation observed along the trajectory? We tested this by keeping the early network fixed and varying only the input (Table~\ref{tab:supp_input_only}). The input lowers $\lambda_1/\lambda_2$ from about $38$ to $5$, but it does not lower the mean correlation, even when it is 1000 times stronger and carries all the variance of every neuron. In the data $\bar{c}\simeq0.4$ at P8 while at P14 and in adults $\bar{c}\simeq0.1$.

The reason is that the near-critical mode is a property of the network, which the input cannot remove. Close to one-mode criticality, $A^{-1}$ has one singular value of about $30$, while all the other singular values are about $1$. The variance of one input direction is therefore amplified almost 1000-fold ($30^2\approx900$). This direction is close to an imbalance between the excitatory and the inhibitory population, and any input with a component along it, even a small one, feeds the dominant mode. Only an input with no component along this direction at any moment, that is, an input tuned to the recurrent connectivity, decorrelates the early network ($\bar{c}\approx0.2$, $\lambda_1/\lambda_2\approx2$), and only when it carries almost all of the variance. Nothing indicates such tuning. On the contrary, removing peripheral input does not change the time course of the developmental desynchronization~\suppcite{Golshani2009}, and an increase of inhibition within the cortex drives the decorrelation~\suppcite{Chini2022}.
 
\begin{table}
\centering
\small
\caption{Can the input alone produce the developmental decorrelation? Model networks of the early, late and adult stages driven by the input of the early stage at increasing strength (times its early value) or by private noise only. Balanced: the input with its component along the network's most amplified input direction removed (an input tuned to the network). Exact correlations of random sets of 100 neurons of the analysed community, mean over 5 networks. Input share: fraction of each neuron's variance driven by the input. For comparison, data (median over subjects): $\bar{c}=0.39$, $\lambda_1/\lambda_2=5.9$ at P8; $\bar{c}=0.09$, $\lambda_1/\lambda_2=2.8$ at P14; $\bar{c}=0.10$, $\lambda_1/\lambda_2=2.9$ in adults.}
\label{tab:supp_input_only}
\begin{tabular}{llllll}
\hline
Network & Input & $\bar{c}$ & $\delta c$ & $\lambda_1/\lambda_2$ & Input share \\
\hline
Early network & none & 0.29 & 0.02 & 38.4 & 0.00 \\
Early network & early $\times$ 1 & 0.39 & 0.13 & 5.3 & 0.90 \\
Early network & early $\times$ 10 & 0.40 & 0.14 & 5.0 & 0.99 \\
Early network & early $\times$ 100 & 0.40 & 0.15 & 4.9 & 1.00 \\
Early network & early $\times$ 1000 & 0.40 & 0.15 & 4.9 & 1.00 \\
Early network & early $\times$ 1, balanced & 0.21 & 0.15 & 1.9 & 0.88 \\
Early network & early $\times$ 10, balanced & 0.20 & 0.17 & 1.6 & 0.99 \\
Early network & early $\times$ 100, balanced & 0.19 & 0.17 & 1.6 & 1.00 \\
Early network & early $\times$ 1000, balanced & 0.19 & 0.17 & 1.6 & 1.00 \\
Late network & early $\times$ 1 & 0.23 & 0.16 & 2.7 & 0.91 \\
Late network & none & 0.09 & 0.04 & 9.1 & 0.00 \\
Adult network & early $\times$ 1 & 0.21 & 0.22 & 3.5 & 0.90 \\
Adult network & none & 0.19 & 0.16 & 4.4 & 0.00 \\
\hline
\end{tabular}
\end{table}

\clearpage
\section{Statistical tests}
\label{sec:supp_tests}
 
All comparisons use one value per subject (developmental days: per subject and day; adults: per subject, averaged over imaging planes). A developmental day is compared with adults, which are different animals, with the Mann--Whitney $U$ test. Two developmental days are measured in the same animals, so they are compared with the Wilcoxon signed-rank test over the subjects recorded on both days. Tests are one-sided in the direction shown, or two-sided. A permutation test of the difference of means is given as a check: group labels are shuffled for independent groups, and the signs of the within-subject differences are flipped for paired days.
 
\begin{table}
\centering
\small
\caption{Statistical comparisons of Fig.~2 (analysed groups of neurons), one value per subject and day. A developmental day against adults (different animals): Mann--Whitney $U$ test (MW), $n$ subjects per group. Two developmental days (same animals): Wilcoxon signed-rank test (W) over the subjects recorded on both days. One-sided tests in the direction shown, two-sided tests marked vs. Medians are over subjects (for paired days, over the subjects recorded on both days), as in the box plots; the difference is the first median minus the second. Permutation test as a check: group labels shuffled (independent groups) or signs of the within-subject differences flipped (paired days), statistic the difference of means.}
\label{tab:fig2_tests}
\begin{tabular}{llllllllll}
\hline
Measure & Comparison & Test & $n$ & Median 1 & Median 2 & Difference & Statistic & $p$ & $p$ (permutation) \\
\hline
$\chi^2$ & P14 vs Adult & MW & 4, 5 & 0.058 & 0.133 & $-$0.075 & $U=4$ & 0.190 & 0.095 \\
$\chi^2$ & P8 $>$ Adult & MW & 4, 5 & 0.264 & 0.133 & 0.132 & $U=20$ & 0.008 & 0.008 \\
IPR & P14 $<$ Adult & MW & 4, 5 & 0.016 & 0.021 & $-$0.006 & $U=1$ & 0.016 & 0.016 \\
IPR & P8 $<$ Adult & MW & 4, 5 & 0.011 & 0.021 & $-$0.010 & $U=0$ & 0.008 & 0.008 \\
$\bar{c}$ & P14 vs Adult & MW & 4, 5 & 0.094 & 0.099 & $-$0.005 & $U=8$ & 0.730 & 0.651 \\
$\bar{c}$ & P8 $>$ Adult & MW & 4, 5 & 0.386 & 0.099 & 0.287 & $U=20$ & 0.008 & 0.008 \\
$\delta c^{*}$ & P14 $<$ Adult & MW & 4, 5 & 0.082 & 0.127 & $-$0.045 & $U=6$ & 0.206 & 0.135 \\
$\delta c^{*}$ & P8 vs Adult & MW & 4, 5 & 0.142 & 0.127 & 0.015 & $U=13$ & 0.556 & 0.460 \\
\hline
\end{tabular}
\end{table}

\begin{table}
\centering
\small
\caption{Statistical comparisons of Fig.~2 (random sets of all cells (no community detection)), one value per subject and day. A developmental day against adults (different animals): Mann--Whitney $U$ test (MW), $n$ subjects per group. Two developmental days (same animals): Wilcoxon signed-rank test (W) over the subjects recorded on both days. One-sided tests in the direction shown, two-sided tests marked vs. Medians are over subjects (for paired days, over the subjects recorded on both days), as in the box plots; the difference is the first median minus the second. Permutation test as a check: group labels shuffled (independent groups) or signs of the within-subject differences flipped (paired days), statistic the difference of means.}
\label{tab:fig2_tests_allcells}
\begin{tabular}{llllllllll}
\hline
Measure & Comparison & Test & $n$ & Median 1 & Median 2 & Difference & Statistic & $p$ & $p$ (permutation) \\
\hline
$\chi^2$ & P14 vs Adult & MW & 4, 5 & 0.035 & 0.040 & $-$0.005 & $U=5$ & 0.286 & 0.206 \\
$\chi^2$ & P8 $>$ Adult & MW & 5, 5 & 0.191 & 0.040 & 0.151 & $U=25$ & 0.004 & 0.004 \\
IPR & P14 $<$ Adult & MW & 4, 5 & 0.018 & 0.030 & $-$0.012 & $U=0$ & 0.008 & 0.008 \\
IPR & P8 $<$ Adult & MW & 5, 5 & 0.013 & 0.030 & $-$0.017 & $U=0$ & 0.004 & 0.004 \\
$\bar{c}$ & P14 vs Adult & MW & 4, 5 & 0.050 & 0.032 & 0.018 & $U=15$ & 0.286 & 0.206 \\
$\bar{c}$ & P8 $>$ Adult & MW & 5, 5 & 0.280 & 0.032 & 0.247 & $U=25$ & 0.004 & 0.004 \\
$\delta c^{*}$ & P14 $<$ Adult & MW & 4, 5 & 0.075 & 0.124 & $-$0.049 & $U=4$ & 0.095 & 0.063 \\
$\delta c^{*}$ & P8 vs Adult & MW & 5, 5 & 0.169 & 0.124 & 0.045 & $U=19$ & 0.222 & 0.095 \\
\hline
\end{tabular}
\end{table}

\begin{table}
\centering
\small
\caption{Statistical comparisons of Fig.~6: PID atoms between P14 and adults, one value per subject and day. A developmental day against adults (different animals): Mann--Whitney $U$ test (MW), $n$ subjects per group. Two developmental days (same animals): Wilcoxon signed-rank test (W) over the subjects recorded on both days. One-sided tests in the direction shown, two-sided tests marked vs. Medians are over subjects (for paired days, over the subjects recorded on both days), as in the box plots; the difference is the first median minus the second. Permutation test as a check: group labels shuffled (independent groups) or signs of the within-subject differences flipped (paired days), statistic the difference of means.}
\label{tab:fig6_data_tests}
\begin{tabular}{lllllllllll}
\hline
Source size & Atom & Comparison & Test & $n$ & Median 1 & Median 2 & Difference & Statistic & $p$ & $p$ (permutation) \\
\hline
1 & Red & P14 $<$ Adult & MW & 4, 5 & 0.011 & 0.032 & $-$0.021 & $U=5$ & 0.143 & 0.079 \\
1 & Un & P14 $<$ Adult & MW & 4, 5 & 0.023 & 0.089 & $-$0.066 & $U=5$ & 0.143 & 0.071 \\
1 & Syn & P14 $<$ Adult & MW & 4, 5 & 0.008 & 0.018 & $-$0.009 & $U=5$ & 0.143 & 0.135 \\
1 & MI & P14 $<$ Adult & MW & 4, 5 & 0.040 & 0.138 & $-$0.098 & $U=5$ & 0.143 & 0.071 \\
49 & Red & P14 $<$ Adult & MW & 4, 5 & 0.301 & 0.690 & $-$0.389 & $U=5$ & 0.143 & 0.071 \\
49 & Un & P14 $<$ Adult & MW & 4, 5 & 0.049 & 0.075 & $-$0.026 & $U=6$ & 0.206 & 0.127 \\
49 & Syn & P14 $<$ Adult & MW & 4, 5 & 0.077 & 0.093 & $-$0.017 & $U=7$ & 0.278 & 0.381 \\
49 & MI & P14 $<$ Adult & MW & 4, 5 & 0.439 & 0.854 & $-$0.415 & $U=5$ & 0.143 & 0.095 \\
\hline
\end{tabular}
\end{table}

\begin{table}
\centering
\small
\caption{Statistical comparisons of the supplementary PID figure: PID atoms between ages, one value per subject and day. A developmental day against adults (different animals): Mann--Whitney $U$ test (MW), $n$ subjects per group. Two developmental days (same animals): Wilcoxon signed-rank test (W) over the subjects recorded on both days. One-sided tests in the direction shown, two-sided tests marked vs. Medians are over subjects (for paired days, over the subjects recorded on both days), as in the box plots; the difference is the first median minus the second. Permutation test as a check: group labels shuffled (independent groups) or signs of the within-subject differences flipped (paired days), statistic the difference of means.}
\label{tab:supp_pid_tests}
\begin{tabular}{lllllllllll}
\hline
Source size & Atom & Comparison & Test & $n$ & Median 1 & Median 2 & Difference & Statistic & $p$ & $p$ (permutation) \\
\hline
1 & Red & P8 vs P14 & W & 3 pairs & 0.120 & 0.010 & 0.110 & $W=0$ & 0.250 & 0.250 \\
1 & Red & P14 vs Adult & MW & 4, 5 & 0.011 & 0.032 & $-$0.021 & $U=5$ & 0.286 & 0.159 \\
1 & Red & P8 vs Adult & MW & 4, 5 & 0.125 & 0.032 & 0.093 & $U=20$ & 0.016 & 0.016 \\
1 & Un & P8 vs P14 & W & 3 pairs & 0.116 & 0.024 & 0.093 & $W=0$ & 0.250 & 0.250 \\
1 & Un & P14 vs Adult & MW & 4, 5 & 0.023 & 0.089 & $-$0.066 & $U=5$ & 0.286 & 0.143 \\
1 & Un & P8 vs Adult & MW & 4, 5 & 0.108 & 0.089 & 0.020 & $U=14$ & 0.413 & 0.270 \\
1 & Syn & P8 vs P14 & W & 3 pairs & 0.054 & 0.008 & 0.047 & $W=0$ & 0.250 & 0.250 \\
1 & Syn & P14 vs Adult & MW & 4, 5 & 0.008 & 0.018 & $-$0.009 & $U=5$ & 0.286 & 0.270 \\
1 & Syn & P8 vs Adult & MW & 4, 5 & 0.055 & 0.018 & 0.037 & $U=20$ & 0.016 & 0.016 \\
1 & MI & P8 vs P14 & W & 3 pairs & 0.290 & 0.038 & 0.252 & $W=0$ & 0.250 & 0.250 \\
1 & MI & P14 vs Adult & MW & 4, 5 & 0.040 & 0.138 & $-$0.098 & $U=5$ & 0.286 & 0.143 \\
1 & MI & P8 vs Adult & MW & 4, 5 & 0.287 & 0.138 & 0.150 & $U=20$ & 0.016 & 0.016 \\
49 & Red & P8 vs P14 & W & 3 pairs & 0.889 & 0.320 & 0.569 & $W=0$ & 0.250 & 0.250 \\
49 & Red & P14 vs Adult & MW & 4, 5 & 0.301 & 0.690 & $-$0.389 & $U=5$ & 0.286 & 0.143 \\
49 & Red & P8 vs Adult & MW & 4, 5 & 0.885 & 0.690 & 0.195 & $U=17$ & 0.111 & 0.095 \\
49 & Un & P8 vs P14 & W & 3 pairs & 0.053 & 0.046 & 0.008 & $W=2$ & 0.750 & 0.750 \\
49 & Un & P14 vs Adult & MW & 4, 5 & 0.049 & 0.075 & $-$0.026 & $U=6$ & 0.413 & 0.254 \\
49 & Un & P8 vs Adult & MW & 4, 5 & 0.048 & 0.075 & $-$0.027 & $U=5$ & 0.286 & 0.175 \\
49 & Syn & P8 vs P14 & W & 3 pairs & 0.159 & 0.078 & 0.082 & $W=0$ & 0.250 & 0.250 \\
49 & Syn & P14 vs Adult & MW & 4, 5 & 0.077 & 0.093 & $-$0.017 & $U=7$ & 0.556 & 0.762 \\
49 & Syn & P8 vs Adult & MW & 4, 5 & 0.127 & 0.093 & 0.034 & $U=16$ & 0.190 & 0.111 \\
49 & MI & P8 vs P14 & W & 3 pairs & 1.100 & 0.470 & 0.630 & $W=0$ & 0.250 & 0.250 \\
49 & MI & P14 vs Adult & MW & 4, 5 & 0.439 & 0.854 & $-$0.415 & $U=5$ & 0.286 & 0.190 \\
49 & MI & P8 vs Adult & MW & 4, 5 & 1.056 & 0.854 & 0.203 & $U=17$ & 0.111 & 0.095 \\
\hline
\end{tabular}
\end{table}

\FloatBarrier

%\newpage
%\bibliographystyle{ieeetr}

\begin{suppbibliography}
  \item\label{supp:Pachitariu_data_2026}%
  \BibitemOpen
  \bibfield{author}{\bibinfo{author}{\givenname{M.}~\surrogate{Pachitariu}}, \bibinfo{author}{\givenname{L.}~\surrogate{Zhong}}, \bibinfo{author}{\givenname{A.}~\surrogate{Gracias}}, \bibinfo{author}{\givenname{A.}~\surrogate{Minisi}}, \bibinfo{author}{\givenname{C.}~\surrogate{Lopez}},\ and\ \bibinfo{author}{\givenname{C.}~\surrogate{Stringer}},\ }\href
  {https://doi.org/10.25378/janelia.27854448.v1} {\bibinfo{title} {{Data from
  ``A critical initialization for biological neural networks''}}} (\bibinfo
  {year} {2026})\BibitemShut {NoStop}%

  \item\label{supp:calvo2026robust}%
  \BibitemOpen
  \bibfield{author}{\bibinfo{author}{\givenname{R.}~\surrogate{Calvo}}, \bibinfo{author}{\givenname{C.}~\surrogate{Martorell}}, \bibinfo{author}{\givenname{A.}~\surrogate{Roig}},\ and\ \bibinfo{author}{\givenname{M.~A.}\ \surrogate{Mu{\~n}oz}},\ }\bibfield{title} {\bibinfo{title} {Robust scaling in human brain dynamics despite
  correlated inputs and limited sampling distortions},\ }\href
  {https://doi.org/10.1103/36v9-wtm8} {\bibfield{journal} {\bibinfo
  {journal} {Phys. Rev. Lett.}\ }\textbf{\bibinfo{volume} {136}},\ \bibinfo
  {pages} {068402} (\bibinfo{year} {2026})}\BibitemShut {NoStop}%

  \item\label{supp:harris2023spectra}%
  \BibitemOpen
  \bibfield{author}{\bibinfo{author}{\givenname{I.~D.}\ \surrogate{Harris}}, \bibinfo{author}{\givenname{H.}~\surrogate{Meffin}}, \bibinfo{author}{\givenname{A.~N.}\ \surrogate{Burkitt}},\ and\ \bibinfo{author}{\givenname{A.~D.}\ \surrogate{Peterson}},\
  }\bibfield{title} {\bibinfo{title} {Effect of sparsity on network
  stability in random neural networks obeying dale's law},\ }\href@noop {}
  {\bibfield{journal} {\bibinfo{journal} {Physical Review Research}\
  }\textbf{\bibinfo{volume} {5}},\ \bibinfo{pages} {043132} (\bibinfo{year}
  {2023})}\BibitemShut {NoStop}%

  \item\label{supp:Rajan2006}%
  \BibitemOpen
  \bibfield{author}{\bibinfo{author}{\givenname{K.}~\surrogate{Rajan}}\ and\ \bibinfo{author}{\givenname{L.~F.}\ \surrogate{Abbott}},\ }\bibfield{title} {\bibinfo{title} {Eigenvalue spectra of
  random matrices for neural networks},\ }\href@noop {} {\bibfield{journal}
  {\bibinfo{journal} {Physical review letters}\ }\textbf{\bibinfo{volume}
  {97}},\ \bibinfo{pages} {188104} (\bibinfo{year} {2006})}\BibitemShut {NoStop}%

  \item\label{supp:sharpee2015}%
  \BibitemOpen
  \bibfield{author}{\bibinfo{author}{\givenname{J.}~\surrogate{Aljadeff}}, \bibinfo{author}{\givenname{M.}~\surrogate{Stern}},\
  and\ \bibinfo{author}{\givenname{T.}~\surrogate{Sharpee}},\
  }\bibfield{title} {\bibinfo{title} {Transition to chaos in random networks
  with cell-type-specific connectivity},\ }\href@noop {} {\bibfield{journal}
  {\bibinfo{journal} {Physical review letters}\ }\textbf{\bibinfo{volume}
  {114}},\ \bibinfo{pages} {088101} (\bibinfo{year} {2015})}\BibitemShut {NoStop}%

  \item\label{supp:tao2013outliers}%
  \BibitemOpen
  \bibfield{author}{\bibinfo{author}{\givenname{T.}~\surrogate{Tao}},\ }\bibfield{title} {\bibinfo{title} {Outliers in the spectrum of
  iid matrices with bounded rank perturbations},\ }\href@noop {} {\bibfield{journal}
  {\bibinfo{journal} {Probability Theory and Related Fields}\
  }\textbf{\bibinfo{volume} {155}},\ \bibinfo{pages} {231} (\bibinfo{year}
  {2013})}\BibitemShut {NoStop}%

  \item\label{supp:khazipov2004early}%
  \BibitemOpen
  \bibfield{author}{\bibinfo{author}{\givenname{R.}~\surrogate{Khazipov}}, \bibinfo{author}{\givenname{A.}~\surrogate{Sirota}}, \bibinfo{author}{\givenname{X.}~\surrogate{Leinekugel}}, \bibinfo{author}{\givenname{G.~L.}\ \surrogate{Holmes}}, \bibinfo{author}{\givenname{Y.}~\surrogate{Ben-Ari}},\ and\ \bibinfo{author}{\givenname{G.}~\surrogate{Buzs{\'a}ki}},\ }\bibfield{title} {\bibinfo{title} {Early motor activity drives spindle bursts in the
  developing somatosensory cortex},\ }\href@noop {} {\bibfield{journal}
  {\bibinfo{journal} {Nature}\ }\textbf{\bibinfo{volume} {432}},\ \bibinfo
  {pages} {758} (\bibinfo{year} {2004})}\BibitemShut {NoStop}%

  \item\label{supp:yang2009three}%
  \BibitemOpen
  \bibfield{author}{\bibinfo{author}{\givenname{J.-W.}\ \surrogate{Yang}}, \bibinfo{author}{\givenname{I.~L.}\ \surrogate{Hanganu-Opatz}}, \bibinfo{author}{\givenname{J.-J.}\ \surrogate{Sun}},\ and\ \bibinfo{author}{\givenname{H.~J.}\ \surrogate{Luhmann}},\ }\bibfield{title} {\bibinfo{title} {Three patterns of
  oscillatory activity differentially synchronize developing neocortical
  networks in vivo},\ }\href@noop {} {\bibfield{journal} {\bibinfo{journal}
  {J. Neurosci.}\ }\textbf{\bibinfo{volume} {29}},\ \bibinfo{pages} {9011}
  (\bibinfo{year} {2009})}\BibitemShut {NoStop}%

  \item\label{supp:mizuno2018patchwork}%
  \BibitemOpen
  \bibfield{author}{\bibinfo{author}{\givenname{H.}~\surrogate{Mizuno}}, \bibinfo{author}{\givenname{K.}~\surrogate{Ikezoe}}, \bibinfo{author}{\givenname{S.}~\surrogate{Nakazawa}}, \bibinfo{author}{\givenname{T.}~\surrogate{Sato}}, \bibinfo{author}{\givenname{K.}~\surrogate{Kitamura}},\ and\ \bibinfo{author}{\givenname{T.}~\surrogate{Iwasato}},\ }\bibfield{title} {\bibinfo{title} {Patchwork-type spontaneous activity in neonatal barrel cortex layer
  4 transmitted via thalamocortical projections},\ }\href@noop {} {\bibfield{journal}
  {\bibinfo{journal} {Cell Rep.}\ }\textbf{\bibinfo{volume}
  {22}},\ \bibinfo{pages} {123} (\bibinfo{year} {2018})}\BibitemShut {NoStop}%

  \item\label{supp:dooley2018awakening}%
  \BibitemOpen
  \bibfield{author}{\bibinfo{author}{\givenname{J.~C.}\ \surrogate{Dooley}}\ and\ \bibinfo{author}{\givenname{M.~S.}\ \surrogate{Blumberg}},\ }\bibfield{title} {\bibinfo{title} {Developmental
  'awakening' of primary motor cortex to the sensory consequences of
  movement},\ }\href@noop {} {\bibfield{journal} {\bibinfo{journal}
  {Elife}\ }\textbf{\bibinfo{volume} {7}},\ \bibinfo{pages} {e41841}
  (\bibinfo{year} {2018})}\BibitemShut {NoStop}%

  \item\label{supp:lefort2009excitatory}%
  \BibitemOpen
  \bibfield{author}{\bibinfo{author}{\givenname{S.}~\surrogate{Lefort}}, \bibinfo{author}{\givenname{C.}~\surrogate{Tomm}}, \bibinfo{author}{\givenname{J.-C.}\ \surrogate{Floyd~Sarria}},\ and\ \bibinfo{author}{\givenname{C.~C.~H.}\ \surrogate{Petersen}},\
  }\bibfield{title} {\bibinfo{title} {The excitatory neuronal network of the
  {C2} barrel column in mouse primary somatosensory cortex},\ }\href
  {https://doi.org/10.1016/j.neuron.2008.12.020} {\bibfield{journal}
  {\bibinfo{journal} {Neuron}\ }\textbf{\bibinfo{volume} {61}},\ \bibinfo
  {pages} {301} (\bibinfo{year} {2009})}\BibitemShut {NoStop}%

  \item\label{supp:song2005highly}%
  \BibitemOpen
  \bibfield{author}{\bibinfo{author}{\givenname{S.}~\surrogate{Song}}, \bibinfo{author}{\givenname{P.~J.}\ \surrogate{Sj{\"o}str{\"o}m}}, \bibinfo{author}{\givenname{M.}~\surrogate{Reigl}}, \bibinfo{author}{\givenname{S.}~\surrogate{Nelson}},\ and\ \bibinfo{author}{\givenname{D.~B.}\ \surrogate{Chklovskii}},\
  }\bibfield{title} {\bibinfo{title} {Highly nonrandom features of synaptic
  connectivity in local cortical circuits},\ }\href@noop {} {\bibfield{journal}
  {\bibinfo{journal} {PLoS Biol.}\ }\textbf{\bibinfo{volume}
  {3}},\ \bibinfo{pages} {e68} (\bibinfo{year} {2005})}\BibitemShut {NoStop}%

  \item\label{supp:buzsaki2014log}%
  \BibitemOpen
  \bibfield{author}{\bibinfo{author}{\givenname{G.}~\surrogate{Buzs{\'a}ki}}\ and\ \bibinfo{author}{\givenname{K.}~\surrogate{Mizuseki}},\ }\bibfield{title} {\bibinfo{title} {The log-dynamic brain:
  how skewed distributions affect network operations},\ }\href
  {https://doi.org/10.1038/nrn3687} {\bibfield{journal} {\bibinfo{journal}
  {Nat. Rev. Neurosci.}\ }\textbf{\bibinfo{volume} {15}},\ \bibinfo{pages}
  {264} (\bibinfo{year} {2014})}\BibitemShut {NoStop}%

  \item\label{supp:Golshani2009}%
  \BibitemOpen
  \bibfield{author}{\bibinfo{author}{\givenname{P.}~\surrogate{Golshani}}, \bibinfo{author}{\givenname{J.~T.}\ \surrogate{Gon{\c
  c}alves}}, \bibinfo{author}{\givenname{S.}~\surrogate{Khoshkhoo}}, \bibinfo{author}{\givenname{R.}~\surrogate{Mostany}}, \bibinfo{author}{\givenname{S.}~\surrogate{Smirnakis}},\ and\ \bibinfo{author}{\givenname{C.}~\surrogate{Portera-Cailliau}},\ }\bibfield{title} {\bibinfo{title} {Internally mediated developmental
  desynchronization of neocortical network activity},\ }\href@noop {}
  {\bibfield{journal} {\bibinfo{journal} {J. Neurosci.}\ }\textbf{\bibinfo{volume}
  {29}},\ \bibinfo{pages} {10890} (\bibinfo{year}
  {2009})}\BibitemShut {NoStop}%

  \item\label{supp:nakazawa2020developmental}%
  \BibitemOpen
  \bibfield{author}{\bibinfo{author}{\givenname{S.}~\surrogate{Nakazawa}}, \bibinfo{author}{\givenname{Y.}~\surrogate{Yoshimura}}, \bibinfo{author}{\givenname{M.}~\surrogate{Takagi}}, \bibinfo{author}{\givenname{H.}~\surrogate{Mizuno}},\ and\ \bibinfo{author}{\givenname{T.}~\surrogate{Iwasato}},\ }\bibfield{title} {\bibinfo{title} {Developmental phase transitions in spatial organization of
  spontaneous activity in postnatal barrel cortex layer 4},\ }\href@noop {}
  {\bibfield{journal} {\bibinfo{journal} {J. Neurosci.}\ }\textbf{\bibinfo{volume}
  {40}},\ \bibinfo{pages} {7637} (\bibinfo{year}
  {2020})}\BibitemShut {NoStop}%

  \item\label{supp:zhang2011}%
  \BibitemOpen
  \bibfield{author}{\bibinfo{author}{\givenname{Z.}~\surrogate{Zhang}}, \bibinfo{author}{\givenname{Y.-Y.}\ \surrogate{Jiao}},\
  and\ \bibinfo{author}{\givenname{Q.-Q.}\ \surrogate{Sun}},\
  }\bibfield{title} {\bibinfo{title} {Developmental maturation of excitation
  and inhibition balance in principal neurons across four layers of
  somatosensory cortex},\ }\href
  {https://doi.org/10.1016/j.neuroscience.2010.11.045} {\bibfield{journal}
  {\bibinfo{journal} {Neuroscience}\ }\textbf{\bibinfo{volume} {174}},\ \bibinfo
  {pages} {10} (\bibinfo{year} {2011})}\BibitemShut {NoStop}%

  \item\label{supp:Chini2022}%
  \BibitemOpen
  \bibfield{author}{\bibinfo{author}{\givenname{M.}~\surrogate{Chini}}, \bibinfo{author}{\givenname{T.}~\surrogate{Pfeffer}},\
  and\ \bibinfo{author}{\givenname{I.}~\surrogate{Hanganu-Opatz}},\
  }\bibfield{title} {\bibinfo{title} {An increase of inhibition drives the
  developmental decorrelation of neural activity},\ }\href
  {https://doi.org/10.7554/eLife.78811} {\bibfield{journal} {\bibinfo{journal}
  {eLife}\ }\textbf{\bibinfo{volume} {11}},\ \bibinfo{pages}
  {e78811} (\bibinfo{year} {2022})}\BibitemShut {NoStop}%
\end{suppbibliography}

\end{document}